\documentclass[10pt,journal,compsoc]{IEEEtran}

\usepackage{cite}
\usepackage{amsmath,amssymb,amsfonts}
\usepackage{algorithmic}
\usepackage{graphicx,color}
\usepackage{comment}
\usepackage{booktabs}
\usepackage{subcaption}
\usepackage{textcomp}
\usepackage{comment}
\usepackage{xcolor}
\usepackage{tabularx}
\usepackage{adjustbox}
\usepackage{multirow}
\usepackage{hyperref}

\begin{document}

\title{A Scalable Deep Graph Generative Framework for Digital Twin Networks}

\author{

Resul~Tugay,
Elif~Ak,~\IEEEmembership{Member,~IEEE}

\thanks{R. Tugay is with Ataturk University, Department of Artificial Intelligence and Data Engineering, Erzurum, Turkiye,  25240. E-mail: resultugay@atauni.edu.tr} 
\thanks{E. Ak is with Memorial University, Faculty of Engineering and Applied Science, Canada, A1C 5S7. 
E-mail: elif.ak@mun.ca}
\thanks{\copyright~2026 IEEE. Personal use of this material is permitted. Permission from IEEE must be obtained for all other uses, in any current or future media, including reprinting/republishing this material for advertising or promotional purposes, creating new collective works, for resale or redistribution to servers or lists, or reuse of any copyrighted component of this work in other works.}
\thanks{Accepted for publication in IEEE Transactions
on Network Science and Engineering.
DOI: \href{https://doi.org/10.1109/TNSE.2026.3768557}
{10.1109/TNSE.2026.3768557}.}
}

\IEEEtitleabstractindextext{%
\begin{abstract}
Digital twin driven network management relies on diverse and realistic data to enable learning based prediction, decision making, and what if analysis. While generative artificial intelligence is increasingly adopted for synthetic data generation, existing approaches primarily focus on tabular, time series, or visual data, providing limited support for topology aware modeling for communication networks.
In this paper, we introduce DigiGen, a deep graph generative framework for generating realistic communication network topologies at scale. DigiGen first learns topology aware node embeddings through graph representation learning, then models their distribution using maximum likelihood estimation, and finally reconstructs network connectivity via a geometric KDTree based mechanism. This design enables efficient generation of large scale graphs and supports controllable upscaling and downscaling of network size.
We evaluate DigiGen on standard graph benchmarks and limited real world communication network datasets, including backbone and ad hoc topologies. Experimental results show that DigiGen preserves key structural properties of input graphs, including degree distributions, clustering behavior, spectral characteristics, and motif and orbit statistics more accurately than existing graph generative models, while scaling to network sizes where several baselines fail. In addition, augmenting training data with DigiGen generated graphs improves the performance of downstream graph neural network classification tasks.
\end{abstract}

}
\maketitle

\IEEEraisesectionheading{\section{Introduction}\label{sec:intro}}
\IEEEPARstart{A}{s} recently noted by IBM Research, synthetic data contributes to every stage of artificial intelligence (AI) and digital twin (DT) development, including training (addressing data scarcity, bias, and imbalance), evaluation (simulating edge cases and adversarial conditions), and alignment (fine-tuning with customized synthetic data) \cite{IBM2025_synthetic_data}. Gartner anticipates that by 2028, 80\% of the data used for AI systems will be synthetic, although adoption remains in its early stages across both organizations and research communities \cite{Gartner2022_syntheticData}. This trend is especially relevant for communication networks, where learning-based models and network DTs are increasingly used to support automation, prediction, closed-loop operation and decision making, yet collecting diverse and well-covered data, particularly for rare events and failures, remains difficult.

Synthetic data generation and generative AI, where models learn the underlying distribution of data to generate realistic synthetic data, are therefore closely tied to the evolution of network DTs and learning-driven communication systems. However, most recent synthetic data generation and generative AI studies focus on structured or visual data, such as tabular \cite{shi2025comprehensive}, time-series \cite{viana2024synthetic}, or image-based \cite{bauer2024comprehensive}. Although they are valuable research directions, DTs for communication networks, IoT infrastructures, backbone networks, and ad hoc networks inherently operate over \textit{graph-structured} data \cite{9846958}. In these networks, the most important part of the \textit{data} is not limited to ``logs and metrics". Equally critical is the ``structure" that connects everything: topology, connectivity, routing dependencies, and relations. Accordingly, in these domains, nodes represent entities such as sensors, routers, or users, while edges capture their interactions or dependencies. Consequently, many of the important DT questions in communication networks are \emph{topology questions}: what happens when the network grows or shrinks, when links fail, when routing structures change, or when backbone connectivity is reconfigured. Addressing these questions requires generating ``realistic" \emph{graphs}, not just generating network metrics and logs. This requirement brings graph generation into the DT pipeline: a network DT must be able to synthesize topology variations, so that downstream learning and management modules can be trained and evaluated under diverse conditions.

Graph generation has a long history rooted in probabilistic modeling. Classical random graph models, including the Erdős–Rényi model (ER) \cite{erdos1959random}, the Barabási–Albert (BA) preferential attachment model \cite{barabasi1999emergence}, and the stochastic block model (SBM) \cite{holland1983stochastic}, have provided foundational insights into structural properties such as sparsity, scale-free degree distributions, and community structure. Despite their analytical simplicity, these models generate graphs with desired properties such as fixed node counts or edge formation probabilities and exhibit limited expressive power. More importantly, these assumptions prevent such models from learning graph structure directly from data, limiting their applicability in modern data-driven settings. To overcome these limitations, recent research has shifted toward \textit{deep graph generative models} that learn the distribution of observed graphs and can generate new graphs that preserve their structural and statistical characteristics \cite{zhu2022a}. Such models are a more natural fit for network DTs because they can, in principle, learn network topology patterns directly from data and produce diverse what-if scenarios.

Nevertheless, adopting such graph generative models for DT applications is not straightforward. Existing graph generators are often designed for small-to-medium molecular graphs or traffic networks, lack controllability over graph size, and require extensive data for training, making them unsuitable for scalable digital twin applications, mobile networks and large-scale networks. Further discussion on existing graph-based generative models is provided in Section~\ref{sec:overview}, and readers interested in a broader overview may refer to the comprehensive survey on deep graph generative models for detailed taxonomies and methodologies \cite{zhu2022a}.

In the meantime, our review also revealed that many works misuse the term ``graph-based generative model". Employing graph neural networks (GNNs) or graph convolutional networks (GCNs) within a generative pipeline does not make the model a true graph generative model. Instead, \textit{deep graph generative models} (i.e., graph-based generative models) are those designed to learn the distribution of observed graphs and generate entirely new graphs that preserve their structural and statistical characteristics \cite{zhu2022a}. In other words, these models \textbf{take a graph or a set of graphs as input and generate a new graph as output}.

To address all these limitations, we first conducted an extensive review of state-of-the-art deep graph generation models published in leading ML and DL venues. Our analysis found that most existing methods perform poorly when applied to large-scale, dynamic, and heterogeneous networks typical of network DT environments. Building upon the graph generative framework introduced in our previous work, GraphK~\cite{graphk}, we develop DigiGen, a domain-specific deep graph generative framework designed for realistic and scalable graph generation in network DT applications. DigiGen integrates maximum likelihood estimation (MLE) with a KDTree-based geometric sampling mechanism to generate new synthetic graphs. Unlike autoregressive or sequence-based approaches, DigiGen operates directly in the node embedding space (i.e. latent space), learning a continuous representation of the graph structure and reconstructing edges based on geometric proximity in this latent space. This enables the generation of large-scale graphs that preserve topological structure while providing computational efficiency. By doing so, it gives a scalable mechanism to generate ``what-if" network scenarios, enhancing predictive and prescriptive analytics in digital twin environments. The code and experimental details are publicly available in the repository~\footnote{https://github.com/resultugay/digigen}. The contributions of this work can be summarized as follows:
\begin{itemize}
    \item A domain-specific graph generation method for network digital twins that learns the underlying structural distribution of networks and enables upscaling and downscaling to generate \textit{what-if} variations in topology and connectivity.
    \item A probabilistic and mathematically grounded approach that captures both global and local dependencies using latent variable mechanisms, allowing the model to generate alternative network structures and connections under constrained scenarios.
    \item Extensive experiments on various dataset demonstrate capabilities of our model, DigiGen, scalability and applicability in mobile and backbone network digital twin environments.
\end{itemize}

\begingroup

\section{RELATED WORK} \label{sec:rw}
This section reviews recent advances across three closely related research directions for graph generation. We first review generative AI approaches for digital twins, which primarily focus on data and scenario generation over fixed network structures. We then review graph-based modeling techniques for communication networks, where graph representations are leveraged for prediction and control of the communication graphs. Finally, we review graph generation methods that explicitly target topology of the graphs, yet are largely developed outside DT contexts such as drug discovery, chemical science and social networks.
\subsection{Generative AI for Digital Twins}

In the recent literature, generative AI has been proposed as a key enabler for data-driven DTs across multiple domains, such as communication networks, IoT ecosystems, healthcare systems, cyber-physical systems (CPSs), and even metaverse applications. The shared promise is that generative AI can alleviate data scarcity, enable what-if analysis, and accelerate DT development. In line with our research focus, we reviewed generative AI studies on DTs regarding dataset augmentation, what-if analysis, data integrity, asset creation, and twin graphs.

Many works leverage generative AI to enhance DT data availability, integrity, scarcity and realism. For example, \cite{chai2024generativeAIDT} and \cite{gong2023demo} use generative adversarial networks (GANs) and Variational autoencoders (VAEs) to generate synthetic mobile traffic traces, mobility patterns, and network-related parameters, such as traffic load, latency and throughput. These generative components create missing or rare samples in network datasets, improving the fidelity of the mobile network DT. The study in \cite{chai2024generativeAIDT} also uses generative AI for privacy protection, as it can generate synthetic data that closely mimics the statistical distribution of real data, allowing network planning and optimization decisions to be made without risking sensitive personal information. Similarly, \cite{erman2023prediction_ndt} applies generative prediction to produce counterfactual performance surfaces, allowing operators to run what-if analyses on different network configurations before deployment. 

In broader industrial contexts, \cite{chen2024survey_healthcare} and \cite{wen2025icps} demonstrate the utility of GANs, VAEs, and diffusion models in healthcare and CPSs. They use generative models to synthesize sensor readings, physiological signals, and patient data, thereby preserving privacy while ensuring sufficient variety for model training. Another study \cite{savaglio2025edgecloud} studies various architectures integrating generative AI into DT pipelines for data completion, anomaly synthesis, and simulation enhancement in edge-cloud IoT environments. Across these studies, the key role of generative AI lies in augmenting non-graph data, such as time series, tabular records, or images, to enhance model robustness and simulation accuracy. However, despite the frequent use of the term ``graph" in networked contexts, these approaches typically operate on features collected over fixed graph structures, not on graph topology generation itself.

A second major cluster of works situates generative AI in closed-loop what-if simulation within DTs.
\cite{huang2025closedloop} and \cite{li2025survey} both define external (physical to digital) and internal (model-based to generative-based) feedback loops where generative models produce alternative operational states to evaluate control policies. Likewise, \cite{duran2025gentwin} uses a generative knowledge-graph construction mechanism to dynamically update an IoT twin in response to changing environmental conditions, enabling faster adaptation and response under incomplete observations. Another study also uses generative AI for what-if analysis. They show how conditional tabular GANs (CTGANs) enable effective what-if analysis through synthetic scenario generation, reinforcing the need for generative models that explore alternative configurations and support digital-twin decision making~\cite{10592526}.
Similarly, \cite{tao2024wirelesstwin} introduces a hierarchical, generative AI-empowered DT framework that can generate virtual wireless environments for slicing evaluations, network synchronization, and future scenario testing. In these works, the generative element primarily supports scenario creation, policy evaluation, and system adaptation. Yet again, the models typically generate numerical or temporal sequences, images, or parameter trajectories, not graph-structured data.

A third stream focuses on accelerating the development of digital twins themselves. \cite{gebreab2024_3dmodel} and \cite{qin2023metaverse} both discuss diffusion models, text-to-3D transformers, and large language models (LLMs) to automatically create 3D models, textual data, and environmental assets. Unlike traditional approaches to creating virtual representations, which are time-consuming and expertise-dependent, \cite{gebreab2024_3dmodel} employ generative AI to reconstruct detailed 3D models from single 2D images. Similarly, \cite{huang2024dtgenAI} explores how LLMs can guide the generation of simulation scripts and predictive pipelines, effectively bootstrapping DT construction. Yet the underlying data is still textual or visual.

Although existing studies demonstrate the value of generative models for synthetic content generation, and occasionally incorporate graph structures through GNNs or GCNs for prediction (e.g., latency estimation) or classification (e.g., traffic slicing), they do not treat graph data itself as the target of generative modeling. Instead, GANs, VAEs, and diffusion models are predominantly applied to tabular, time-series, spatiotemporal (traffic loads, mobility traces, sensor signals), or visual data (images, 3D images), leaving the intrinsic graph structure of communication networks underutilized.

\subsection{Graphs for Computer Networks} Graphs are a fundamental data structure in communication networks, where nodes represent network entities and edges capture physical, logical, or functional interactions among them. As networks become increasingly dynamic and large-scale, graph-based models have become a central approach for understanding topology evolution and traffic dynamics. A substantial body of work has therefore explored learning-based methods, particularly GNNs \cite{shen2022graph,9846958} to model communication graphs for detection \cite{bharathi2025graph, sefer2025anomaly}, optimization \cite{li2014dynamic}, and autonomous management tasks \cite{aykurt2023autonomous}.

\subsubsection{Graph-learning in backbone networks:} Graph learning is particularly important for backbone and wide-area networks because their performance and routing behavior emerge from interdependencies between interconnected autonomous systems (AS), making graph learning models essential for uncovering hidden links, predicting connectivity patterns, or understanding network dynamics. For example, recent research applies a graph-based link prediction framework that formulates unseen AS-level connectivity as a matrix completion problem enhanced with a neural generalized matrix factorization (GMF) model and AS-specific side-information, enabling expressive latent graph embeddings for accurate inference of missing links~\cite{11164372}. By treating the Internet’s AS-level topology as structured graph data, the method leverages correlations in hop-count patterns and routing constraints to reveal hidden connectivities. Similarly, another study applies a graph-based behavioral inference framework that learns AS-level routing preferences by combining t-SNE–driven feature clustering and XGBoost decision-tree models to classify special AS–AS affinity links based on structural graph features such as customer cones, path positions, and Internet exchange points (IXPs) co-location~\cite{11044520}. By treating the Internet’s AS topology as a richly attributed graph, the method exploits structural regularities and link-level dependencies to uncover hidden routing behaviors that traditional relationship-based models cannot capture. Another interesting study, RouteNet-Fermi, introduces a custom GNN architecture that models networks as graphs of flows, queues, and links, using a three-stage message-passing mechanism to capture the circular dependencies between these components and accurately predict delay, jitter, and loss across diverse traffic conditions~\cite{10.1109/TNET.2023.3269983}. This study shows that learning network behavior directly from graph structure yields far more expressive models, reinforcing our insight that a realistic backbone network graph generator must also learn topology-aware latent representations, which will be discussed later in Section 2.4. Older graph-based approaches in backbone-network analysis have leveraged probabilistic graphical models~\cite{8856277}, core-subgraph structural inference~\cite{5206358}, and graph-driven link-discovery heuristics~\cite{4569867} to uncover hidden AS-level connectivity and interconnection behavior. 

Indeed, all studies highlight how graph structure is essential for resolving incomplete, noisy, and latent Internet-topology information. However, these methods remain limited by structural assumptions and incomplete representations of AS-level graph semantics, motivating more expressive deep graph generative models, such as DigiGen (will be discussed clearly in the research gaps and lessons learned in Section 2.4). 

\subsubsection{Graph-learning in wireless and ad-hoc networks:} 
Beyond backbone networks, GNNs, graph reinforcement learning (GRL) models and GCNs have also emerged as a major branch of graph learning in wireless networks because they provide a principled way to reason over relational structures and multi-hop dependencies that traditional deep learning architectures cannot capture.

Accordingly, in the recent literature, there are strong contributions that leverage GNNs to learn underlying ad-hoc network topologies. For example, one study introduces a federated GNN framework that models wireless ad-hoc nodes as graph-structured data and applies a hybrid GCN and graph attention network (GAT) architecture to predict optimal communication ranges for low-probability-of-detection operation, while preserving privacy through distributed training~\cite{10208058}. Another study presents a multi-agent deep reinforcement learning (MADRL) routing protocol enhanced with GNNs, where each node uses real-time, event-driven GNN message passing to embed local and multi-hop topological information before making decentralized routing decisions~\cite{11134361}. By modeling the wireless network as a time-varying graph and continuously recomputing node embeddings based on neighborhood changes, the method demonstrates how graph-structured learning enables rapid adaptation to dynamic connectivity. Another approach, called WirelessNet, introduces a heterogeneous message-passing GNN that models radio access networks by encoding base-station and user interactions~\cite{10902045}.  Similarly, another work develops a GNN-based node-deployment framework in which wireless networks are modeled as weighted graphs and a GCN-powered GNN is trained to approximate both the max-flow throughput function and its gradients~\cite{10154469}. These GNN-based approaches demonstrate that explicitly encoding heterogeneous wireless interactions into the graph structure dramatically improves generalization across network configurations. Although these studies focus on learning from existing graphs rather than generating new ones, they motivate us that a graph-generation model must also capture diverse interaction patterns, instead of relying on simplified or homogeneous graph abstractions.

Building on this foundation, GRL integrates these relational representations into decision-making processes, enabling nodes or agents to take actions based on the graph structure surrounding them. In wireless, ad-hoc, and mobile networks GRL allows agents to leverage graph embeddings as state representations. For example, they propose a graph-structured topology control method in which UAV swarms are modeled as dynamically evolving graphs, and a soft actor–critic (SAC)–based reinforcement learning algorithm guides nodes to reposition and reconnect in order to maintain 2-connected, fault-tolerant network topologies~\cite{10472321}. Another study introduces a graph reinforcement learning approach in which local wireless interactions are encoded as multi-hop observation graphs, and a custom GNN-based policy network performs message passing across 1-hop and 2-hop neighbors to jointly optimize routing and power control under decentralized conditions~\cite{10418175}. Similarly, another work proposes a deep recurrent graph network (DRGN) with a temporal gated recurrent unit (GRU) to enable multi-UAV swarms to share neighborhood information, overcome partial observability, and learn decentralized navigation policies via maximum-entropy graph reinforcement learning~\cite{9697395}. By encoding UAV interactions, communication links, and two-hop relational structure directly as graph data, the method shows how spatio-temporal graph reasoning is essential for coverage control.

Another study is particularly important for DigiGen, since they show an unsupervised variational graph autoencoder (VGAE) framework that constructs a k-nearest-neighbor interference graph and maps users into a stochastic latent embedding space, where Gaussian mixture clustering identifies groups of interfering nodes for scalable link activation~\cite{9417216}. By representing wireless interference patterns directly as a graph and learning their latent structure, the method shows how graph embedding–based generative models can also simplify complex resource-allocation tasks, which motivates us to take our approach, where we used Gaussian mixture for probabilistic latent-distribution using MLE. Finally, another approach, GraphComm, introduces a dual–information-bottleneck GNN communication framework in which agents exchange compact latent observations through stacked graph-attention message passing and learn robust multi-round communication policies via variational inference and neighbour-sampling mechanisms~\cite{9490295}. Within wireless and 5G networks, representative examples include dynamic connectivity prediction in 5G and beyond networks \cite{barbosa2025graph}, spatio-temporal traffic forecasting and adaptive resource allocation \cite{ta2022adaptive,patidar2025spatio}, autonomous multi-domain network management \cite{aykurt2023autonomous}, and topology-aware optimization problems such as power control, and routing \cite{zhang2022topology, wang2025topology}. 

Together, as also shown in the current literature, GNNs, GCNs and GRL have demonstrated that graph-structured learning can uncover complex, multi-scale patterns in wireless and ad-hoc networks. Accordingly, these approaches show that meaningful network behaviors often arise from collective, graph-driven interactions, not from isolated nodes or links. As such, they reveal the importance of learning directly from topology, motivating the search for graph-learning models that can move beyond prediction and control toward generating entire topologies that preserve such structural patterns. While these approaches demonstrate the expressive power of graphs (via GNNs or GCNs) for learning over communication graphs, they typically assume that the underlying network topology is given or evolves according to predefined mechanisms.

\endgroup

\begin{table*}[t]
\centering
\caption{Positioning Our Work Within the Overview of Prior Subset Studies and Their Research Focus}
\label{tab:rw_comparison}
\begin{tabular}{lcccccc}
\hline
\textbf{Work} &
\textbf{DT Context} &
\textbf{Generative Model} &
\textbf{Data} &
\textbf{Graph Generation} &
\textbf{Upscaling} &
\textbf{Topology What-if} \\
\hline
Chai et al.~\cite{chai2024generativeAIDT} 
& Yes & GAN / RL & Time-series & No & No & No \\

Erman et al.~\cite{erman2023prediction_ndt} 
& Yes & GAN & 3D Models & No & No & Yes  \\

Tao et al.~\cite{tao2024wirelesstwin} 
& Yes & GAN & Messages & No & No & No \\

Duran et al.~\cite{duran2025gentwin} 
& Yes & LLM(Llama) & Knowledge Graphs & Partial & No & Yes\\

Gebreab et al.~\cite{gebreab2024_3dmodel} 
& Yes & 2D Diffusion Model & 3D Assets & No & No & No \\

Savaglio et al.~\cite{savaglio2025edgecloud} 
& Yes & Hybrid GenAI & Sensor Data & No & No & No \\

\hline
Su\'arez-Varela et al.~\cite{9846958} 
& No & GNN & Communication Graphs & features & No & Yes \\

Barbosa et al.~\cite{barbosa2025graph} 
& No & GCN & Graphs & Connectivity & No & No \\

Patidar et al.~\cite{patidar2025spatio} 
& No & GNN-Based & Traffic Graphs & No & No & No \\

\hline
GraphRNN~\cite{you2018graphrnn} 
& No & Autoregressive & Graphs & Yes & No & Yes \\

NetGAN~\cite{bojchevski2018netgan} 
& No & GAN & Graphs (Walks) & Yes & No & Yes \\

DiGress~\cite{vignac2022digress} 
& No & Diffusion & Graphs & Yes & No & Yes \\

DGGI~\cite{vinicius2024dggi} 
& No & Deep Graph Gen. & Backbone Graphs & Yes & No & Yes \\

Dietz et al.~\cite{dietz2023want} 
& No & GAN & WAN Topologies & Yes & No & No\\

Xu et al.~\cite{xu2018graph2seq} 
& No & Seq2Seq & Graphs & Partial & No & No\\

\hline
\textbf{Our Work} 
& \textbf{Yes} & \textbf{Deep Graph Gen.} & \textbf{Network Graphs} & \textbf{Yes} & \textbf{Yes} & \textbf{Yes} \\
\hline
\end{tabular}
\end{table*}

\subsubsection{Graph generation in communication networks}

In contrast to the above graph learning approaches, fewer works explicitly address the problem of generating realistic communication graphs for simulation and evaluation purposes. Dietz et al. \cite{dietz2023want} compare traditional topology generators with GAN-based models for wide-area network generation, showing that learned generators can more accurately reproduce graph-level and performance-related metrics. \textcolor{black}{Another notable exception is the DGGI study \cite{vinicius2024dggi}, which trains a deep generative model on the IGraphs dataset of intra-AS subgraphs. DGGI achieves up to 98\% improvement over traditional Barabási--Albert generators in reproducing real Internet graph statistics, offering a more realistic source of synthetic backbone topologies for evaluating routing strategies. As far as we can determine, this remains the only example of a truly deep graph generative model applied to communication networks. However, its scope is restricted to core networks based on a single dataset; it does not scale to the thousands of nodes typical in mobile or dense IoT environments, its experimental setup and baselines remain limited, and its computational overhead makes it unsuitable for large-scale DT environments. Most importantly, this work is not framed within a DT context and does not address the requirements of DT-driven network simulation and management.}

\begingroup

\begin{figure*}[ht!]
    \centering
    \includegraphics[width=0.8\linewidth]{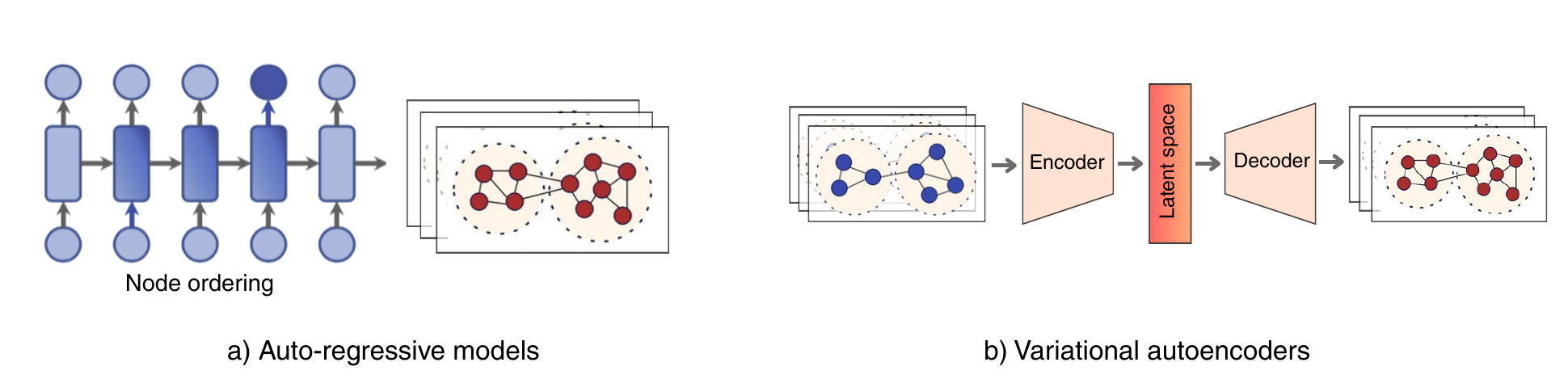}

    \vspace{3mm}
        
    \includegraphics[width=0.8\linewidth]{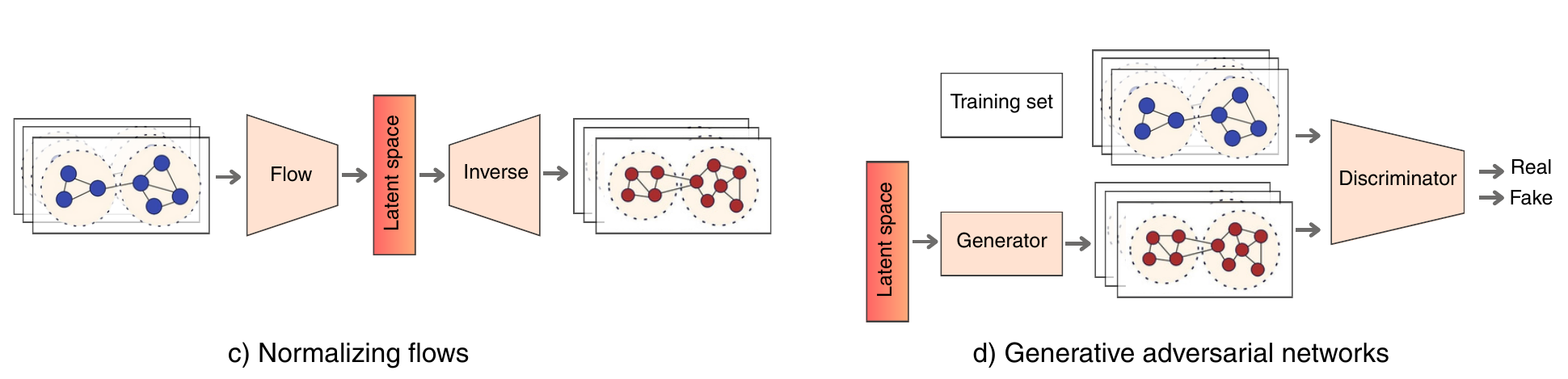}
    
    \vspace{6mm}
    
    \includegraphics[width=0.8\linewidth]{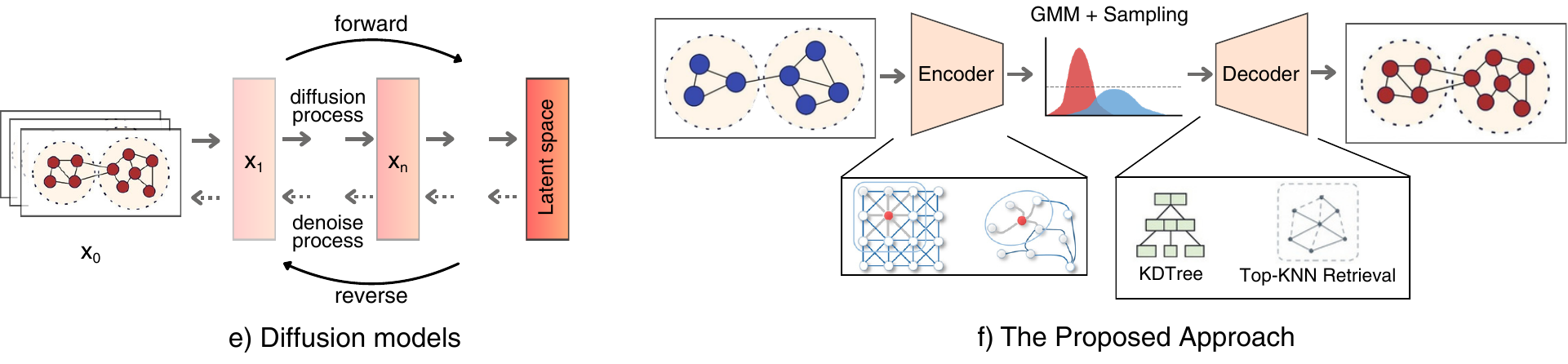}
    
    \caption{An overview of deep graph generative AI models: a) auto-regressive models, b) variational autoencoders, c) normalizing flows, d) generative adversarial networks, e) diffusion models, and f) our proposed approach for digital twin networks, DigiGen}
    \label{fig:overview}
\end{figure*}

\subsection{Graph Generative Models} \label{sec:overview}
As the third line of related work, we also review deep graph generative models, which aim to learn the underlying distribution of graph structures and generate new topologies that preserve important structural patterns. This research direction has expanded rapidly in recent years, but it has been largely developed outside DT context, primarily driven by applications in drug discovery, molecular chemistry, social networks, and limited Internet topology analysis. To contextualize our architectural design, modeling decisions, and experimental baselines, we summarize the five major families of deep graph generative models in Fig.~\ref{fig:overview}a–e, followed by our graph generation architecture that designed for DTs in Fig.~\ref{fig:overview}f. We reviewed several deep graph generative models better suited to communication networks and digital twins, while a comprehensive survey of deep graph generative models can be found in \cite{zhu2022a}.

\subsubsection{Auto-regressive Models}
Auto-regressive models represent one of the earliest and most intuitive families of deep graph generative models, characterized by their sequential modeling of graph construction. A graph \(G\) is generated by following a specific
node ordering \(\pi\). The probability of the whole graph, written as \(p(G_{\pi})\),
is expressed as a product of conditional probabilities over all \(N\) nodes.
At step \(i\), the model generates the next node in the ordering, denoted \(G_{\pi_i}\),
along with its edges to previously generated nodes. This decision is conditioned
on the partial graph already constructed, written as \(G_{\pi_{<i}}\).
Thus, \(p(G_{\pi_i} \mid G_{\pi_{<i}})\) represents the probability of adding the
\(i\)-th node and its connections given everything generated so far. By multiplying
these conditional probabilities across all steps, the model defines the full joint
distribution over the graph under ordering \(\pi\) as follows:

\begin{equation}
    p(G_{\pi}) = \prod_{i=1}^{N} p(G_{\pi_i} \mid G_{\pi_{<i}})
\end{equation}

where each step predicts the next node or edge conditioned on the current partial graph. Auto-regressive models require an explicit node ordering, commonly obtained via breadth-first search (BFS), as in GraphRNN \cite{you2018graphrnn}. Another representative model from this family, DeepGMG \cite{li2018learning}, in contrast, replaces the RNN architecture with a graph neural network (GNN) at each step to determine the next action, but still adheres to the same sequential generation philosophy. GRAN \cite{liao2020efficientgraphgenerationgraph}, on the other hand, tries to avoid the slow step-by-step process of older models by generating groups of nodes at once. It uses an attention mechanism to learn how these nodes relate to each other, which helps it to make bigger graphs than earlier auto-regressive models. 

Although GRAN can generate larger graphs than earlier auto-regressive models, auto-regressive models are not suitable for DT networks because they generate graphs one step at a time, making them too slow and too costly for the large, complex topologies common in communication and IoT systems. Their dependence on a fixed node ordering also breaks the permutation-invariant nature of network graphs, which leads to instability and inconsistent results.

\subsubsection{Variational Autoencoders (VAE)}
VAE-based graph generators learn a continuous latent space for graphs and decode new structures from this space in a single step. Early models such as GraphVAE \cite{simonovsky2018graphvaegenerationsmallgraphs} encode an input graph with a GNN and reconstruct the full adjacency matrix at once. While this one-shot decoding is simple and fast, it introduces strong assumptions: edges are treated as nearly independent, node identities are fixed to predefined slots, and the decoder must predict an \(N_{max} \times N_{max}\) adjacency matrix. Therefore, such designs restrict VAEs to very small graphs, typically no more than a few dozen nodes \cite{zhu2022a}. Later variants, including Graphite \cite{grover2018iterative} and junction-tree VAEs \cite{jin2018junction}, improve permutation handling and scale to somewhat larger graphs, but the fundamental bottleneck remains. VAE decoders struggle to model the rich dependencies present in realistic network topologies. Consequently, for DT networks, which involve large, heterogeneous, and highly structured graphs, VAE models become impractical. Their adjacency-matrix decoders do not scale, their latent spaces overlook global structural patterns, and their independence assumptions make them unable to reproduce the multi-scale dependencies required in DT environments.

\subsubsection{Normalizing Flows}
Normalizing flow models learn an invertible mapping between graphs and latent variables, enabling exact likelihood computation and smooth latent-space manipulation. Flow-based methods like GraphNVP and MoFlow apply a series of invertible transformations to node and edge features to model the full joint distribution of a graph \cite{zang2020moflow, zhu2022a}. Because each transformation must be bijective and have a tractable Jacobian, normalizing flow architectures impose strong structural constraints on how graph information is encoded and decoded. In practice, these constraints force  normalizing flow models to operate on fixed-size graph representations and often treat node and edge tensors as dense matrices. This makes them computationally heavy and memory-intensive \cite{zhu2022a}. Moreover, flow-based graph generators struggle with global structural dependencies. They typically apply transformations elementwise or in small blocks, which makes it difficult to capture community patterns, hierarchical regions, or long-range behaviors that are characteristic of real network topologies. For DT network scenarios, these limitations become critical. Therefore, this family of deep graph generative models is excluded from the baseline comparisons in this study.

\subsubsection{Generative Adversarial Networks (GANs)}
GAN-based graph generators learn to produce synthetic graphs through an adversarial game between a generator and a discriminator. Early models such as MolGAN~\cite{de2018molgan} operate in a one-shot manner, predicting node features and adjacency matrices simultaneously. While this avoids sequential generation, designing effective discriminators for graph data is challenging and GAN training often becomes unstable. Only a few GAN variants exist for general graphs, and most focus on molecular structures with fewer than 30 nodes~\cite{zhu2022a}. In the context of DT networks, where graphs are large, heterogeneous, and structurally diverse, one-shot GAN-based methods that predict a full adjacency matrix are not practical. From this family, we therefore include only NetGAN~\cite{bojchevski2018netgan} in the baseline comparison, since it learns the distribution of random walks over a single input graph instead of generating the adjacency matrix directly, which allows it to scale to graphs with thousands of nodes.

\subsubsection{Diffusion Models}
Diffusion models, on the other hand, introduce a different generative mechanism. They gradually corrupt a graph with noise and then learn to reverse this process to recover a clean structure. Early approaches like EDP-GNN \cite{niu2020edpgnn} brought score-based diffusion to graphs by estimating the gradient of the data distribution, while GDSS \cite{jo2022gdss} extended the idea to a continuous-time formulation, allowing smoother denoising trajectories. More recent work, such as DiGress \cite{vignac2022digress}, applies discrete diffusion directly to edges and node features, interpreting the generative process as a discretized partial differential equation. These models produce stable samples and capture richer structural variations than VAEs or GANs \cite{liu2023generative}.

Despite these advances, current diffusion models remain limited to moderate graph sizes, typically molecules or medium-sized graphs with only a few dozen nodes. However, they remain a promising direction because they offer stable generation and the ability to capture complex structural variations through iterative denoising. Their designs are conceptually well aligned with dynamic and evolving graphs, which are common in DT environments. Even though today’s diffusion models are not yet designed for the size control and fast generation required by DT networks, future variants may overcome these barriers. For this reason (and to illustrate how this emerging family performs relative to established methods) we include diffusion models in our baseline comparison.

Recent scalable variants of this diffusion model family are often described as graph transformer and diffusion hybrids. A graph transformer is a neural architecture rather than a separate generative family~\cite{ying2021graphormer} and it becomes generative only when it is placed inside a generative process, for example as the denoising network of a diffusion model. Two baselines used in this study are already such hybrids, which is the denoiser of DiGress~\cite{vignac2022digress} is a graph transformer, and Pard~\cite{zhao2024pard} combines block-wise autoregressive generation with discrete diffusion through a higher-order graph transformer. Other variants reduce the size limitation by keeping the denoising step sparse, as in EDGE~\cite{chen2023edge} and SparseDiff~\cite{qin2023sparsediff}, or by generating a large graph from sampled subgraphs, as in SaGess~\cite{limnios2023sagess}. These designs are promising, but generation stays iterative and none of them provides an explicit control parameter for producing a topology larger than the observed network. Scalable generation with controllable graph size therefore remains open, and it defines one of the scopes of this work.
\subsection{Research Gaps and Lessons Learned}

\endgroup

The comparative summary in Table~\ref{tab:rw_comparison} highlights several important lessons from the existing literature. For clarity, we divide the table into three main blocks, corresponding to the three research directions reviewed in this section: generative AI for digital twins, graphs for communication networks, and graph generative models. Based on this review, we found the following key lessons:

\begin{itemize}
    \item Current DTs rely on parameter generation (e.g., traffic loads, KPIs) over static graphs rather than graph generation. This ignores how networks actually evolve, scale, or fail.
    \item Existing generative DT frameworks test different data scenarios, but not different topology scenarios. They cannot explore ``what if the network layout changes?", something graph generative models naturally provide.
    \item Despite progress in mapping and analyzing Internet backbone topology, existing graph-based approaches mainly rely on fixed structural rules, localized heuristics, or deterministic inferences that cannot fully capture the complex AS-level connectivity. A graph generation model for backbone networks therefore must (i) learn expressive node embeddings that incorporate multi-hop structural signals, (ii) model the underlying distribution of these embeddings rather than rely on manually defined assumptions, and (iii) reconstruct large-scale topologies using principles that preserve structural regularities such as hierarchy, clustering, and connectivity preferences.
    \item Although diffusion models, graph transformers, and autoregressive graph generators have advanced, none have been integrated into DT pipelines. To the best of our knowledge, it is still unclear how modern deep generative AI could benefit network DT construction, scenario generation, or DT-based optimisation when the underlying data is graph-structured, like IoT networks, mobile networks, wireless networks, backbone networks or CPSs.
    \item Unlike generating graphs of similar size, upscaling requires producing much larger graphs while preserving global structural patterns such as community structure and connectivity constraints. This is especially challenging because many graph generators rely on sequential constructions that are inherently limited to generating graphs with at most the same number of nodes of the input graph. In addition, models are often trained on restricted graph sizes, making generalization to larger networks difficult, while computational costs increase rapidly. These limitations explain why most prior work does not explicitly address upscaling in communication network settings.
\end{itemize}

These lessons indicate a clear research gap at the intersection of computer networks and deep graph generation. Motivated by these findings, our work bridges this gap by introducing scalable topology generation and graph upscaling for DTs. This allows digital twins of these networks to reason not only about the system parameters but also about the underlying network structures. Unlike other graph generative models, \textbf{DigiGen is a latent-space, non-autoregressive probabilistic graph generative model that uses a random walk encoder only for embedding extraction, then applies MLE-based sampling and geometric KD-Tree reconstruction. The learned component is therefore the embedding step, while the sampling and reconstruction steps are probabilistic and geometric. This approach makes it particularly suitable for large-scale network topologies and upscaling} that will be discussed in the upcoming section and analyzed with the experimental results in Section~\ref{sec:experiments}.

\begin{figure*}
    \centering
    \includegraphics[width=\linewidth]{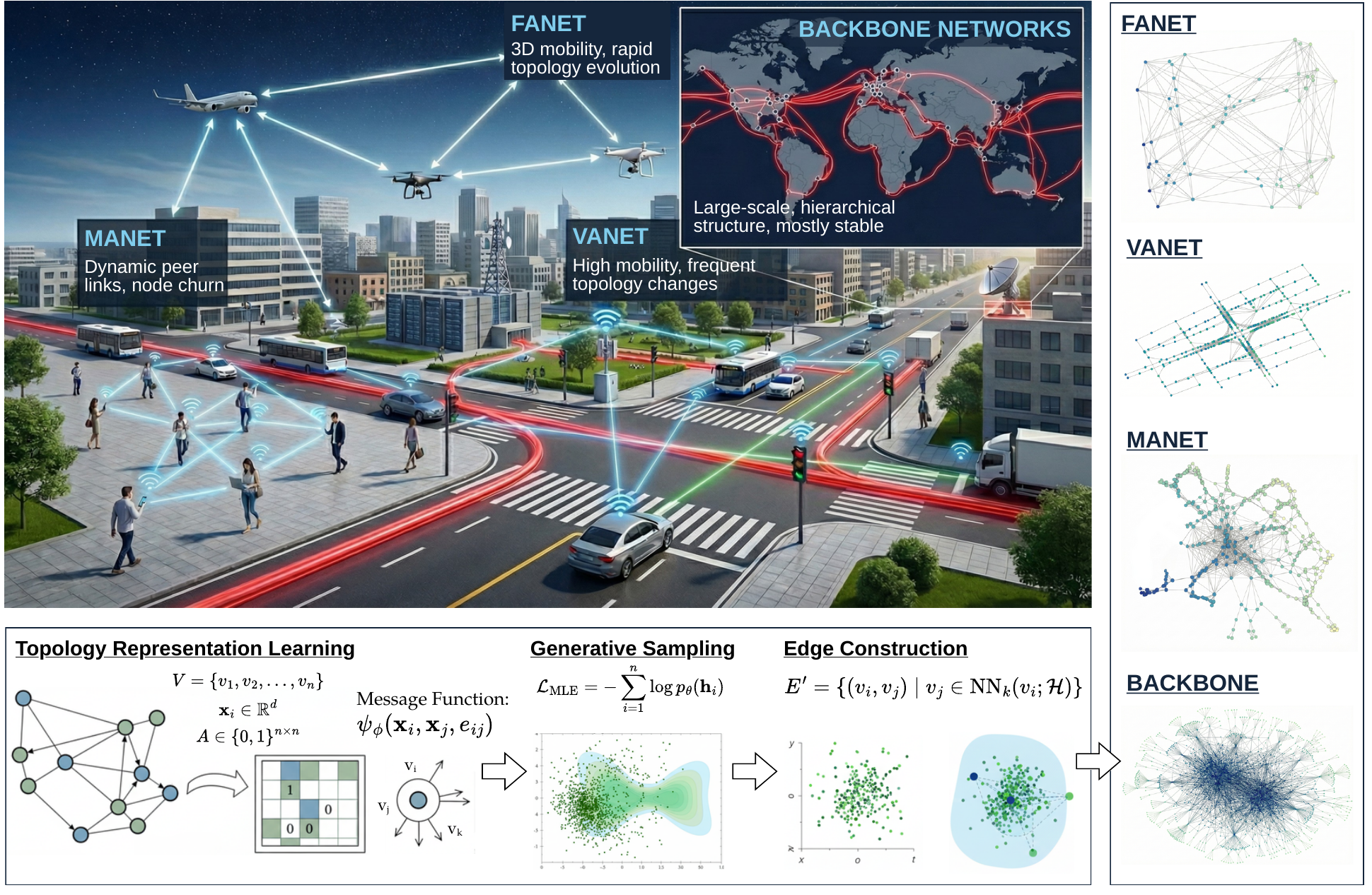}
    \caption{The proposed DigiGen framework and use cases with four illustrative topologies and their characteristic in terms of graph formation and structure.}
    \label{fig:framework}
\end{figure*}

\section{THE PROPOSED APPROACH: DigiGen} \label{sec:method}
In this section, we present DigiGen, a non-autoregressive, embedding-based generative model developed for large-scale graph generation in digital twin networks. As discussed in the previous section, sequence-driven, autoregressive, and diffusion-based models have limitations that prevent them from working effectively with digital twin networks. Unlike existing graph generative models (mostly designed for molecules, proteins, or social networks) DigiGen learns a continuous embedding distribution over nodes and reconstructs network structures directly from these latent representations, making it suitable for communication networks. The main idea is to approximate the underlying network structure through node embeddings, apply maximum likelihood estimation (MLE) for node sampling, and use geometric neighbor search (via KDTree) to form edges between nodes in a topologically consistent way.

As seen in Fig. \ref{fig:framework}, four different network topologies are presented, each with its own topological structure and characteristics. At the bottom of the figure, three main steps illustrate how DigiGen learns these topologies and generates new graphs. Before discussing the technical details, the next subsection briefly reviews these four topologies to clarify the type of data our graph generative model is designed to handle, and then introduces the technical contribution of DigiGen.

\subsection{From Communication Networks to Networks}
Generative models today are dominated by text, audio, and image data \cite{feuerriegel2024generative}. As a result, most generative AI research focuses on language modeling, speech synthesis, image generation, or 3D content creation. In contrast, graph-structured data receives much less attention, even though many real systems can be represented as graphs \cite{zhu2022a}.

Graphs (or networks) appear in many fields. Molecules and proteins are graphs \cite{jin2018junction, Morris2020TUDatasets}. Social networks, citation networks, power grids, transportation systems, and knowledge graphs all rely on graph structures \cite{Yang2016Planetoid, zhu2022a}. These graphs have been studied for decades, and some deep graph generation models were also developed to handle them, as discussed in Section \ref{sec:overview}. But these models are mostly trained on small graphs with simple patterns \cite{you2018graphrnn}. They do not reflect the size, dynamics, or constraints of communication networks.

Communication networks are fundamentally different. They are large, dynamic, location-dependent, and often governed by physical or geometric constraints. To understand what this means, we look at four network types that frequently appear in digital twin studies: vehicular ad hoc networks (VANETs), mobile ad hoc networks (MANETs), flying ad hoc networks (FANETs), and backbone networks. Each is a graph, but each behaves very differently from the graphs used in standard generative modeling.

\subsubsection{Vehicular Ad Hoc Networks} In a VANET, the most straightforward way to build the graph is to let nodes represent vehicles and edges represent wireless links \cite{10173714}. The topology is shaped by roads, so the graph follows linear paths with intersections. Vehicles form small clusters in traffic, and links appear or disappear as vehicles move. The road geometry imposes strong spatial constraints, which makes the graph highly structured but also highly dynamic.

\subsubsection{Mobile Ad Hoc Networks}
In a MANET, nodes are personal devices carried by people. The nodes are scattered randomly and form loose, irregular clusters. There is no fixed infrastructure, and the graph changes as people move, gather, or separate. Physical obstacles such as walls may block signals and create certain connectivity patterns, but overall the topology has less geometric structure and more randomness compared to VANETs.

\subsubsection{Flying Ad Hoc Networks}
A FANET consists of unmanned aerial vehicle (UAV) or drones operating in 3D space. The graph is sparse and spread over a large area. Links are often long-range because drones have line-of-sight connectivity. There are fewer clusters, and node mobility is higher than in both VANETs and MANETs. The topology changes quickly and unpredictably.

\subsubsection{Backbone Networks}
A backbone network is very different from the three ad-hoc networks. It is mostly static, carefully engineered, and designed. It has a dense core of highly connected routers for redundancy, with branches extending outward in a hierarchical pattern. It is structured, reliable, and stable because it forms the core of the Internet.

The next sections present DigiGen’s analytical contributions step by step, as shown at the bottom of Fig. \ref{fig:framework}: topology representation, generative sampling, and edge construction.

\subsection{Topology Representation Learning}
Given an undirected graph $G = (V, E)$ where $V = \{v_1, v_2, \dots, v_n\}$ represents the node set and $E \subseteq V \times V$ the edge set. The adjacency matrix is denoted as $A \in \{0, 1\}^{n \times n}$, where $A_{ij}=1$ if $(v_i,v_j)\in E$ and $0$ otherwise. All datasets used in this paper are undirected, so $(v_i,v_j) \in E$ implies $(v_j,v_i) \in E$ and $A$ is symmetric. The formulation can be extended to directed graphs by keeping the nearest neighbour relation of Section~\ref{sec:method}.4 asymmetric, but this case is not studied here. DigiGen first encodes each node into a continuous latent representation. 
The encoder is node2vec~\cite{grover2016node2vec}, which learns an embedding $\mathbf{h}_i \in \mathbb{R}^{d}$ for every node directly from the graph structure. Second order random walks are sampled from each node, and the embeddings are trained with the skip gram objective.

\begin{equation*}
\max_{\{\mathbf{h}_i\}} \sum_{v_i \in V} \sum_{v_j \in \mathcal{N}_S(i)} \log \Pr(v_j \mid \mathbf{h}_i),
\end{equation*}

where $\mathcal{N}_S(i)$ contains the nodes that appear close to $v_i$ in the sampled walks, and $\Pr(v_j \mid \mathbf{h}_i)$ is a softmax over $\mathbf{h}_j^{\top}\mathbf{h}_i$ that is approximated by negative sampling. We use a random walk encoder rather than a message passing network because the topologies studied here do not carry node attributes. In this way, the light encoder keeps the training cost low on large graphs as well. The rest of DigiGen depends on the embeddings only through their coordinates, so any encoder that returns a $d$-dimensional vector per node can replace node2vec. We did not study how the choice of encoder affects the generated topologies, and we leave this comparison to future work. The resulting embeddings $\{\mathbf{h}_i\}_{i=1}^n$ capture both local topology and higher-order dependencies in $G$.  These node embeddings are the foundation for the generative process that follows.

\subsection{Generative Sampling}
To enable generative sampling, DigiGen models the distribution of latent node embeddings using maximum likelihood estimation (MLE). Let $\mathbf{h}_i \in \mathbb{R}^d$ denote the latent embedding of the $i$-th node produced by the encoder, and let $p_\theta(\mathbf{h})$ represent a parametric probability density over the embedding space with learnable parameters $\theta$. The goal is to approximate the empirical distribution of node embeddings by fitting $p_\theta$ via MLE. The corresponding objective is
\begin{equation}
\mathcal{L}_{\text{MLE}}
= - \sum_{i=1}^{n} \log p_\theta(\mathbf{h}_i),
\end{equation}
where $p_\theta$ is instantiated using a multivariate Gaussian mixture model. Optimizing this objective ensures that $p_\theta$ captures the underlying density structure of the latent space.

Once the parameters $\theta$ are learned, DigiGen can generate new node embeddings
\begin{equation}
\tilde{\mathbf{h}}_k \sim p_\theta(\mathbf{h}), \quad k = 1, \ldots, m,
\end{equation}
where $\tilde{\mathbf{h}}_k \in \mathbb{R}^d$ denotes the embedding of the $k$-th generated node, and $m$ specifies the number of new nodes to introduce during graph generation. The choice of $m$ sets the number of sampled nodes and therefore controls graph upscaling, subject to the post-processing described in Section~\ref{sec:method}.4.

\subsection{Edge Construction}
After generating the new node embeddings, DigiGen constructs the graph topology using a spatial proximity-based approach inspired by geometric graph generation. 
Let $\mathcal{H} = \{\tilde{\mathbf{h}}_1, \ldots, \tilde{\mathbf{h}}_m\}$ denote the sampled set of embeddings. 
To form edges, DigiGen builds a KDTree over $\mathcal{H}$ and connects each node to its $k$ nearest neighbors in the latent space:
\begin{equation}
E' = \{(v_i, v_j) \mid v_j \in \text{NN}_k(v_i; \mathcal{H})\},
\end{equation}
where $\text{NN}_k(v_i; \mathcal{H})$ returns the $k$ nearest neighbors of node $v_i$ in the latent space. The set $E'$ contains candidate pairs, from which the final edges are selected in the next step.
This geometric approach implicitly preserves the topological smoothness of the latent manifold, ensuring that nodes with similar embedding characteristics remain connected in the generated graph.

The resulting adjacency matrix $\tilde{A}$ is defined as:
\begin{equation}
\tilde{A}_{ij} = \tilde{A}_{ji} =
\begin{cases}
1, & \text{if } \big((v_i, v_j) \in E' \lor (v_j, v_i) \in E'\big) \land  s_{ij} > \tau,\\
0, & \text{otherwise.}
\end{cases}
\end{equation}
Here $s_{ij} = \tilde{\mathbf{h}}_i^{\top} \tilde{\mathbf{h}}_j$ is the similarity of a candidate pair and $\tau$ is a threshold that controls the edge density of the generated graph. Applying a strictly increasing function to $s_{ij}$, such as the logistic function, only rescales $\tau$ and leaves the resulting edge set unchanged. The $k$ nearest neighbour relation is not symmetric, so an edge is created when either direction appears in $E'$, which makes $\tilde{A}$ symmetric and consistent with the undirected datasets used in the experiments. After $\tilde{A}$ is formed, isolated nodes are removed, so the generated graph contains at most $m$ nodes. 

While a guarantee for KDTree reconstruction preserving graph connectivity is difficult to prove in general, we can look at how points connect based on distance in the latent space. For points sampled independently from a density, connecting each point to its $k$ nearest neighbors yields a graph that becomes connected with high probability once $k$ grows on the order of $\log m$ \cite{balister2005connectivity}. In our setting, connectivity can fail when the fitted mixture model $p_\theta$ has well-separated components. In other words, if $k$ is too small relative to the samples in each component, the graph tends to split into isolated clusters. To prevent this, we set $k$ using the average degree $\bar{d}$ of the input graph, ensuring it satisfies this $\log m$ scaling requirement to maintain an edge density close to the observed data and guarantee proper connectivity.

When we compare this edge construction approach with the current latent space network models, such as graphon models~\cite{lovasz2006limits}, DigiGen can be read as a learned latent position model. In such models every node has a position in a latent space, and the edges depend on the positions of their nodes (i.e., endpoints)~\cite{hoff2002latent}. The classical formulations fix a parametric link function and estimate the positions from a single observed adjacency matrix. Instead, our approach learns the positions with a random walk encoder, fits a density $p_\theta$ over them, and samples new positions, which is what allows a generated graph to have a different size from the observed one. The link rule of Eq.~(4) and Eq.~(5) uses an inner product score, as in random dot product graphs~\cite{athreya2018statistical}, restricted to the $k$ nearest neighbours, so the output is a random geometric graph whose points follow the fitted mixture instead of a uniform density~\cite{penrose2003random}.

Overall, by operating in the latent embedding space, this procedure preserves local smoothness and global connectivity patterns without relying on autoregressive edge prediction.
\begin{figure*}
    \centering
    \includegraphics[width=\linewidth]{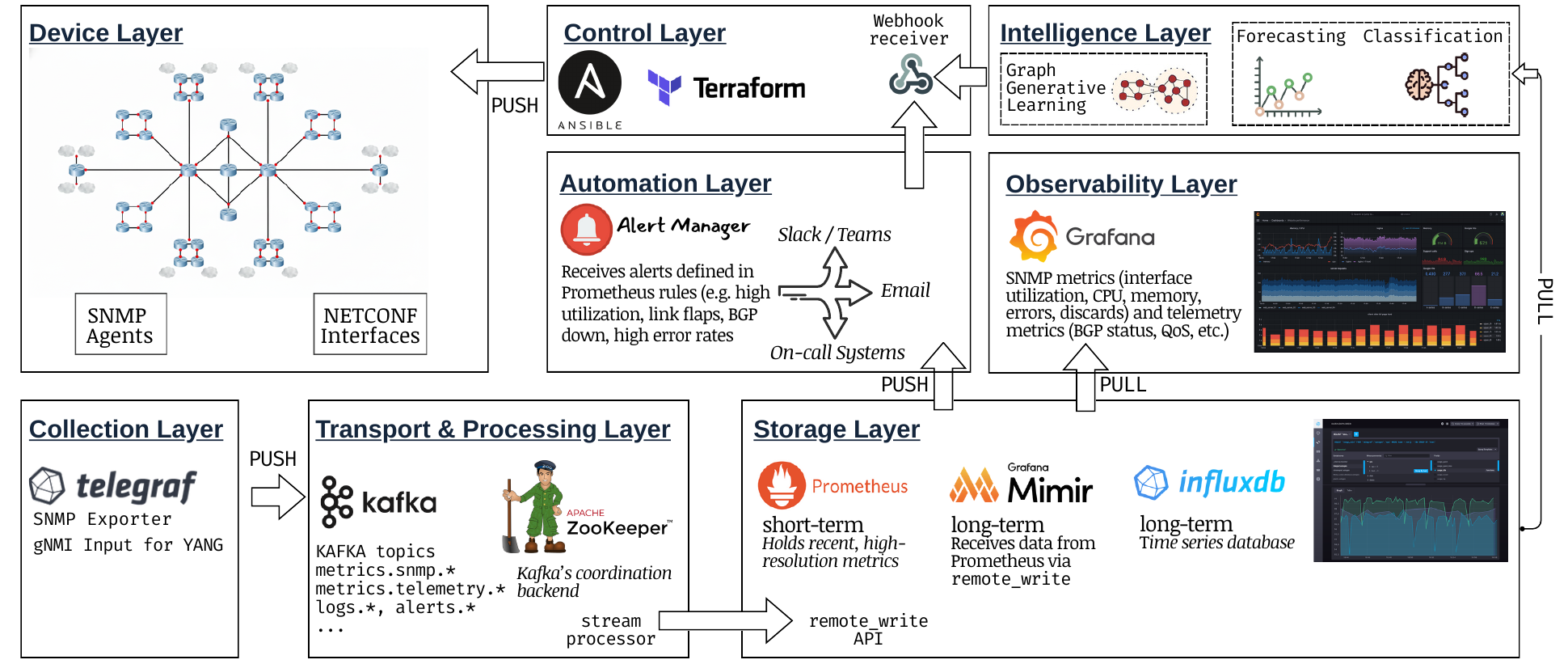}
    \caption{The high-level architecture of the digital twin data pipeline used for backbone networks in DigiGen.}
    \label{fig:data-pipeline}
\end{figure*}

\subsection{Digital Twin and What-if Analysis}\label{sec:upscaling}
With these three main steps (topology representation, generative sampling, and edge construction), DigiGen can generate synthetic, structurally consistent graphs, enabling the creation of digital twins even for large-scale networks. Below, we explain two key aspects of DigiGen: (1) its ability to generate alternative topology scenarios (such as what-if analysis in digital twins) and (2) its adaptation to backbone networks when generating graphs.

\subsubsection{Scenario Generation}
Through controlled sampling of the latent space or targeted perturbation of node embeddings, DigiGen can generate ``what-if'' scenarios such as link failures and network expansion or shrinkage. These alternative network states can then be used by downstream tasks such as load forecasting or traffic classification to evaluate how the system behaves under different operating conditions.

A key advantage of DigiGen for digital twin applications is that a scenario is applied to the sampled latent embeddings before edge construction, instead of editing the topology directly. Let $\mathcal{H} = \{\tilde{\mathbf{h}}_1, \ldots, \tilde{\mathbf{h}}_m\}$ be the embedding set drawn in Eq.~(3) and let $\Delta$ be a scenario specification. A perturbation operator $\Psi$ maps this set to a new embedding set, which is then passed to the same edge construction step used in the normal generation path:
\begin{equation}
    \mathcal{H}' = \Psi(\mathcal{H}; \Delta),
    \qquad
    \tilde{A}' = \mathrm{KDTree}_k(\mathcal{H}'),
\end{equation}
where $\mathrm{KDTree}_k(\cdot)$ denotes the $k$ nearest neighbour construction of Eq.~(4) and Eq.~(5). Because $\Psi$ acts on the sampled embeddings and not on the model parameters, a new scenario does not require retraining. In this paper, we evaluate the size control instantiation $\Delta = m'$, where $\Psi$ returns $m'$ embeddings by drawing additional samples from $p_\theta(\mathbf{h})$ when $m' > m$, and by discarding sampled embeddings when $m' < m$, while the core embeddings of Section~\ref{sec:method}.5.2 are always kept. Other instantiations use the same interface, for example, removing embeddings to represent node failures or changing $k$ to represent denser or sparser connectivity. These cases are not evaluated in this paper and are left for future work.

Moreover, applying $\Psi$ repeatedly produces a sequence of topology scenarios. But these are independent snapshots. DigiGen does not model the temporal correlation between consecutive states, so it does not predict how a particular network will evolve. Temporal topology generation is also outside the scope of this paper. Furthermore, the proposed generative model can produce realistic upscaled or downscaled networks (as demonstrated in 
Section~\ref{sec:experiments}), preserving the statistical properties of the original graph while enabling controllable structural modifications via the parameter $m$. Since DigiGen's generation process is embedding-driven and non-autoregressive, it scales efficiently to large networks, making it well-suited for large communication networks.

\subsubsection{Preserving Core Networks During Generation}
Unlike ad hoc networks, backbone networks have two main components: \textit{the core network} and \textit{the access (or mobile) network}. The core network contains high-capacity, low-latency routers that interconnect different subnetworks. Keeping these core nodes intact during generation is important because backbone topologies change slowly, and losing them can harm downstream digital twin tasks such as classification or forecasting. However, generative graph models are stochastic by nature, and they offer no built-in guarantee that core nodes will be preserved, which makes them unsuitable for digital twin backbone networks.

To address this issue, we propose a core node preservation mechanism that ensures the generated graphs maintain a realistic backbone topology. Let $\mathcal{C} = \{ \mathbf{z}_c^1, \mathbf{z}_c^2, \ldots, \mathbf{z}_c^{|\mathcal{C}|} \}$ denote the set of embedding vectors corresponding to the core nodes in the input (real) graph. After the MLE-based sampling step, we obtain a set of generated embeddings $\tilde{\mathcal{Z}} = \{ \tilde{\mathbf{z}}_1, \tilde{\mathbf{z}}_2, \ldots, \tilde{\mathbf{z}}_{\tilde{n}} \}$ drawn from the learned distribution $p(\mathbf{z})$, which is the same sampled embedding set $\mathcal{H}$ used in Section~\ref{sec:method}.4.

For each core node embedding $\mathbf{z}_c^i \in \mathcal{C}$, we compute its nearest generated embedding using Euclidean distance:

\begin{equation}
d_{\min}^i = \min_{\tilde{\mathbf{z}}_j \in \tilde{\mathcal{Z}}} \| \mathbf{z}_c^i - \tilde{\mathbf{z}}_j \|_2.
\end{equation}

If $d_{\min}^i \leq \epsilon$, where $\epsilon$ is a predefined similarity threshold, we consider the corresponding generated embedding $\tilde{\mathbf{z}}_j$ to adequately represent the core node, and thus no explicit replacement is necessary. Otherwise, if the distance exceeds the threshold, we explicitly insert $\mathbf{z}_c^i$ into the generated embedding set:

\begin{equation}
\tilde{\mathcal{Z}}' = \tilde{\mathcal{Z}} \cup \{\mathbf{z}_c^i \mid d_{\min}^i > \epsilon \}.
\end{equation}

This augmentation ensures that the network's structural backbone is preserved while maintaining the statistical properties of the generative process. Once the core node embeddings are integrated into $\tilde{\mathcal{Z}}'$, the KDTree-based edge reconstruction (Section~\ref{sec:method}.4) is applied to establish connectivity among both generated and preserved nodes. The result is a generated network that follows the overall structure of the input topology while keeping its key infrastructure nodes. This allows DigiGen to model hybrid systems where the interaction between core and mobile subnetworks is important, such as backbone networks, 5G/6G networks with base stations, or large-scale IoT communication networks.

\begin{figure*}[ht!] 
    \centering
\begin{tabular}{c @{\hspace{1.5em}} c @{\hspace{1.5em}} c} 
        \textbf{DIMES} & \textbf{MANET} & \textbf{TopologyZoo} \\
        \rule{0pt}{1.5ex} 
        
        \includegraphics[width=0.2\textwidth]{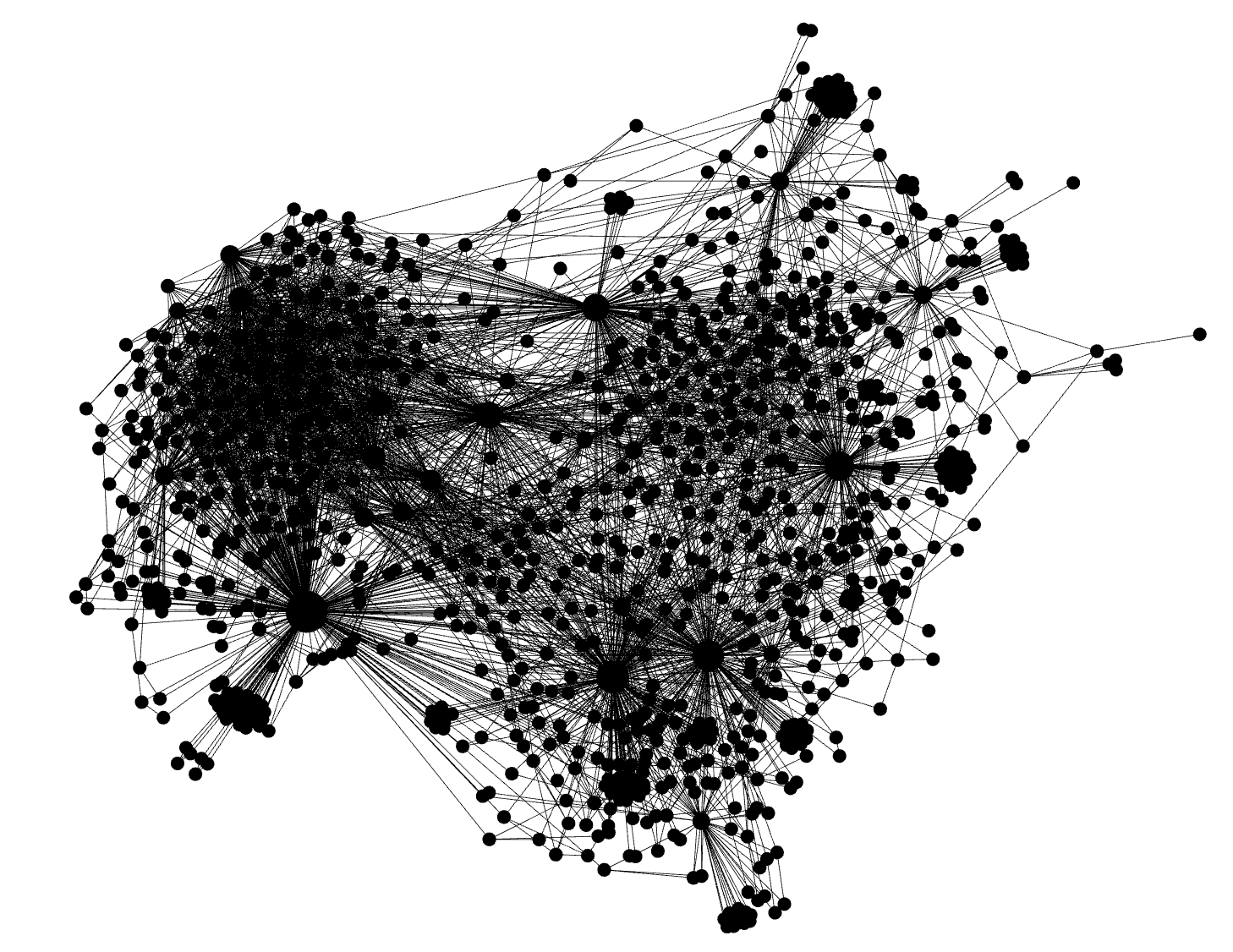} &
        \includegraphics[width=0.18\textwidth]{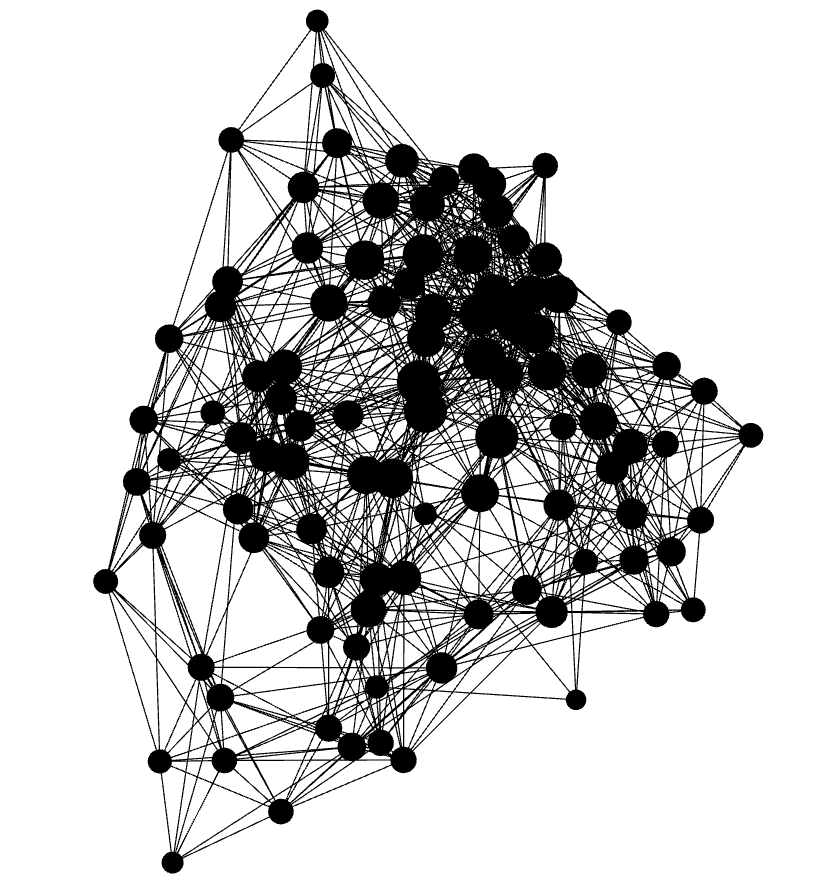} &
        \includegraphics[width=0.2\textwidth]{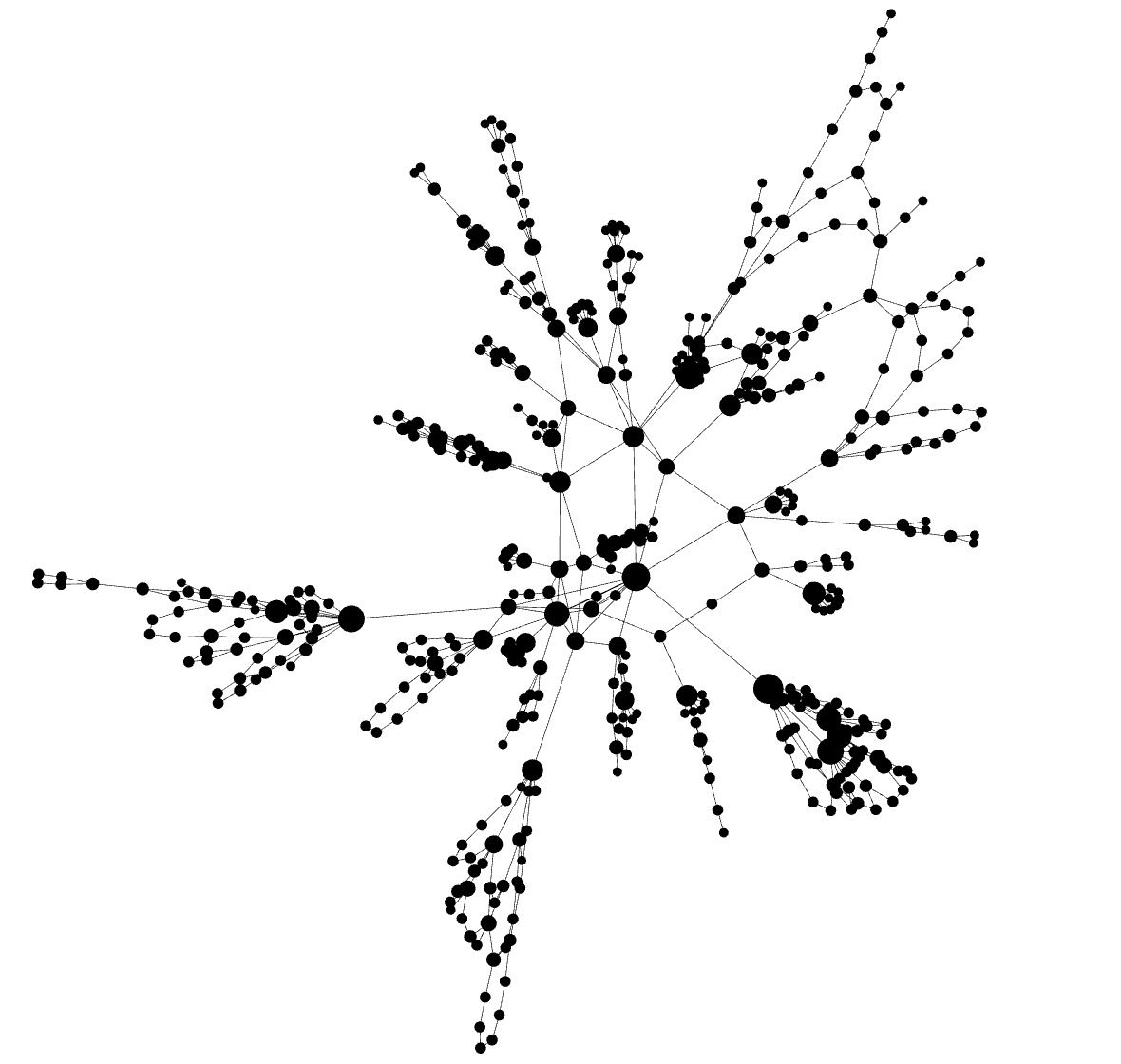} \\
    \end{tabular}
    
    \vspace{0.5cm}

    {
    \setlength{\tabcolsep}{12pt} 
    \begin{tabular}{lccc}
        \toprule
        \textbf{} \hspace{3cm} & \textbf{DIMES} \hspace{4cm}& \textbf{MANET} \hspace{4cm}& \textbf{TopologyZoo} \hspace{4cm}\\
        \midrule
        \# nodes & 1000 & 100 & 463 \\
        \# edges & 4095 & 960 & 620 \\
        Density & 0.008 & 0.193 & 0.005 \\
        Avg. Degree & 8.1900 & 19.2000 & 2.6781 \\
        Avg. Clustering Coefficient & 0.5235 & 0.6104 & 0.1434 \\
        Transitivity & 0.1089 & 0.5668 & 0.1336 \\
        Algebraic Connectivity & 0.4722 & 2.4728 & 0.0126\\
        \bottomrule
    \end{tabular}
    } 
    \caption{Comparison of network metrics across DIMES \cite{shavitt2005dimes}, MANET \cite{gymprathap2025manet} and TopologyZoo \cite{knight2011internet} datasets.}
    \label{fig:network_comparison} 
\end{figure*}

\subsection{Digital Twin Closed-loop Data Pipeline for Networks in DigiGen}

Fig.~\ref{fig:data-pipeline} shows the data pipeline that connects the physical backbone network to the DigiGen digital twin. This is a proof-of-concept model designed for backbone networks, but it can be adapted to other communication networks by adjusting the tools used in each layer. For backbone scenarios, we rely on standard SNMP agents and NETCONF/YANG interfaces to export interface statistics, CPU and memory load, BGP and QoS counters, and configuration state.

The \emph{collection layer} uses Telegraf as a unified telemetry collector. Telegraf polls SNMP, subscribes to gNMI/YANG streams, and normalizes all records into a common schema. Collected samples are then pushed into the \emph{transport and processing layer}, implemented with Kafka and ZooKeeper. Different Kafka topics separate SNMP metrics, streaming telemetry, logs, and alerts. Stream processors attached to Kafka perform basic cleaning, unit conversion, aggregation, and enrichment (for example, mapping interface IDs to router roles or PoPs) before forwarding the data. Processed streams are written to the \emph{storage layer}. Prometheus stores recent, high-resolution metrics that are needed for fine-grained troubleshooting and alerting. For long-term retention and large-scale analytics, Prometheus data is exported via $remote\_write$ to Grafana Mimir and InfluxDB, which act as time-series backends for historical queries and model training. The \emph{observability layer} is built around Grafana, which pulls metrics from Prometheus, Mimir, and InfluxDB. In parallel, Prometheus alert rules feed the \emph{automation layer} via Alertmanager. When a rule fires (e.g., high utilization, link flaps, BGP session loss, or error spikes), Alertmanager routes notifications to on-call systems, Slack/Teams channels, or e-mail, and can also trigger webhooks consumed by the intelligence layer. The \emph{control layer} closes the loop between the digital twin and the physical backbone. Configuration changes recommended by DigiGen (such as routing policy updates, interface provisioning, traffic slicing, and traffic-engineering adjustments) are pushed to the network using existing automation tools like Ansible and Terraform. Finally, the \emph{intelligence layer} hosts DigiGen's graph generative learning model together with downstream forecasting and classification AI models. It receives time-series data and alerts via webhooks and, when needed, pulls additional context from the storage layer. Using this data, DigiGen learns a generative model of backbone states and produces what-if scenarios for digital twin networks.

\begin{table*}[h!]
\centering
\caption{Comparison of graph generation quality across models on synthetic (2-block Community) and real-world (Protein, CiteSeer) datasets. Metrics reported are MMD scores for spectral, orbit, and motif statistics (lower is better); OOM represents out-of-memory.}

\label{tab:generators_comparison}
\vspace{1\baselineskip}
\renewcommand{\arraystretch}{0.8} 
\resizebox{0.8\textwidth}{!}{
\begin{tabular}{clllllllllll}
\hline
\multicolumn{1}{l}{} & \multicolumn{3}{c}{\textbf{2-Block Community}} & & \multicolumn{3}{c}{\textbf{Protein}}              & & \multicolumn{3}{c}{\textbf{CiteSeer}}           \\ \cline{2-4} \cline{6-8} \cline{10-12} 
\multicolumn{1}{l}{} & \multicolumn{1}{c}{Spectral} & \multicolumn{1}{c}{Orbit} & \multicolumn{1}{c}{Motif} & & \multicolumn{1}{c}{Spectral} & \multicolumn{1}{c}{Orbit} & \multicolumn{1}{c}{Motif} & & \multicolumn{1}{c}{Spectral} & \multicolumn{1}{c}{Orbit} & \multicolumn{1}{c}{Motif} \\ \hline
ER& 0.051 & 1.117 & 1.131 &  & 0.102 & 1.684 & 1.450 & & 0.056 & 1.993 & 1.951\\
BA& 0.044 & 1.214 & 1.420 &  & 0.100 & 1.139 & 1.284 & & 0.048 & 1.127 & 1.383\\
GraphVAE& 0.106 & 1.416 & 1.402 & & 0.082 & 1.266     & 1.266 & &0.245 & 1.416 & 1.422 \\
GraphRNN& 0.061 & 1.151 & 1.116 & & 0.301 & 0.752 & 0.804 & &  & OOM & \\
NetGAN & \textbf{0.021} & 0.298 & 0.398 & & 0.075 & 1.112 & 1.172 & & \textbf{0.024} & 1.351 & 1.184 \\
BIGG & 0.122 & 0.331 & 0.428 & & 0.080 & 0.257 & 0.434 & & 0.174 & 1.333 & 1.342 \\
DiGress & 0.022 & 0.268 & 0.244 & & \textbf{0.032} & 0.262 & 0.482 & &  & OOM &  \\
Pard & 0.070 & 0.250 & 0.349 & & 0.033 & \textbf{0.253} & \textbf{0.201} & &  & OOM &  \\

\hline
DigiGen& 0.068 & \textbf{0.250} & \textbf{0.233} &  & \textbf{0.032} & 0.354 & 0.528 & & 0.096 &  \textbf{0.2511} & \textbf{0.5379} \\

\hline
\end{tabular}
}
\end{table*}

\section{Experimental Results}
\label{sec:experiments}
The following subsections introduce used datasets and then present five experiments: (i) comparison of DigiGen with state-of-the-art graph generative models on benchmark data, (ii) evaluation on the three network topologies, (iii) running time analysis, (iv) upscaling and downscaling results, and (v) comparison with baselines on synthetic data generation and its impact on network classification.

\subsection{Dataset and Preprocessing}
\label{sec:datasets}
In our experiments, we used three common graph benchmark datasets (described later in Section~\ref{sec:experiments}.2) and three communication network datasets. Three communication network datasets are (i) the DIMES backbone network \cite{shavitt2005dimes}, which includes core and access layers, (ii) a MANET dataset \cite{gymprathap2025manet} representing ad hoc networks, and (iii) a smaller backbone dataset, TopologyZoo \cite{knight2011internet}. The topological characteristics of these three datasets are shown in Fig.~\ref{fig:network_comparison}. DIMES and TopologyZoo are real-world datasets, while MANET is simulation-based because, to the best of our knowledge, no large-scale real-world ad hoc network dataset is publicly available. Existing real-world MANET traces are limited to about 10–15 nodes, which is too small to meaningfully evaluate graph generative models. The data collected through our digital twin pipeline, as presented in Section~\ref{sec:method}.6 is confidential and therefore excluded; however, TopologyZoo is used as a representative instead. For this reason, we present the following results as a proof of concept rather than a real-world evaluation. Even though the backbone topologies used in this study are real measurements, the ad hoc topologies are simulated, and no data from an operational digital twin deployment is included. 

\subsubsection{DIMES Internet Topology Dataset}
The DIMES\cite{shavitt2005dimes} project provides large-scale Internet measurement data collected through distributed traceroute-like probing. We use the AS-level topology constructed from publicly available DIMES snapshots, containing thousands of nodes representing autonomous systems (AS) and edges corresponding to inferred AS-level links. This dataset is particularly suitable for evaluating DigiGen's contribution to model sparse and scale-free communication networks.

\subsubsection{MANET Dataset}
The MANET dataset \cite{gymprathap2025manet} contains dynamic mobile ad hoc networks, where nodes represent mobile devices and edges represent communication links formed under mobility and transmission constraints. The dataset provides four independently simulated deployments of 10, 25, 50 and 100 nodes. We build the topology of each deployment by min--max normalising the $(x,y,z)$ coordinates per axis and connecting two nodes when their Euclidean distance is at most $0.45$. MANETs, including the one used in our experiments, are typically small to medium-sized, highly dynamic, and less structured than backbone networks. This dataset allows us to evaluate how well DigiGen reproduces the irregular and loosely structured connectivity of ad hoc topologies compared to the baselines rather than its evolution over time.

\subsubsection{TopologyZoo}
The TopologyZoo dataset \cite{knight2011internet} contains network topologies collected from more than 250 real-world ISPs and research networks. These graphs vary in size, from a few dozen nodes to a few hundred, and show diverse structural patterns. This dataset allows us to evaluate DigiGen on realistic backbone-like networks with heterogeneous scales and routing structures.

\begin{table*}[h!]
\caption{Comparison of graph generative models across baselines on DIMES, MANET and TopologyZoo datasets. Metrics reported are MMD scores for spectral, orbit, and motif statistics (lower is better).}

\label{tab:generators_comparison2}
\vspace{1\baselineskip}
\renewcommand{\arraystretch}{0.8} 
\resizebox{\textwidth}{!}{
\begin{tabular}{cllllllllllllllllll}
\hline
\multicolumn{1}{l}{} & \multicolumn{5}{c}{\textbf{DIMES}} & & \multicolumn{5}{c}{\textbf{MANET}} & & \multicolumn{5}{c}{\textbf{TopologyZoo}} \\ \cline{2-6} \cline{8-12} \cline{14-18}
\multicolumn{1}{l}{} & \multicolumn{1}{c}{Degree} & \multicolumn{1}{c}{Clustering} & \multicolumn{1}{c}{Spectral} & \multicolumn{1}{c}{\textbf{Orbit}} & \multicolumn{1}{c}{\textbf{Motif}} & & \multicolumn{1}{c}{Degree} & \multicolumn{1}{c}{Clustering} & \multicolumn{1}{c}{Spectral} & \multicolumn{1}{c}{\textbf{Orbit}} & \multicolumn{1}{c}{\textbf{Motif}} & & \multicolumn{1}{c}{Degree} & \multicolumn{1}{c}{Clustering} & \multicolumn{1}{c}{Spectral} & \multicolumn{1}{c}{\textbf{Orbit}} & \multicolumn{1}{c}{\textbf{Motif}} \\ \hline
ER& 0.4030 & 0.6194 & 0.2875 & 1.3333 & 1.3333 & & 0.1835 & 0.7678 & 0.1352 & 1.2000 & 1.2119 & & 0.0725 & 0.0688 & 0.8472 & 1.2083 & 1.3688 \\
BA& 0.3661 & 0.6027 & 0.2866 & 1.3333 & 1.4882 & & 0.1308 & 0.6839 & 0.1341 & 1.2000 & 1.3302 & & 0.2134 & 0.0704 & 0.1707 & 1.2000 & 1.3126 \\
GraphVAE& 0.4123 & 0.5824 & 0.2954 & 1.3333 & 1.3333 & & 0.1173 & 0.7324 & 0.0740 & 1.2000 & 1.2000 & & 0.4737 & 0.4904 & 0.3013 & 1.2000 & 1.2000 \\
GraphRNN& & & OOM & & & & 0.2354 & 0.4535 & 0.1532 & 1.0312 & 1.1312 & & 0.1020 & 0.0343 & 0.4129 & 1.1909 & 1.1586 \\
NetGAN & 0.3022 & 0.4285 & 0.2143 & 1.3333 & 1.3333 & & \textbf{0.0841} & 0.5523 & 0.1127 & 1.3333 & 1.3333 & & 0.0572 & 0.0507 & 0.0782 & 1.2000 & 1.2000\\
DiGress & & & OOM & & & & 0.1324 & 0.6133 & 0.1421 & 1.2000 & 1.2695 & & & OOM & & & \\

\hline
DigiGen& \textbf{0.2347} & \textbf{0.2861} & \textbf{0.2092} & 1.2000 & 1.2000 & & 0.0957 & \textbf{0.1643} & \textbf{0.0488} & 1.2000 & 1.2000 & & \textbf{0.0530} & \textbf{0.0264} & \textbf{0.0608} & 1.1200 & 1.1812 \\

\hline
\end{tabular}
}
\end{table*}

\subsection{Comparison with State-of-the-Art Graph Generative Models}

We evaluated a broad set of graph generative baselines using their official implementations and recommended hyperparameters: GraphRNN~\cite{you2018graphrnn}, NetGAN~\cite{bojchevski2018netgan}, BiGG~\cite{dai2020scalabledeepgenerativemodeling}, DiGress~\cite{vignac2022digress}, Pard~\cite{zhao2024pard}, ER (Erdős--Rényi)~\cite{erdos1959random}, BA (Barabási--Albert)~\cite{barabasi1999emergence}, and GraphVAE~\cite{simonovsky2018graphvaegenerationsmallgraphs}. All models were run with Python 3.12, PyTorch 2.5 and PyTorch Geometric. Every runtime measurement reported in Section~\ref{sec:experiments}.4 was taken on a single local machine equipped with an NVIDIA RTX 3090 GPU, so the training and inference times of all models are obtained in the same environment. For the structural quality experiments, some baselines were additionally executed on Google Colab when the memory of the local GPU was not sufficient. This does not affect those results, because the MMD values depend only on the generated graphs and not on the hardware that produced them. Entries reported as OOM correspond to models that exceeded the memory of the GPU. DigiGen is fitted on the input topology itself, so graph generation does not use a train and test split. When the learnable edge decoder is used, its link prediction objective is trained on a random 80/20 split of the edges of the input graph; the dot product decoder used in the reported configuration has no trainable parameters as well. For each baseline, we generated 20 synthetic graphs and compared them to the original graph using the maximum mean discrepancy (MMD) distance computed over multiple structural statistics.

Table \ref{tab:generators_comparison} presents a comparison of the proposed DigiGen approach against classical random graph models (ER, BA) and deep generative baselines, including GraphVAE, GraphRNN, NetGAN, BiGG, DiGress, and Pard across three datasets: \textit{2-Block Community}, \textit{Protein}, and \textit{CiteSeer}. \textit{2-Block Community} is a synthetic graph dataset generated from a simple stochastic block model with two communities. Nodes are divided into two groups with high intra-community connectivity and lower inter-community connectivity. It is mainly used to test whether a graph generator can capture community structures \cite{zhu2022a}. Protein dataset is a widely used benchmark dataset of small biological graphs where each graph represents a protein structure. Nodes denote secondary structure elements (e.g., $\alpha$-helices, $\beta$-sheets), and edges reflect spatial or functional interactions. It is commonly used in graph generation because the graphs are small, diverse, and non-trivial \cite{Morris2020TUDatasets}. Finally, CiteSeer \cite{Yang2016Planetoid} is a standard citation network dataset where nodes are scientific papers and edges represent citation links. The graph has rich community and structural patterns, and is often used to evaluate graph generative models in a single large-graph setting.

The evaluation uses MMD scores computed over spectral, orbit, and motif statistics. Orbit and motif counts describe how each node participates in small connected subgraphs, and the same graphlet descriptors are also used to interpret the predictions of GNNs~\cite{cetin2025graphlet}, which indicates that they capture structure that is meaningful beyond distribution matching.

Formally, let $\mathcal{S}_r$ and $\mathcal{S}_g$ be the sets of reference and generated graphs, let $\phi(G)$ be a structural descriptor of a graph $G$, and let $\bar{k}(\mathcal{A},\mathcal{B}) = \frac{1}{|\mathcal{A}||\mathcal{B}|}\sum_{G \in \mathcal{A}} \sum_{H \in \mathcal{B}} k(\phi(G),\phi(H))$. The maximum mean discrepancy is
\begin{equation}
\mathrm{MMD}^2(\mathcal{S}_r,\mathcal{S}_g) = \bar{k}(\mathcal{S}_r,\mathcal{S}_r) + \bar{k}(\mathcal{S}_g,\mathcal{S}_g) - 2\,\bar{k}(\mathcal{S}_r,\mathcal{S}_g).
\end{equation}
For the degree, clustering and spectral statistics, $\phi(G)$ is a normalised histogram, namely the degree histogram, the histogram of local clustering coefficients over $20$ bins, and the histogram of the eigenvalues of the normalised Laplacian over $100$ bins on $[0,2]$, and $k$ is the total variation kernel $k(x,y) = \exp(-\|x-y\|_1^2 / 8\sigma^2)$. For the orbit and motif statistics, $\phi(G)$ is the average number of $4$-node orbits and of $3$-path motifs per node, and $k$ is the Gaussian kernel $k(x,y) = \exp(-\|x-y\|_2^2 / 2\sigma^2)$. We use $\sigma = 1$ throughout. A lower value indicates a closer match to the reference distribution. DigiGen achieves the best or near-best performance on most metrics, especially for orbit and motif distributions, while also maintaining competitive spectral results. On larger datasets such as CiteSeer, several baselines (GraphRNN, DiGress, Pard) ran out of memory, whereas DigiGen generated graphs without issues. Although these benchmark datasets do not reflect communication network characteristics, we include them to show that the proposed model remains competitive and performs well on standard graph generative model benchmarks.

\begin{figure}[h!]
\vspace{3pt}
\centering
\scalebox{0.8}{
\begin{tabular}{c|ccc}
    \textbf{Original} & \textbf{DigiGen} & \textbf{GraphRNN} & \textbf{GraphVAE}\\ 
    \hline \\[-1.5mm] \raisebox{-2mm}{\rotatebox{90}{\textbf{3-B COM}}} \hspace{1pt} 
        \includegraphics[width=22mm]{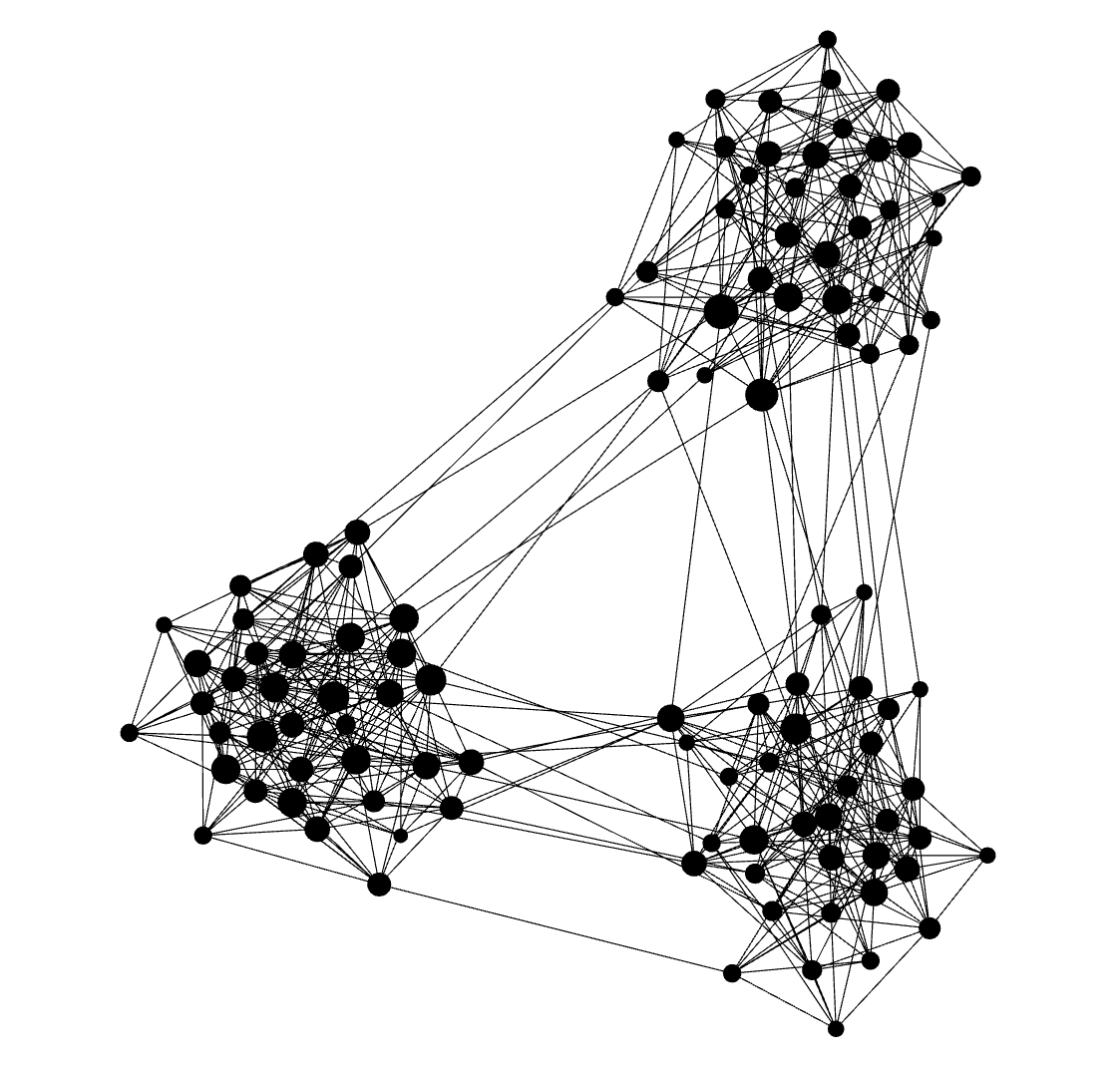} & 
        \includegraphics[width=22mm]{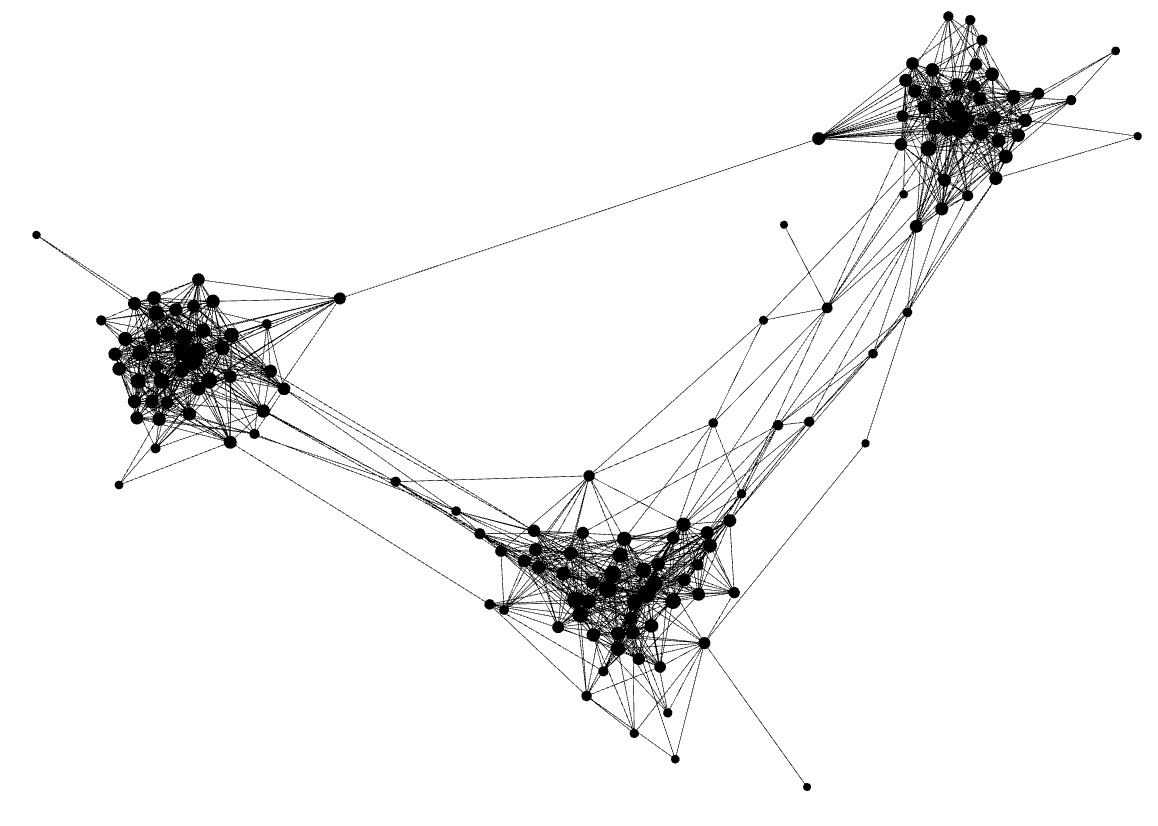} & 
        \includegraphics[width=22mm]{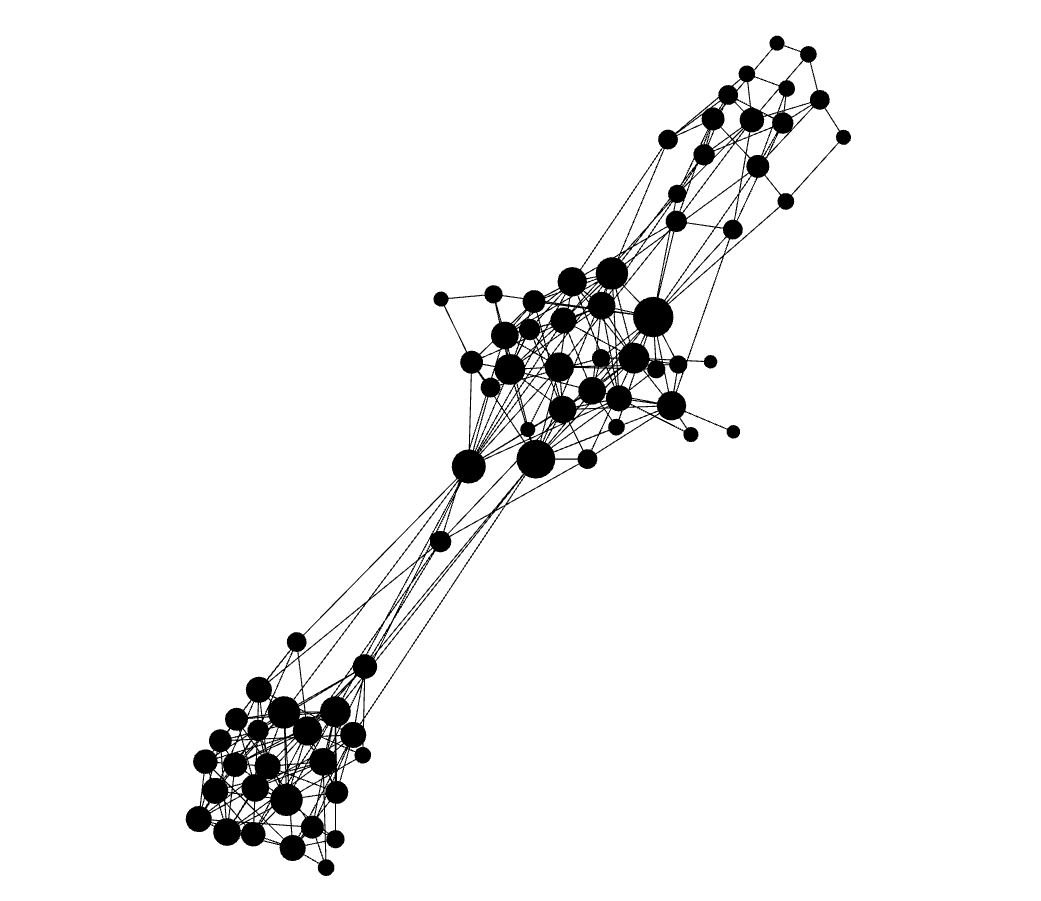} & 
        \includegraphics[width=22mm]{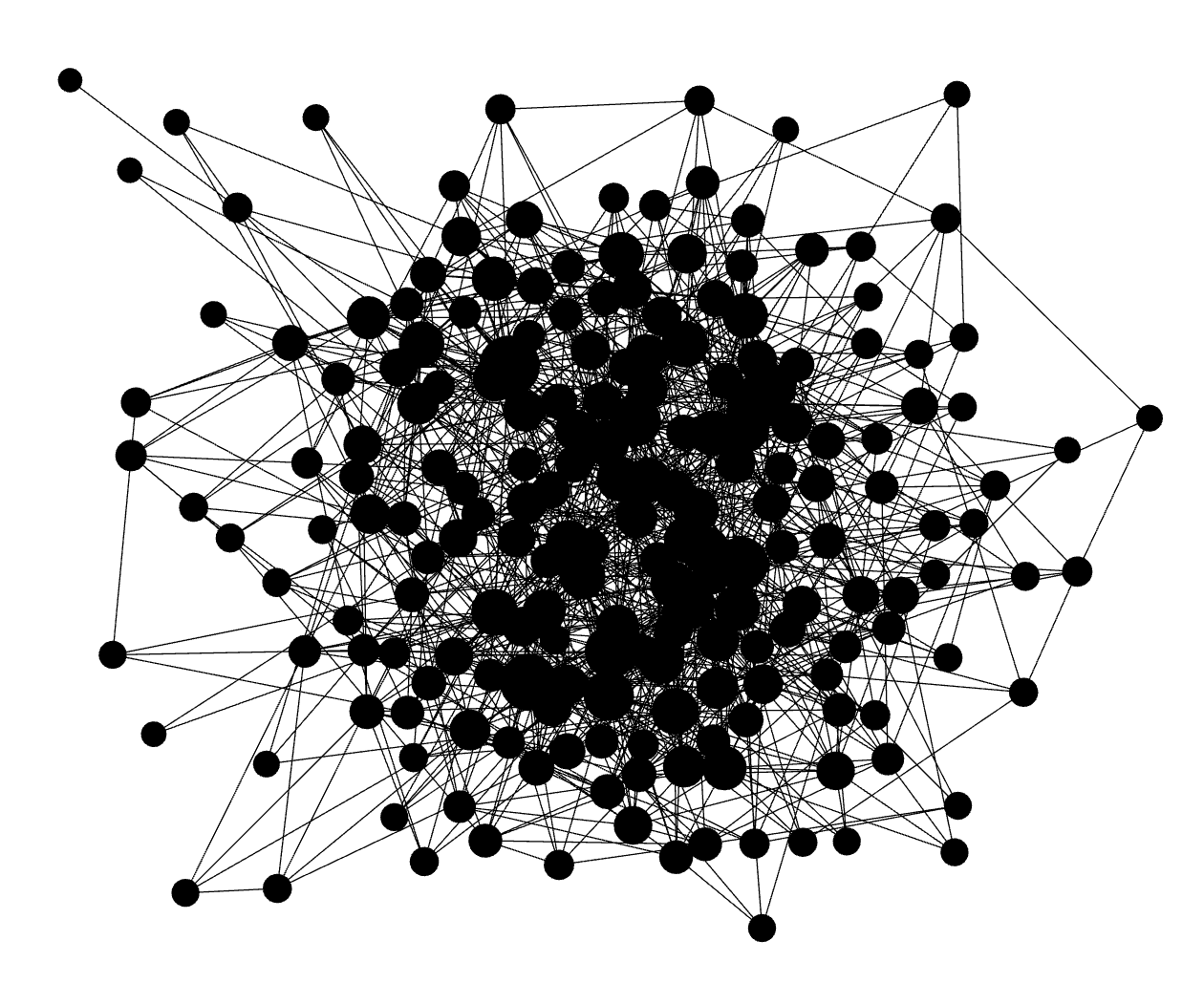} \\
    {\scriptsize \(|V|\)=108, \(|E|\)=579} & 
    {\scriptsize \(|V|\)=100, \(|E|\)=555} & 
    {\scriptsize \(|V|\)=74, \(|E|\)=267} & 
    {\scriptsize \(|V|\)=90, \(|E|\)=462} \\[4mm] \hline

    \hline \\[-1.5mm] \raisebox{-2mm}{\rotatebox{90}{\textbf{DIMES}}} \hspace{1pt} 
        \includegraphics[width=22mm]{figures/expc_visualization/dimes_org.png} & 
        \includegraphics[width=22mm]{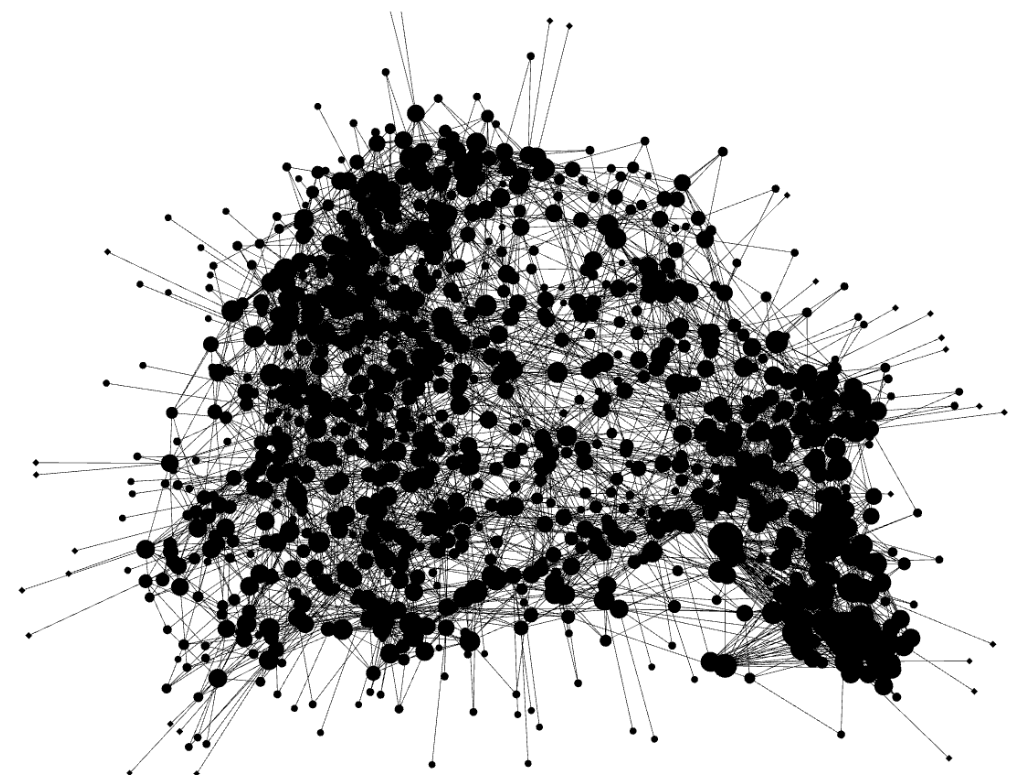} & 
        \includegraphics[width=22mm]{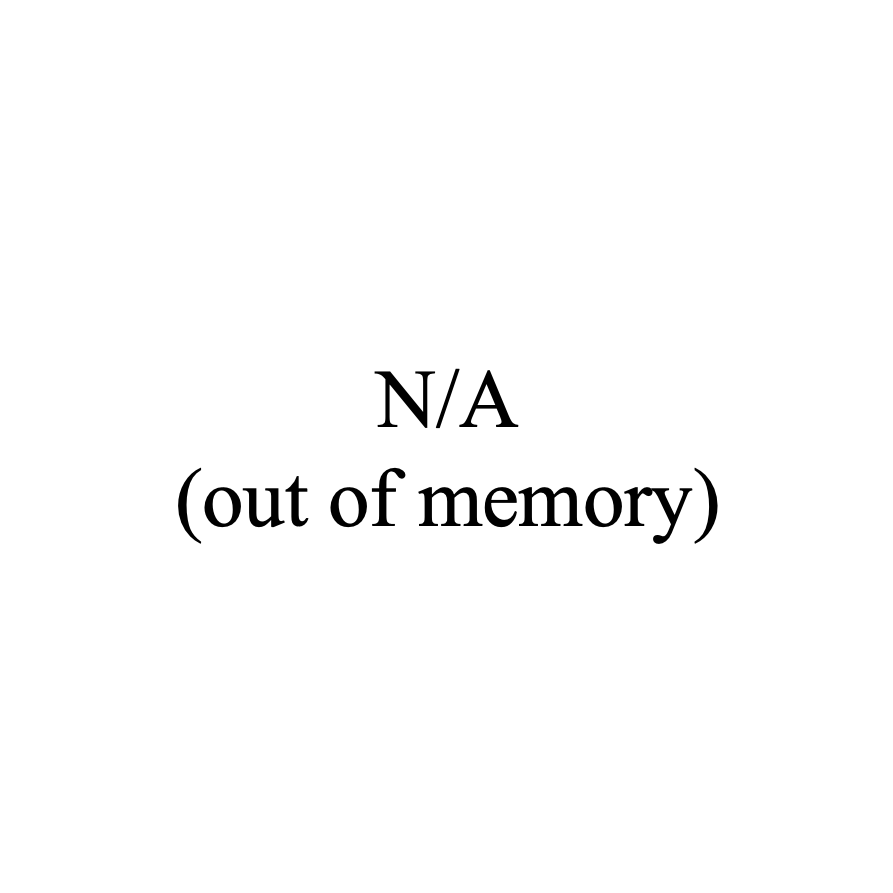} & 
        \includegraphics[width=22mm]{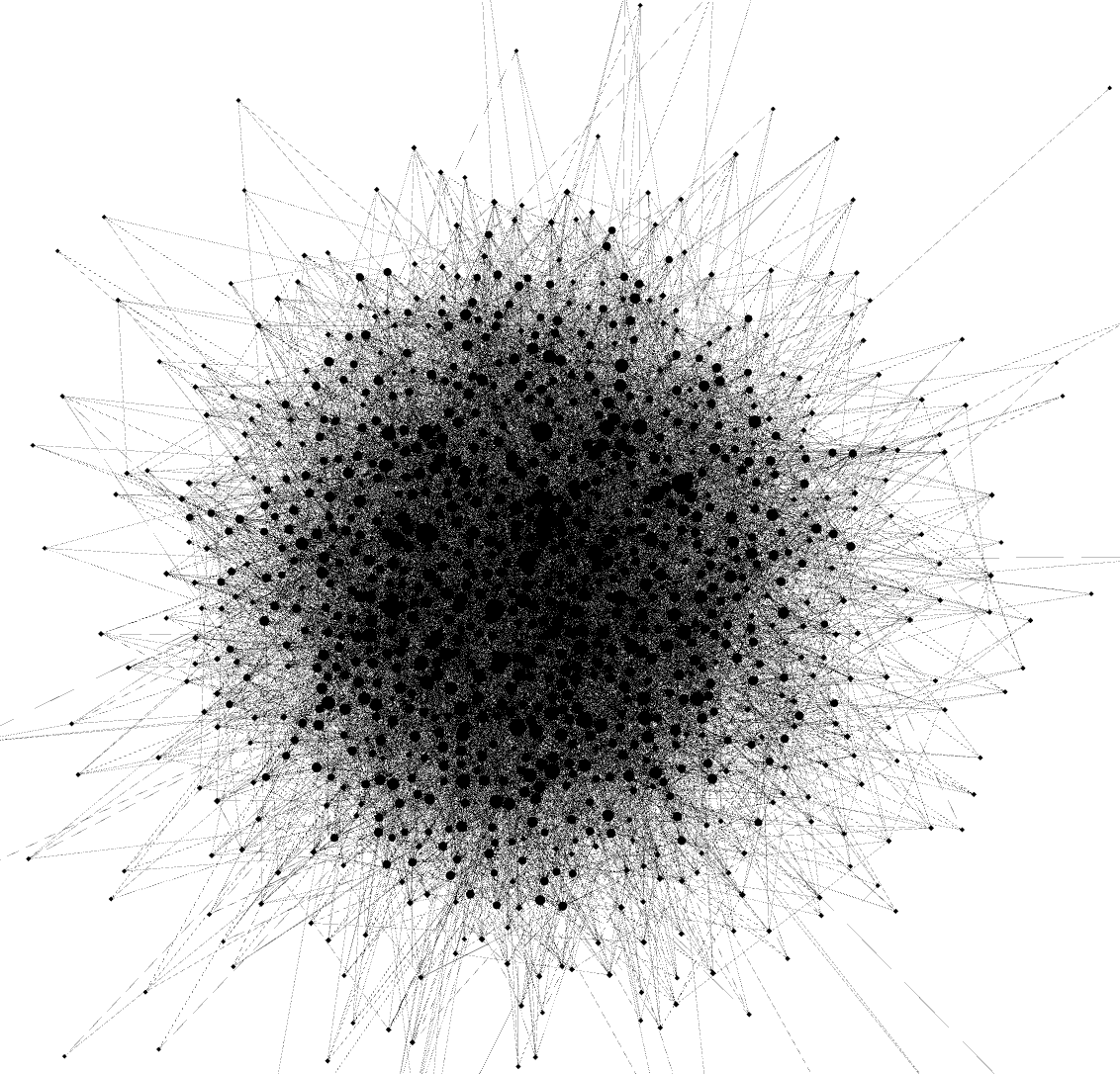} \\[2mm]
    {\scriptsize \(|V|\)=1000, \(|E|\)=4095} & 
    {\scriptsize \(|V|\)=959, \(|E|\)=4526} & 
    {\scriptsize \(|V|\)=0, \(|E|\)=0} & 
    {\scriptsize \(|V|\)=1000, \(|E|\)=7662} \\[2mm] \hline

    \hline \\[-1.5mm] \raisebox{-1mm}{\rotatebox{90}{\textbf{MANET}}} \hspace{1pt} 
        \includegraphics[width=22mm]{figures/expc_visualization/manet_org_100_960.png} & 
        \includegraphics[width=25mm]{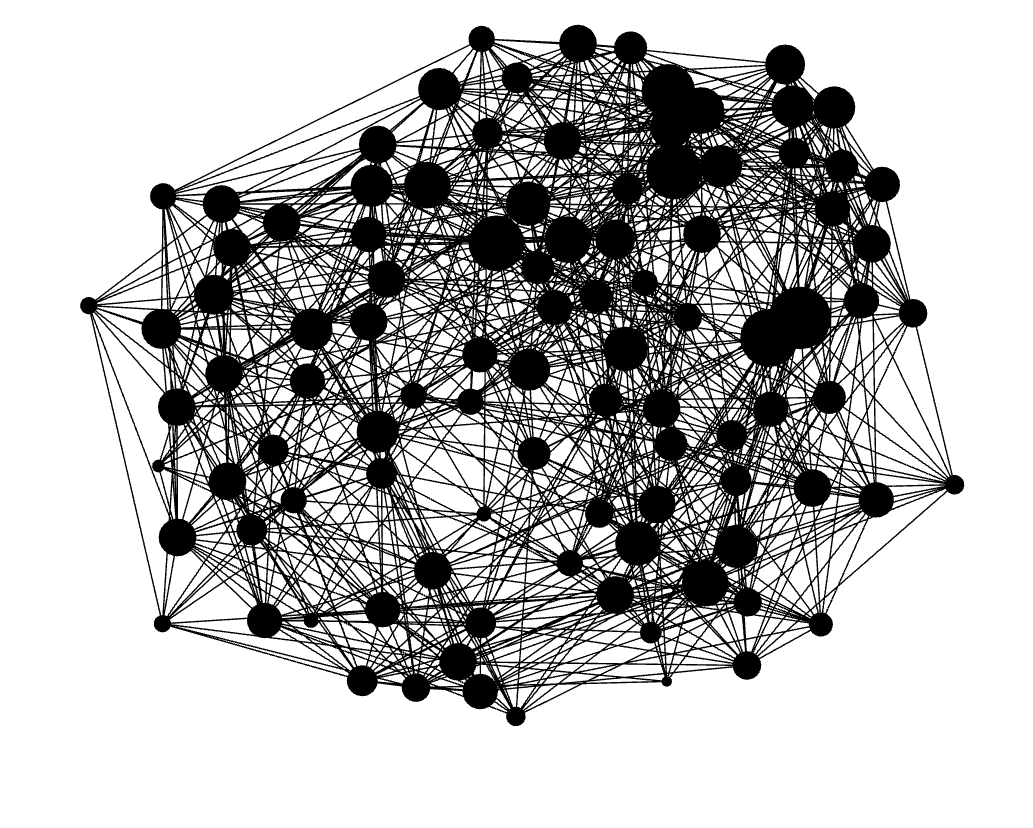} & 
        \includegraphics[width=25mm]{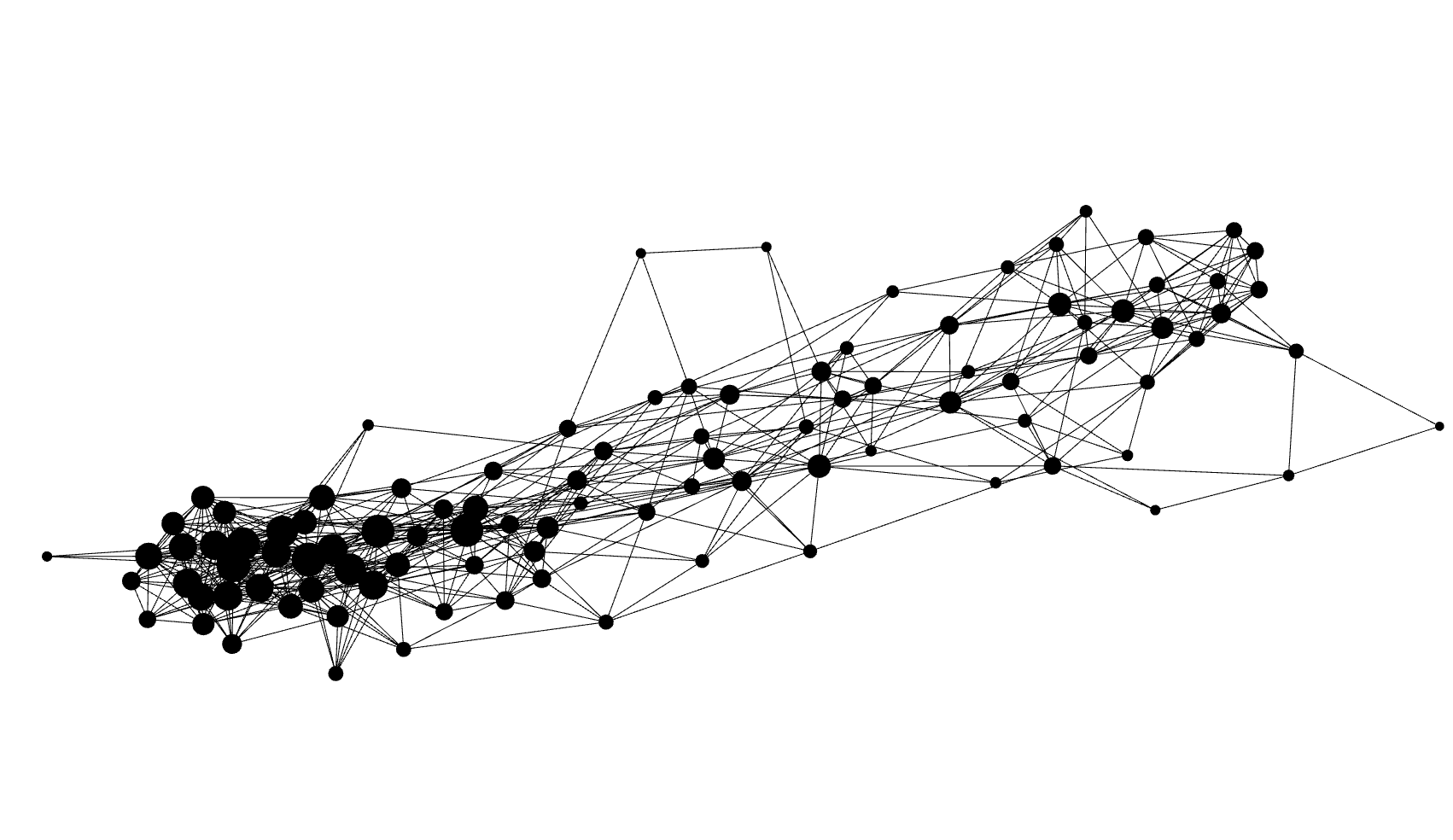} & 
        \includegraphics[width=22mm]{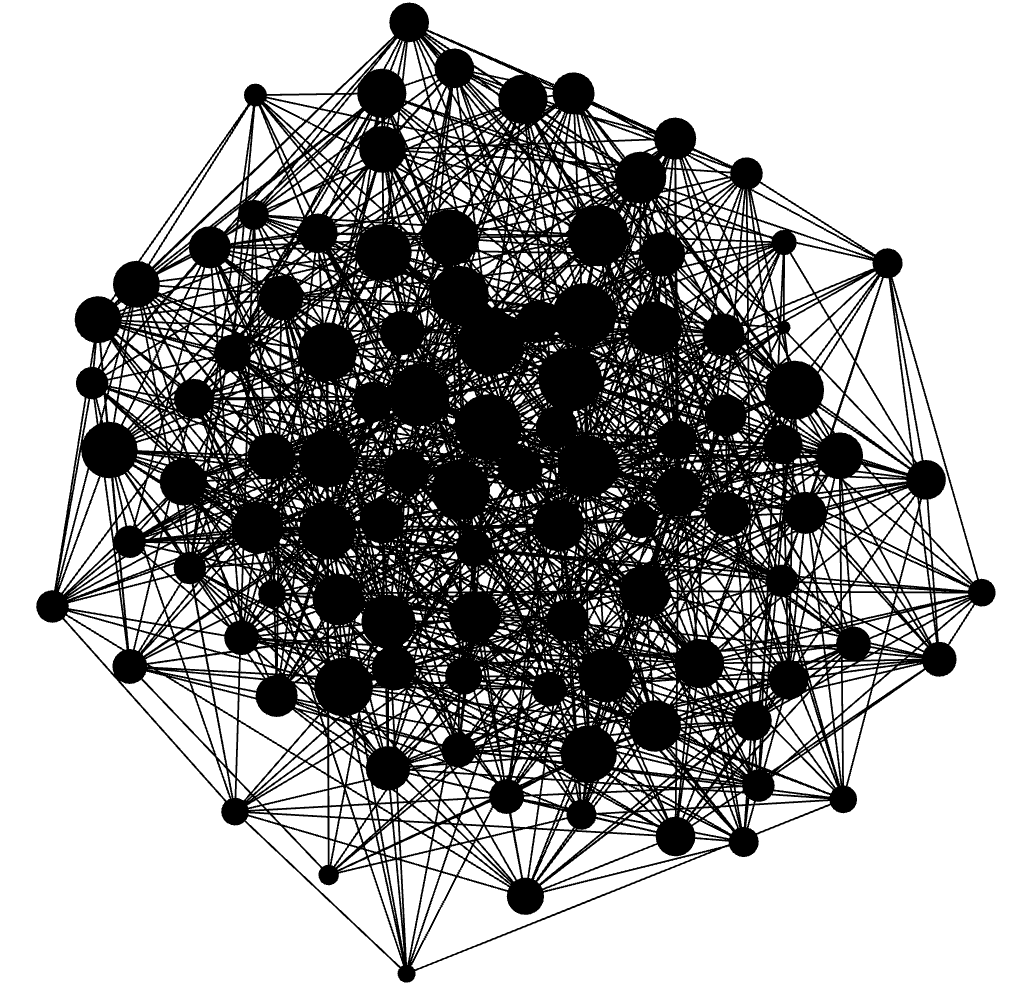} \\[2mm]
    {\scriptsize \(|V|\)=100, \(|E|\)=960} & 
    {\scriptsize \(|V|\)=100, \(|E|\)=959} & 
    {\scriptsize \(|V|\)=100, \(|E|\)=549} & 
    {\scriptsize \(|V|\)=100, \(|E|\)=1100}  \\ \\[-1.5mm]

    \hline \\[-1.5mm] \raisebox{-1mm}{\rotatebox{90}{\textbf{Topology Zoo}}} \hspace{1pt} 
            \includegraphics[width=22mm]{figures/expc_visualization/top_zoo_org_463_620.png} & 
            \includegraphics[width=25mm]{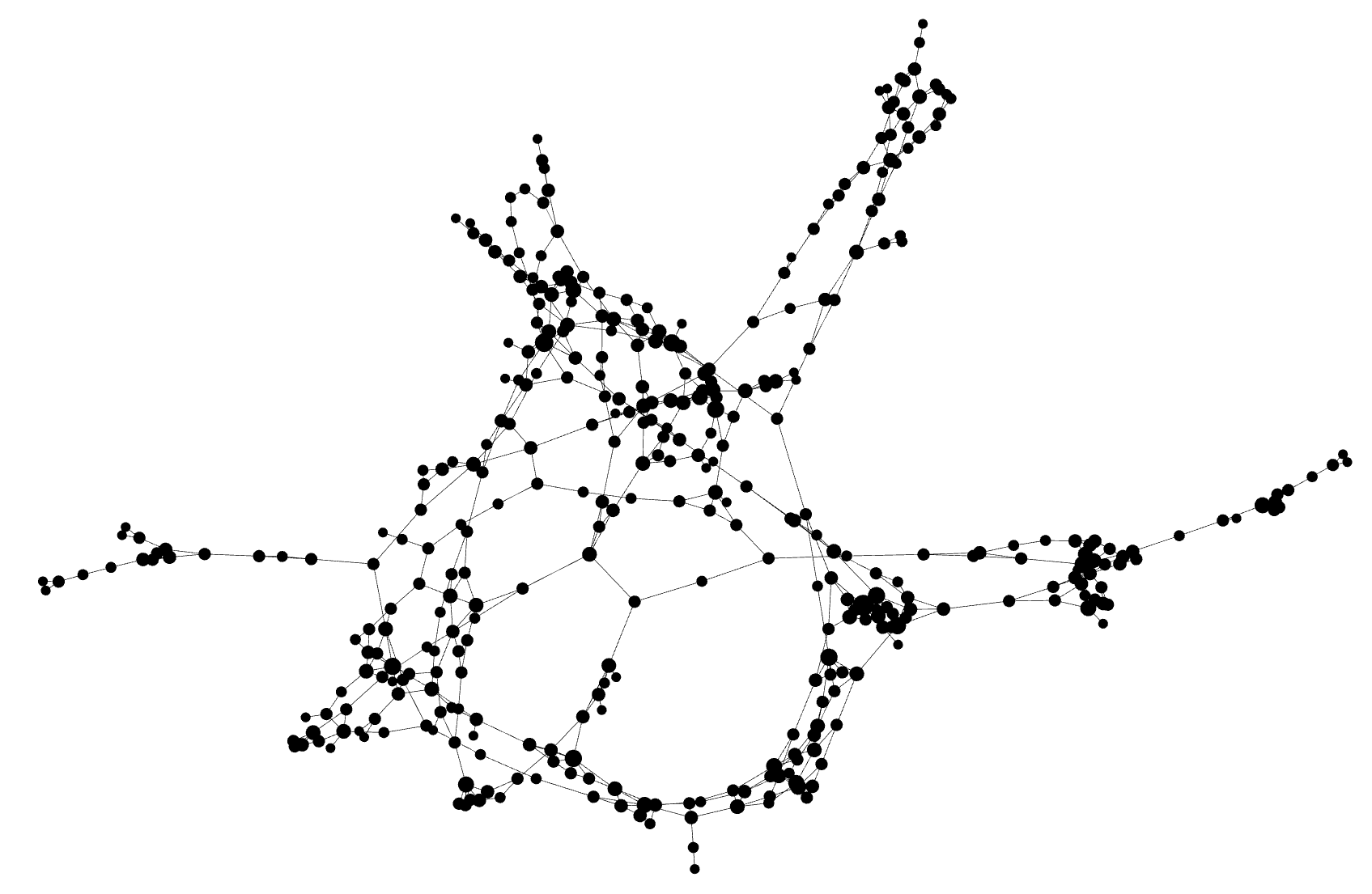} & 
            \includegraphics[width=25mm]{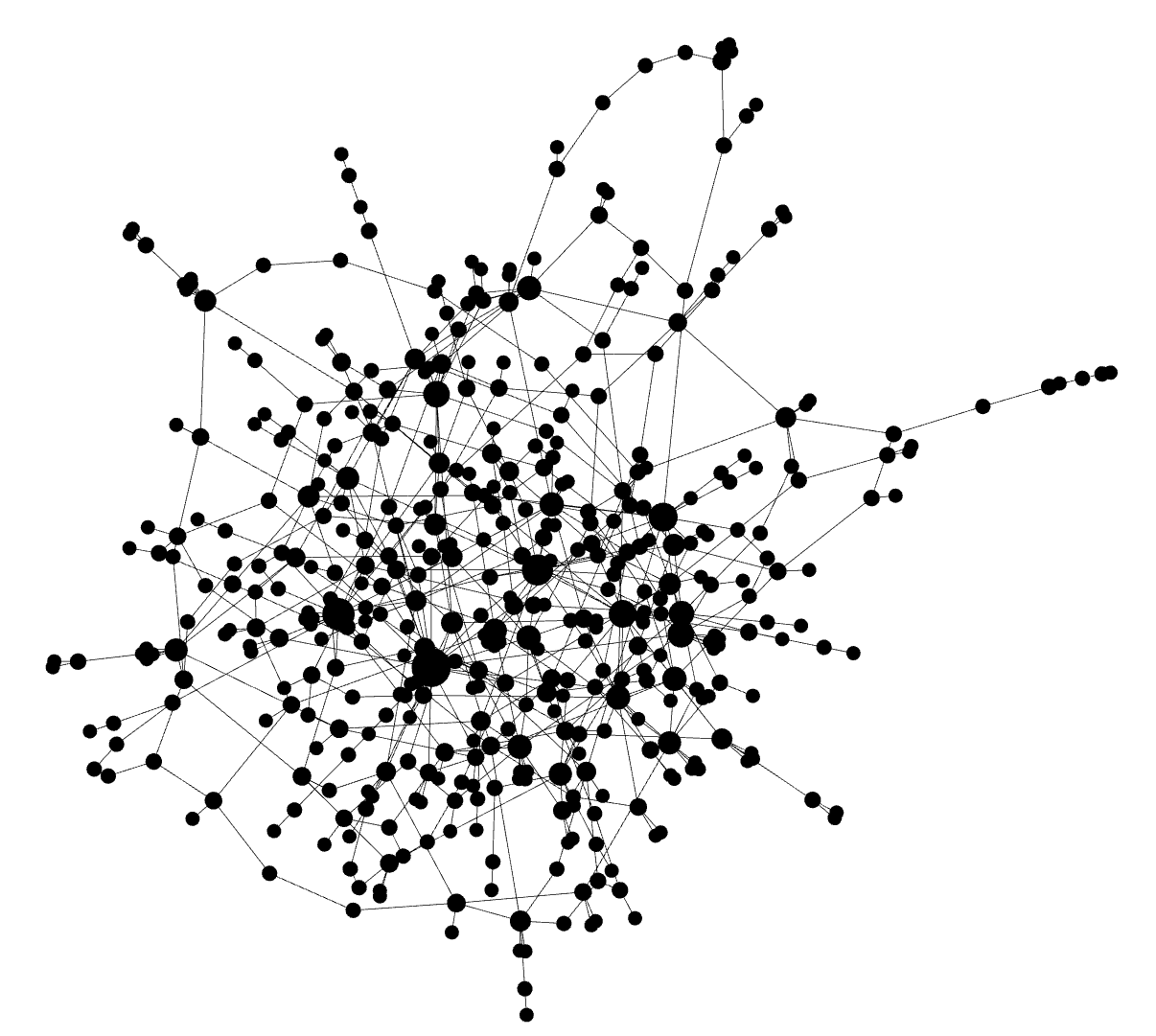} & 
            \includegraphics[width=22mm]{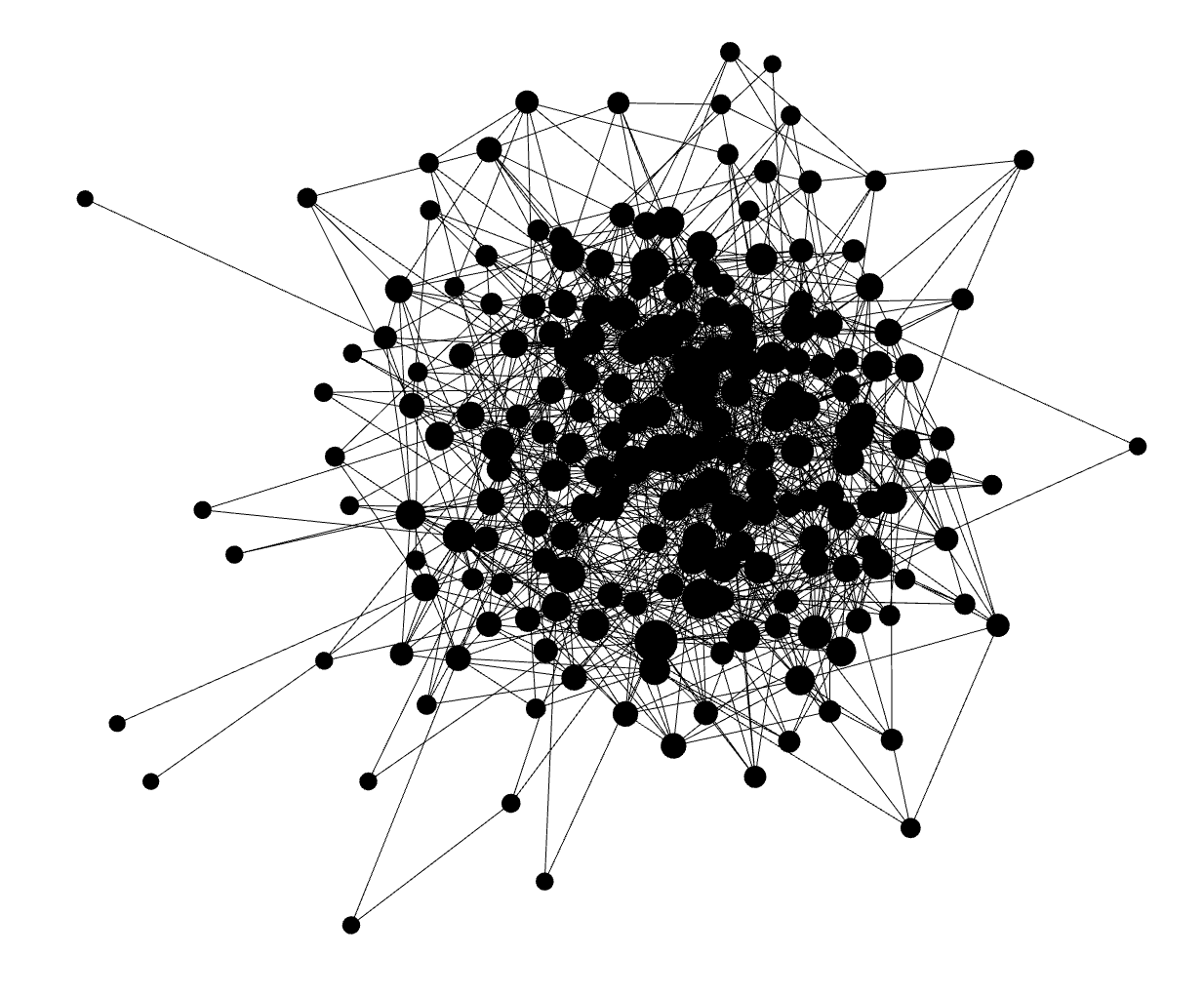} \\[2mm]
        {\scriptsize \(|V|\)=463, \(|E|\)=620} & 
        {\scriptsize \(|V|\)=426, \(|E|\)=599} & 
        {\scriptsize \(|V|\)=288, \(|E|\)=747} & 
        {\scriptsize \(|V|\)=199, \(|E|\)=1050}  \\ \\[-1.5mm]
    
\end{tabular}
}
\caption{Visual comparison of generated graphs across four communication network datasets. For each dataset, the original network is shown alongside graphs generated by DigiGen, GraphRNN, and GraphVAE.}
\label{fig:visuals}
\end{figure}

\subsection{Evaluation on Communication Network Topologies}
To assess how well DigiGen captures the structure of real communication networks, we evaluated it on three representative datasets and compared its performance with several baseline generative models. Table~\ref{tab:generators_comparison2} reports the MMD scores across degree, clustering, spectral, orbit, and motif statistics for DIMES, MANET, and TopologyZoo. Lower values indicate a closer match to the original network. Across all three datasets, DigiGen consistently produces lower degree, clustering, and spectral MMD scores, showing that it preserves both local and global patterns more accurately than the other models. Several baselines also fail to scale to larger networks (e.g., GraphRNN and DiGress run out of memory on DIMES), while DigiGen runs without issues.

Fig.~\ref{fig:visuals} complements these quantitative results by showing how the generated graphs look compared to the originals. For visual structural comparison (in addition to the quantitative MMD scores in Table~\ref{tab:generators_comparison2} ), we also include a 3-block community dataset. This dataset is relevant because it has a clear and known community structure, so we can easily check whether a model preserves communities and their connections, an important pattern also seen in communication networks. As seen in Fig.~\ref{fig:visuals}, in the 3-B COM dataset, the original graph has clear cluster boundaries; DigiGen preserves these boundaries, while GraphRNN creates an overly dense structure and GraphVAE collapses the topology into a compact shape. On the larger DIMES backbone network, DigiGen again mirrors both node count and edge density. GraphRNN cannot generate a graph at all, and GraphVAE produces an unrealistically dense topology. For MANET and TopologyZoo, which are smaller and more irregular, DigiGen captures both the local connections and the broader structure far better than the baselines. The other models either connect nodes incorrectly or generate shapes that do not resemble the original networks.

\begin{figure}[h!]
    \centering
    \begin{minipage}{0.4\textwidth}
        \centering
        \includegraphics[width=\linewidth]{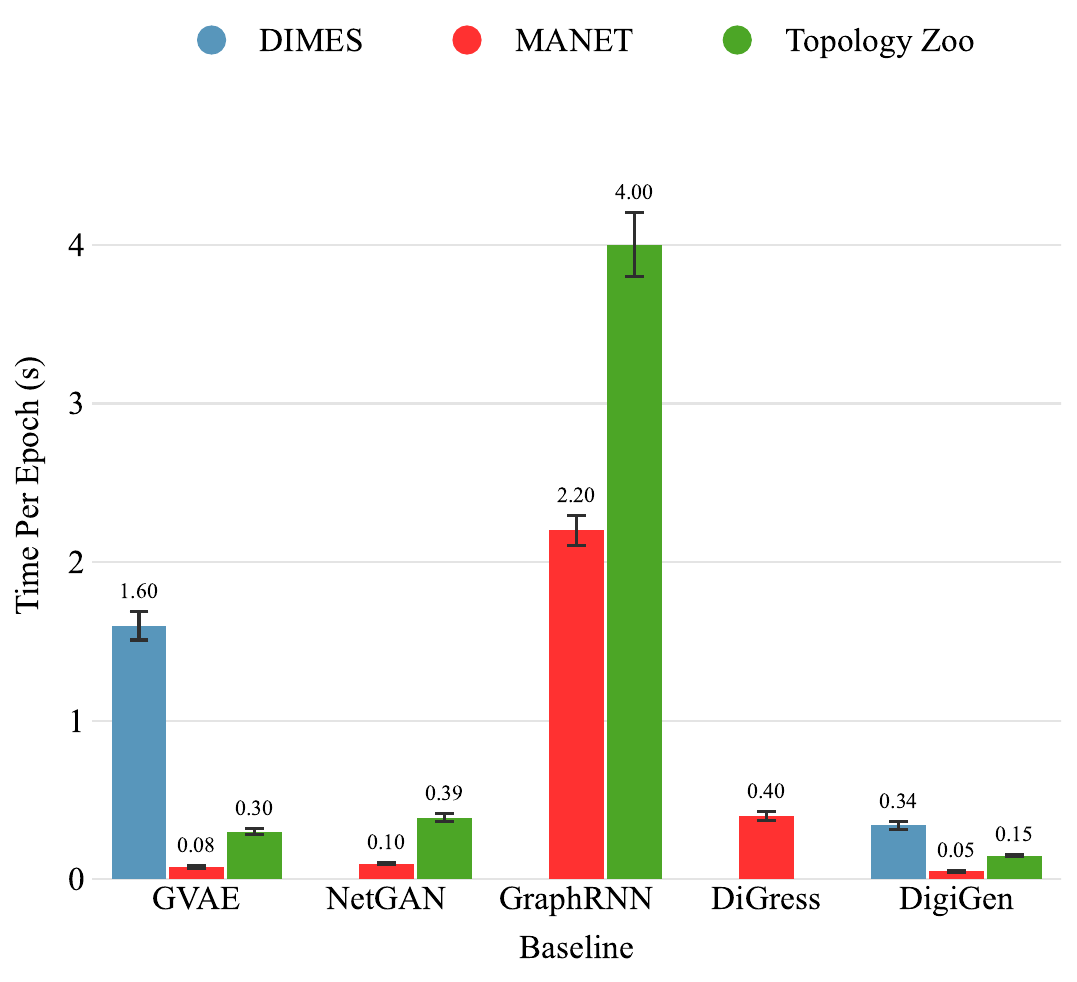}
        \caption{Training time of DigiGen and others.}
        \label{fig:figA}
    \end{minipage}\hfill 
    \begin{minipage}{0.4\textwidth}
        \centering
        \includegraphics[width=\linewidth]{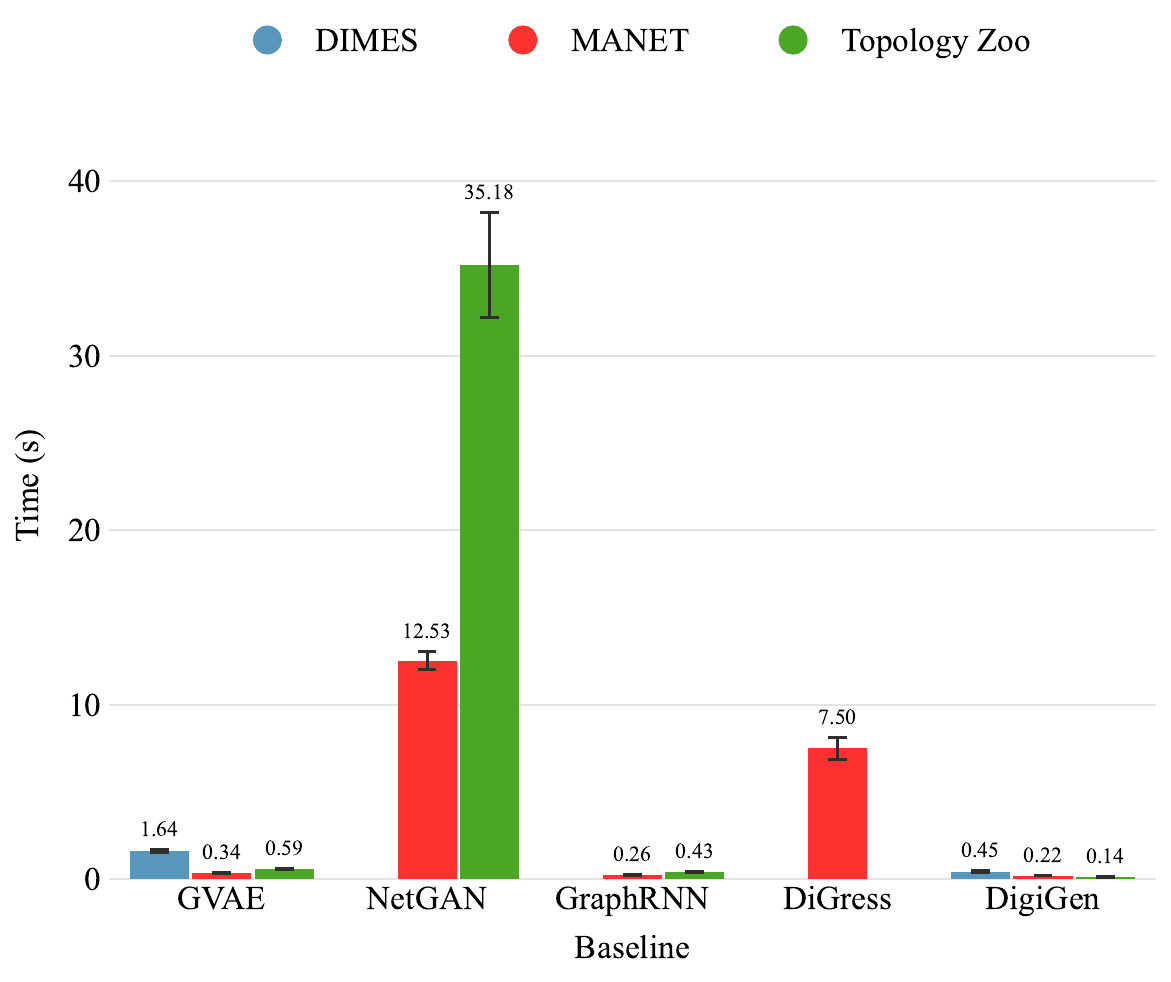}
        \caption{Inference Time of DigiGen and others. }
        \label{fig:figB}
    \end{minipage}
\end{figure}

\begin{table*}[h!]
\centering
\caption{Upscaling and downscaling performance on MANET dataset.}
\label{tab:manet_cross}
\setlength{\tabcolsep}{3.5pt}
\renewcommand{\arraystretch}{1.0}
\resizebox{\textwidth}{!}{
\begin{tabular}{cccccc}
\toprule
\multirow{2}{*}{\shortstack{Used}} & \multirow{2}{*}{Target} & \multirow{2}{*}{Scale} & \multicolumn{3}{c}{MMD (DigiGen / ER / BA)} \\
\cmidrule(lr){4-6}
 & & & Degree & Clustering & Spectral \\
\midrule
\textbf{25} & 50 & $\times$2 & 0.201$\pm$0.05 / \textbf{0.057$\pm$0.01} / 0.142$\pm$0.02 & \textbf{0.078$\pm$0.01} / 0.688$\pm$0.01 / 0.446$\pm$0.02 & \textbf{0.122$\pm$0.01} / 0.147$\pm$0.02 / 0.130$\pm$0.01 \\
 & 100 & $\times$4 & 0.263$\pm$0.03 / 0.160$\pm$0.00 / \textbf{0.142$\pm$0.01} & \textbf{0.030$\pm$0.02} / 0.777$\pm$0.00 / 0.661$\pm$0.01 & \textbf{0.035$\pm$0.01} / 0.132$\pm$0.01 / 0.125$\pm$0.00 \\
\addlinespace[2pt]
\textbf{50} & 25 & $\times$0.5 & 0.096$\pm$0.01 / \textbf{0.042$\pm$0.01} / 0.193$\pm$0.03 & \textbf{0.078$\pm$0.04} / 0.449$\pm$0.04 / 0.380$\pm$0.06 & \textbf{0.289$\pm$0.02} / 0.289$\pm$0.05 / 0.335$\pm$0.04 \\
 & 100 & $\times$2 & \textbf{0.130$\pm$0.02} / 0.160$\pm$0.00 / 0.142$\pm$0.01 & \textbf{0.087$\pm$0.03} / 0.777$\pm$0.00 / 0.661$\pm$0.01 & \textbf{0.045$\pm$0.01} / 0.132$\pm$0.01 / 0.125$\pm$0.00 \\
\addlinespace[2pt]
\textbf{100} & 25 & $\times$0.25 & 0.138$\pm$0.04 / \textbf{0.042$\pm$0.01} / 0.193$\pm$0.03 & \textbf{0.053$\pm$0.02} / 0.449$\pm$0.04 / 0.380$\pm$0.06 & \textbf{0.270$\pm$0.02} / 0.289$\pm$0.02 / 0.335$\pm$0.04 \\
 & 50 & $\times$0.5 & 0.187$\pm$0.01 / \textbf{0.057$\pm$0.01} / 0.142$\pm$0.02 & \textbf{0.066$\pm$0.01} / 0.688$\pm$0.01 / 0.446$\pm$0.02 & \textbf{0.107$\pm$0.02} / 0.147$\pm$0.02 / 0.130$\pm$0.01 \\
\bottomrule
\end{tabular}}
\end{table*}

\subsection{Runtime Performance Analysis}
To evaluate the computational efficiency of DigiGen, we compared its training and inference times with several baseline graph generative models on the DIMES, MANET, and TopologyZoo datasets. Fig.~\ref{fig:figA} and Fig.~\ref{fig:figB} show these results. Training time refers to how long a model needs to learn from the input graphs before it can be used. A shorter training time is important for digital twin networks because these systems often require frequent updates when the real network changes. If training is slow, the digital twin cannot stay aligned with the physical network. Inference time refers to how long a trained model takes to generate a new graph. Tasks such as what-if analysis or rapid scenario generation depend on models that can produce results quickly. In terms of training, DigiGen requires substantially less time than autoregressive and diffusion-based models such as GraphRNN and DiGress, while being comparable to lightweight models like GraphVAE and NetGAN. Inference results follow the same trend. DigiGen has the shortest inference time on all three datasets. The margin over NetGAN and DiGress is one to two orders of magnitude, while the margin over the lightweight baselines is small and we do not claim an advantage there. It also scales well to larger networks such as those in TopologyZoo, where several baselines experience slowdowns or large delays. 

All runtime measurements were taken on the same machine and the same software stack, as described in Section~\ref{sec:experiments}.2, so the reported training and inference times are directly comparable across models. Models that exceeded the memory of this machine are reported as OOM.

\begin{figure*}[h!] 
    \centering
    \begin{subfigure}[b]{0.25\textwidth}
        \centering
        \includegraphics[width=\textwidth]{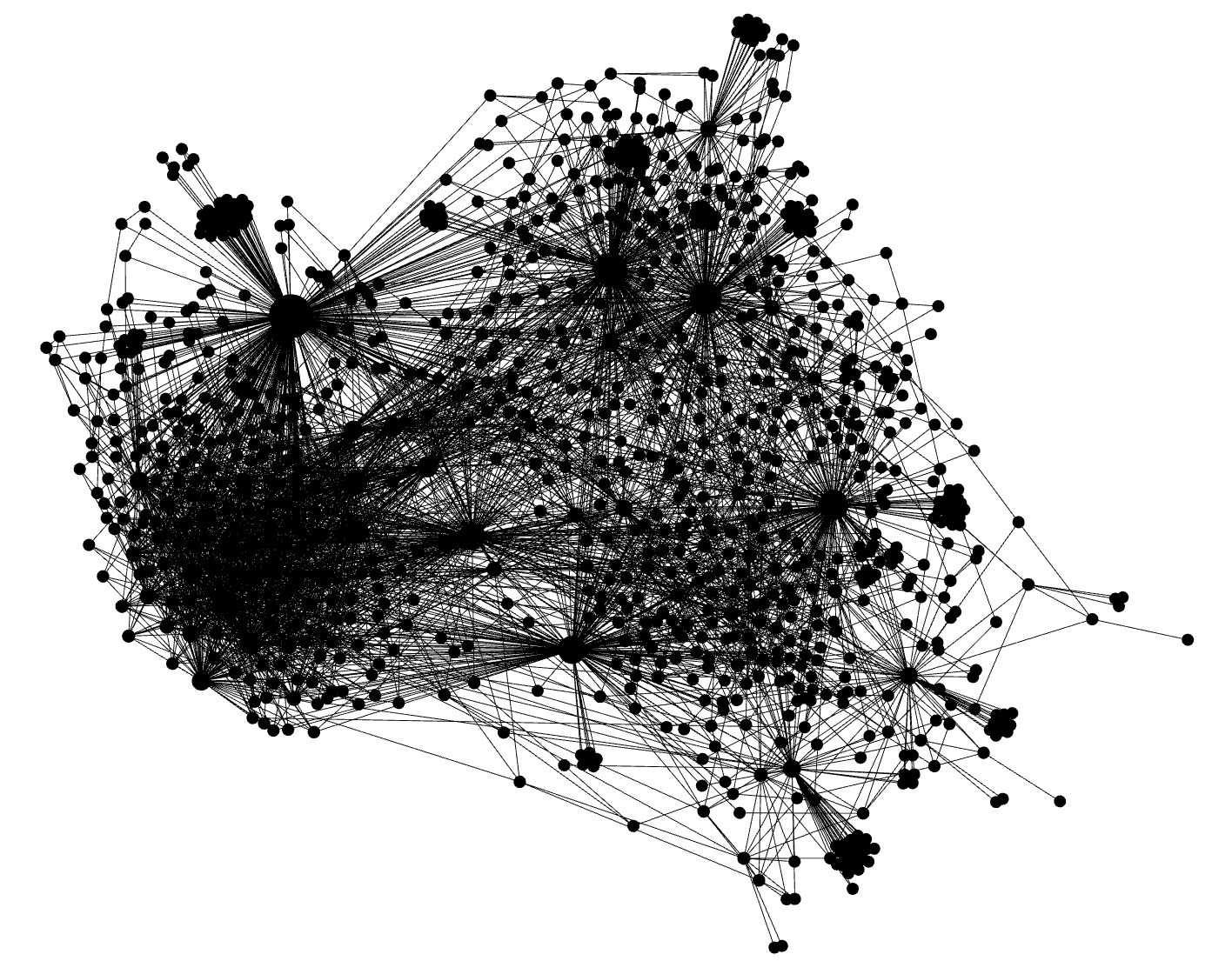}
        \caption{Original (1000 nodes, 4095 edges)} 
        \label{fig:dimes_orig}
    \end{subfigure}
    \hfill 
    \begin{subfigure}[b]{0.25\textwidth}
        \centering
        \includegraphics[width=\textwidth]{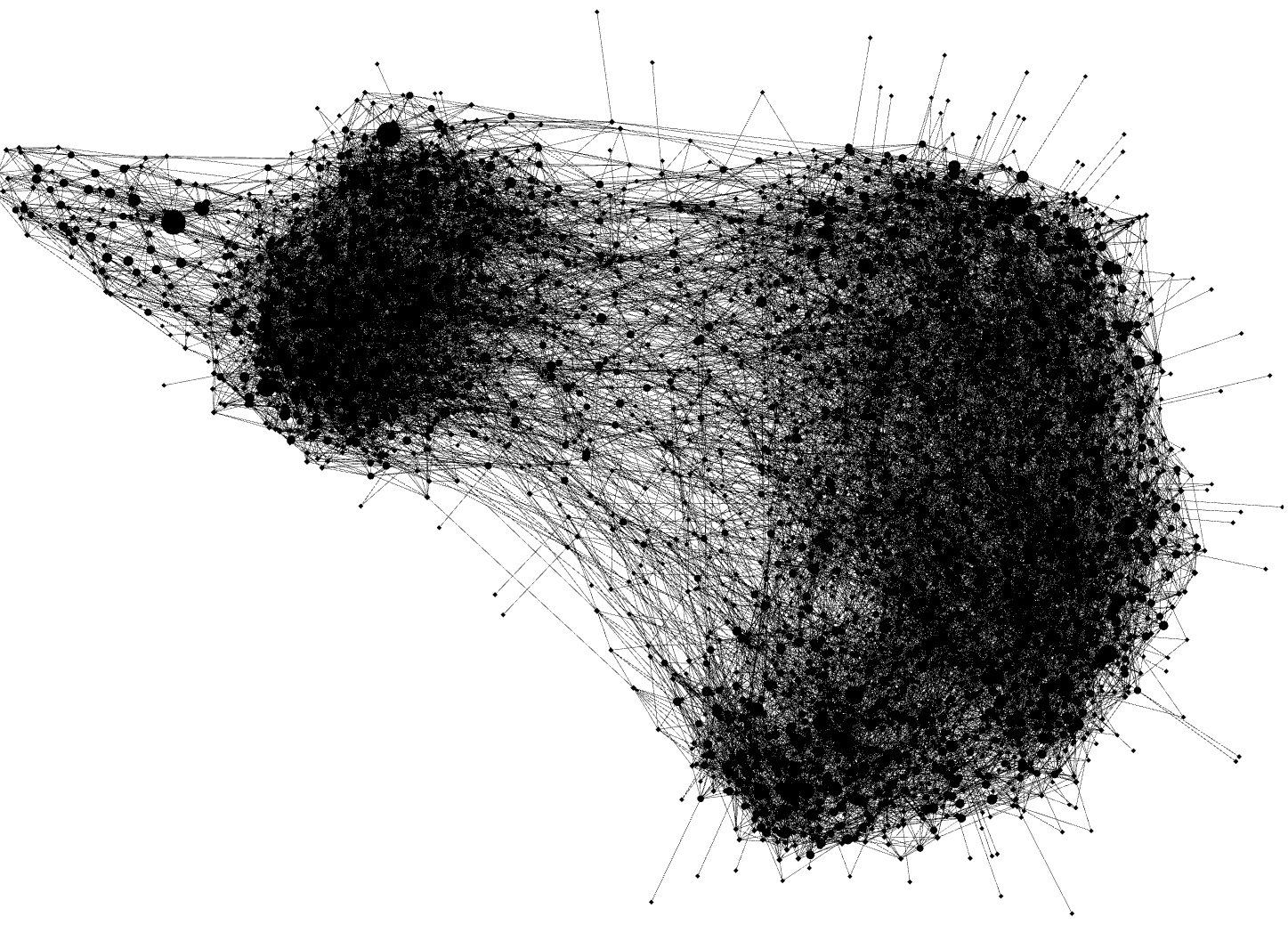}
        \caption{Upscaled (4845 nodes, 24558 edges)}
        \label{fig:dimes_upscale}
    \end{subfigure}
    \hfill
    \begin{subfigure}[b]{0.25\textwidth}
        \centering
        \includegraphics[width=\textwidth]{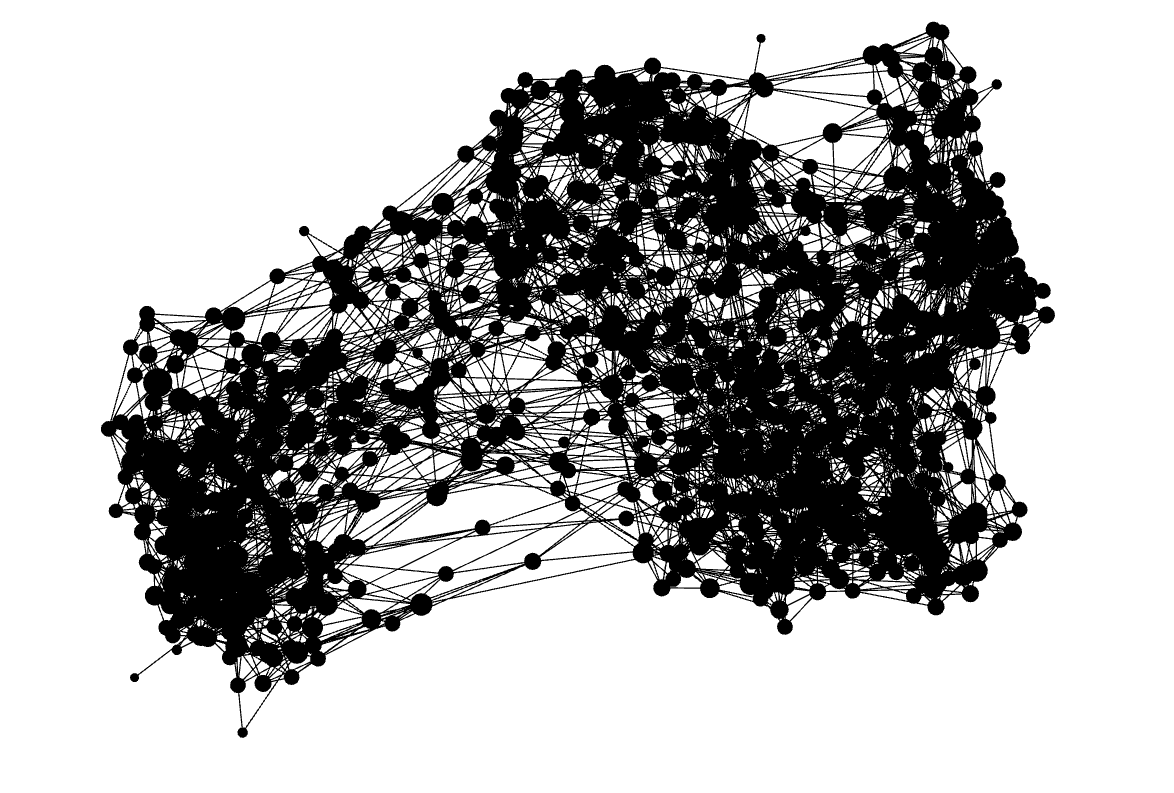}
        \caption{Downscaled (1000 nodes, 4011 edges)}
        \label{fig:dimes_downscale}
    \end{subfigure}
    
    \caption{Visualization of the DIMES network dataset under different scaling conditions.}
    \label{fig:scaling}
\end{figure*}

\subsection{DigiGen Upscaling and Downscaling Results}
To evaluate how DigiGen handles changes in network size, we applied both upscaling and downscaling operations to the DIMES backbone network data. We use DIMES for this test because it is the largest topology in our study and therefore the most demanding case for the scaling operation. The original graph is first upscaled to 4845 nodes, and the upscaled graph is then downscaled back to the size of the original. This allows the recovered graph to be compared directly with the original input graph. As also seen in Fig.~\ref{fig:scaling}, the recovered graph has 1000 nodes and 4011 edges against 1000 nodes and 4095 edges in the original, so downscaling preserves about 98\% of the edges, which also supports our previous discussions on KDTree edge construction.

To test scaling more systematically, we also use the MANET dataset, which is the only dataset in our experiments that is available at several scales. DigiGen is fitted on one deployment and asked to generate the sizes of the others, so every generated graph is compared with a real topology of the target size that the model never sees. The neighbourhood size $k$ and the threshold $\tau$ are tuned once on the input graph and then kept fixed, with $k$ scaled by the size ratio so that the edge density is preserved. Table~\ref{tab:manet_cross} also reports scaling factors from $\times 0.25$ to $\times 4$. As seen in Table~\ref{tab:manet_cross}, DigiGen reproduces the clustering structure of the target deployment much more closely than the classical generators, with MMD between $0.030$ and $0.087$ against $0.449$--$0.777$ for ER and $0.380$--$0.661$ for BA, and it gives the lowest spectral MMD in five of the six settings. The degree column behaves differently, as expected. Since ER receives the exact node and edge count of the target and matches the degree histogram of a geometric topology, its degree result is better than DigiGen. The 10-node deployment is excluded because it has six edges, is disconnected and contains no triangles, which makes the clustering comparison degenerate. It is important to note that this experiment does not include baseline models, except for the traditional, non-learned ER and BA models. Existing deep graph generative models are not suitable for controlled upscaling or downscaling because they are designed to generate graphs with sizes similar to those in the training data. 

\subsection{Synthetic Data Generation and Impact on Network Classification}
\begin{figure}
    \centering
    \includegraphics[width=\linewidth]{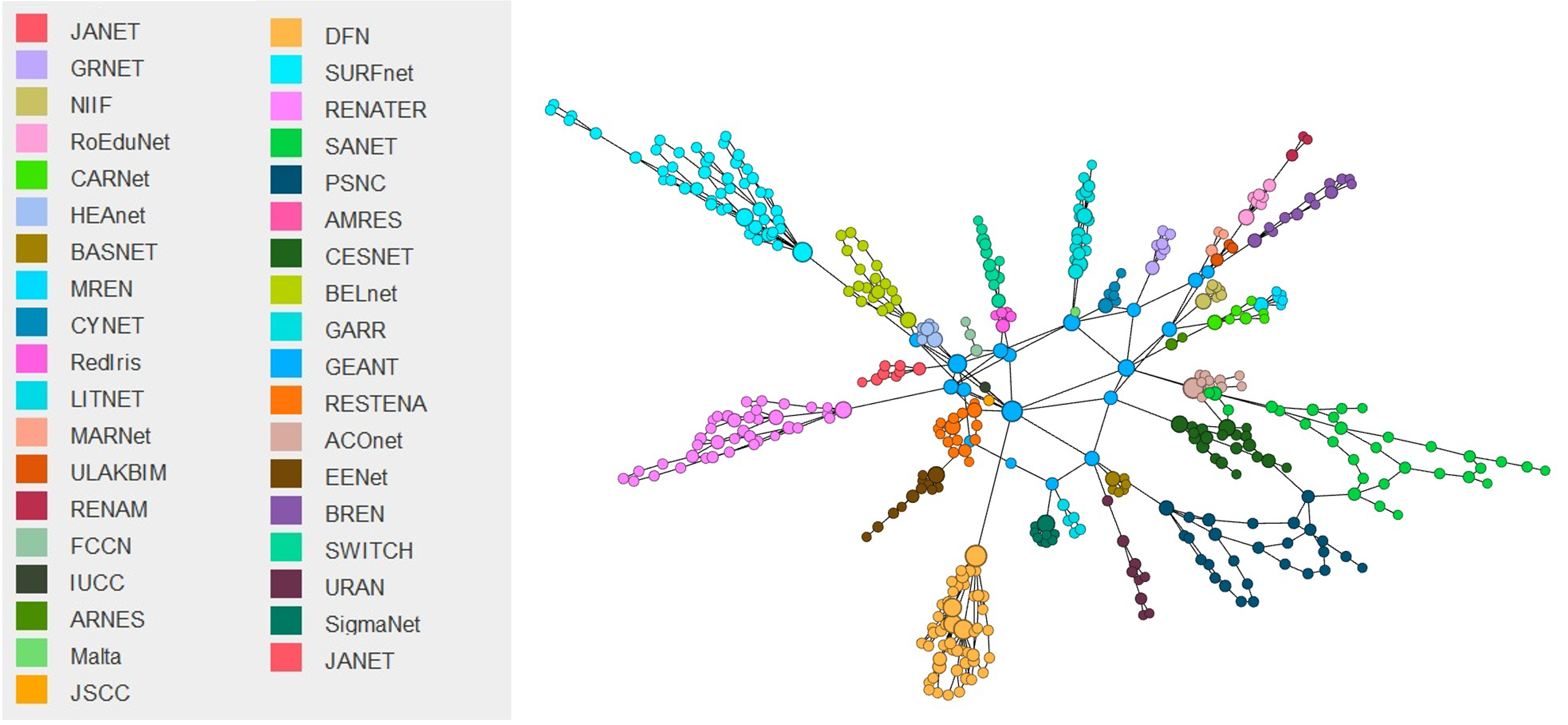}
    \caption{Node labels in the TopologyZoo dataset, where each color represents a different network operator.}
    \label{fig:topozoo-network}
\end{figure}

Finally, we evaluate how synthetic graphs generated by DigiGen affect downstream machine learning tasks. Downstream tasks refer to the ML models that use the generated data, for example, classification, forecasting, or anomaly detection. In this experiment, we designed a classification experiment using the TopologyZoo dataset. Each node in the backbone topology has a categorical attribute called Network, which indicates the operator (i.e., domain) it belongs to (e.g., DFN, SURFnet, RENATER, ULAKBIM). An example of these labels is shown in Fig.~\ref{fig:topozoo-network}, where different colors represent different networks. Our goal is to predict this label based only on the graph structure.

Our research question here is, \textit{can synthetic graphs generated by DigiGen help a GNN classifier learn structural patterns better than existing graph generative models?} And in digital twin systems, similar mechanisms appear, where synthetic data is often used to strengthen models for tasks such as segmentation, role prediction, anomaly detection, or traffic class labeling.

\begin{figure}
    \centering
    \includegraphics[width=0.8\linewidth]{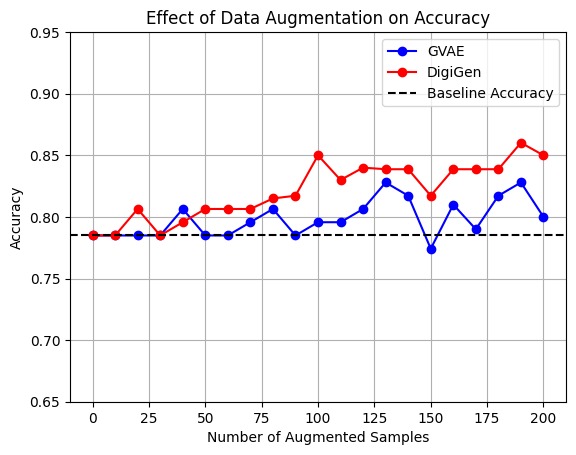}
    \caption{Effect of synthetic data augmentation on classification accuracy using DigiGen and GraphVAE.}
    \label{fig:topologyzoo-data-augmentation}
\end{figure}

Because downstream learning tasks rely on node embeddings, only GraphVAE is used as a baseline approach as well as the classification result without any data augmentation. As seen in Fig.~\ref{fig:topologyzoo-data-augmentation}, we gradually augment the training set with graphs generated by DigiGen and compare the results with GraphVAE and with a baseline model trained without augmentation. Fig.~\ref{fig:topologyzoo-data-augmentation} shows how accuracy changes as more synthetic samples are added. The baseline accuracy is 0.78. When augmentation is applied, both models provide improvements, but DigiGen achieves consistently higher accuracy at almost every level. As the number of synthetic graphs increases, DigiGen raises the classifier's accuracy to around 0.84–0.86, while GraphVAE shows smaller and less stable gains.

These results show that DigiGen does more than generate realistic graphs. It also produces synthetic data that genuinely improves ML performance. This is useful for digital twin systems, which often need synthetic data to improve training, handle imbalance, or test models under different network conditions.

\section{Conclusion}
\label{conclusion}
We introduced DigiGen, a scalable graph generation framework designed to support data-driven analysis and digital twins for communication networks. DigiGen addresses the fundamental limitations of real network data availability by generating realistic, topology-aware network graphs that preserve essential structural characteristics of communication systems. Through extensive experiments on synthetic and real network datasets, we demonstrated that DigiGen consistently captures key graph properties, including degree distributions, spectral characteristics, and higher-order structures such as motifs and orbits, while remaining scalable to large network sizes. Our results show that DigiGen outperforms existing graph generation baselines in accurately reproducing both local and global topological patterns. As for the limitations, the experimental results cover a limited set of topologies, one of which is simulated, and it measures structural similarity rather than operational behaviour in a deployed digital twin. Validation on operational data is left for future work.

\ifCLASSOPTIONcaptionsoff
  \newpage
\fi

\bibliographystyle{IEEEtran}
\bibliography{7references}

@article{graphk,
  title={{GraphK}: Variable-Size Graph Generation with Efficient Edge Construction},
  author={Tugay, Resul and Olu{\u{g}}, Eren and Ak, Elif and Oguducu, Sule Gunduz},
  journal={arXiv preprint arXiv:2608.18777},
  year={2026}
}

@article{feuerriegel2024generative,
  author={Feuerriegel, Stefan and Hartmann, Jochen and Janiesch, Christian and Zschech, Patrick},
  title={Generative {AI}},
  journal={Bus. Inf. Syst. Eng.},
  volume={66},
  number={1},
  pages={111--126},
  year={2024},
  month=feb,
  doi={10.1007/s12599-023-00834-7}
}

@techreport{IBM2025_synthetic_data,
  author={{IBM Responsible Technology Board}},
  title={Unlocking {AI} opportunities with the responsible generation and use of synthetic data},
  institution={IBM},
  year={2025},
  month=aug,
  note={Accessed: Nov. 29, 2025},
  url={https://www.ibm.com/downloads/documents/us-en/1379d3325a5ae60f}
}

@techreport{Gartner2022_syntheticData,
  author={{Gartner}},
  title={Emerging technologies: When and how to use synthetic data},
  institution={Gartner},
  number={G00751766},
  year={2022},
  note={Accessed: Nov. 29, 2025},
  url={https://www.gartner.com/document-reader/document/6817134}
}

@article{9846958,
  author={Su{\'a}rez-Varela, Jos{\'e} and Almasan, Paul and Ferriol-Galm{\'e}s, Miquel and Rusek, Krzysztof and Geyer, Fabien and Cheng, Xiangle and Shi, Xiang and Xiao, Shihan and Scarselli, Franco and Cabellos-Aparicio, Albert and Barlet-Ros, Pere},
  title={Graph neural networks for communication networks: Context, use cases and opportunities},
  journal={IEEE Netw.},
  volume={37},
  number={3},
  pages={146--153},
  year={2023},
  month=may,
  doi={10.1109/MNET.123.2100773}
}

@article{chai2024generativeAIDT,
  author={Chai, Haoye and Wang, Huandong and Li, Tong and Wang, Zhaocheng},
  title={Generative {AI}-driven digital twin for mobile networks},
  journal={IEEE Netw.},
  volume={38},
  number={5},
  pages={84--92},
  year={2024},
  month=sep,
  doi={10.1109/MNET.2024.3420702}
}

@inproceedings{gong2023demo,
  author={Gong, Jiahui and Yu, Qiaohong and Li, Tong and Liu, Haoqiang and Zhang, Jun and Fan, Hangyu and Jin, Depeng and Li, Yong},
  title={Demo: Scalable digital twin system for mobile networks with generative {AI}},
  booktitle={Proc. ACM Int. Conf. Mobile Syst. Appl. Services (MobiSys)},
  pages={610--611},
  year={2023},
  doi={10.1145/3581791.3597297}
}

@article{erman2023prediction_ndt,
  author={Erman, Bilgehan and Di Martino, Catello},
  title={Generative network performance prediction with network digital twin},
  journal={IEEE Netw.},
  volume={37},
  number={2},
  pages={286--292},
  year={2023},
  month=mar,
  doi={10.1109/MNET.002.2200515}
}

@article{chen2024survey_healthcare,
  author={Chen, Jiayuan and Shi, You and Yi, Changyan and Du, Hongyang and Kang, Jiawen and Niyato, Dusit},
  title={Generative-{AI}-driven human digital twin in {IoT} healthcare: A comprehensive survey},
  journal={IEEE Internet Things J.},
  volume={11},
  number={21},
  pages={34749--34773},
  year={2024},
  month=nov,
  doi={10.1109/JIOT.2024.3421918}
}

@article{wen2025icps,
  author={Wen, Jinbo and Kang, Jiawen and Niyato, Dusit and Zhang, Yang and Mao, Shiwen},
  title={Sustainable diffusion-based incentive mechanism for generative {AI}-driven digital twins in industrial cyber-physical systems},
  journal={IEEE Trans. Ind. Cyber-Phys. Syst.},
  volume={3},
  pages={139--149},
  year={2025},
  doi={10.1109/TICPS.2024.3524483}
}

@article{savaglio2025edgecloud,
  author={Savaglio, Claudio and Barbuto, Vincenzo and Mangione, Fabrizio and Fortino, Giancarlo},
  title={Generative digital twins: A novel approach in the {IoT} edge-cloud continuum},
  journal={IEEE Internet Things Mag.},
  volume={8},
  number={1},
  pages={42--48},
  year={2025},
  month=jan,
  doi={10.1109/IOTM.001.2400035}
}

@article{huang2025closedloop,
  author={Huang, Xinyu and Yang, Haojun and Zhou, Conghao and He, Mingcheng and Shen, Xuemin and Zhuang, Weihua},
  title={When digital twin meets generative {AI}: Intelligent closed-loop network management},
  journal={IEEE Netw.},
  volume={39},
  number={5},
  pages={272--279},
  year={2025},
  month=sep,
  doi={10.1109/MNET.2024.3524474}
}

@article{li2025survey,
  author={Li, Tong and Long, Qingyue and Chai, Haoye and Zhang, Shiyuan and Jiang, Fenyu and Liu, Haoqiang and Huang, Wenzhen and Jin, Depeng and Li, Yong},
  title={Generative {AI} Empowered Network Digital Twins: Architecture, Technologies, and Applications},
  journal={ACM Comput. Surv.},
  volume={57},
  number={6},
  pages={1--43},
  articleno={157},
  year={2025},
  doi={10.1145/3711682}
}

@article{duran2025gentwin,
  author={Duran, Kubra and Shin, Hyundong and Duong, Trung Q. and Canberk, Berk},
  title={{GenTwin}: Generative {AI}-powered digital twinning for adaptive management in {IoT} networks},
  journal={IEEE Trans. Cogn. Commun. Netw.},
  volume={11},
  number={2},
  pages={1053--1063},
  year={2025},
  month=apr,
  doi={10.1109/TCCN.2025.3527719}
}

@article{tao2024wirelesstwin,
  author={Tao, Zhenyu and Xu, Wei and Huang, Yongming and Wang, Xiaoyun and You, Xiaohu},
  title={Wireless network digital twin for {6G}: Generative {AI} as a key enabler},
  journal={IEEE Wireless Commun.},
  volume={31},
  number={4},
  pages={24--31},
  year={2024},
  month=aug,
  doi={10.1109/MWC.002.2300564}
}

@article{gebreab2024_3dmodel,
  author={Gebreab, Senay and Musamih, Ahmad and Salah, Khaled and Jayaraman, Raja and Boscovic, Dragan},
  title={Accelerating digital twin development with generative {AI}: A framework for {3D} modeling and data integration},
  journal={IEEE Access},
  volume={12},
  pages={185918--185936},
  year={2024},
  doi={10.1109/ACCESS.2024.3514175}
}

@inproceedings{qin2023metaverse,
  author={Qin, Hua Xuan and Hui, Pan},
  title={Empowering the metaverse with generative {AI}: Survey and future directions},
  booktitle={Proc. IEEE Int. Conf. Distrib. Comput. Syst. Workshops (ICDCSW)},
  pages={85--90},
  year={2023},
  doi={10.1109/ICDCSW60045.2023.00022}
}

@inproceedings{huang2024dtgenAI,
  author={Huang, Yijun and Zhang, Jihan and Chen, Xi and Lam, Alan H. F. and Chen, Ben M.},
  title={From simulation to prediction: Enhancing digital twins with advanced generative {AI} technologies},
  booktitle={Proc. IEEE Int. Conf. Control Autom. (ICCA)},
  pages={490--495},
  year={2024},
  doi={10.1109/ICCA62789.2024.10591881}
}

@article{vinicius2024dggi,
  author={Dadauto, Caio Vinicius and da Fonseca, Nelson L. S. and Torres, Ricardo da S.},
  title={Data-driven intra-autonomous systems graph generator},
  journal={IEEE Trans. Netw. Service Manag.},
  volume={21},
  number={5},
  pages={5491--5504},
  year={2024},
  month=oct,
  doi={10.1109/TNSM.2024.3425508}
}

@inproceedings{zhu2022a,
  title={A Survey on Deep Graph Generation: Methods and Applications},
  author={Zhu, Yanqiao and Du, Yuanqi and Wang, Yinkai and
          Xu, Yichen and Zhang, Jieyu and Liu, Qiang and Wu, Shu}, 
    booktitle={Learning on Graphs Conference (LoG)},
  volume={198},
  pages={47:1--47:21},
  year={2022},
  publisher={PMLR}
}

@inproceedings{you2018graphrnn,
  author={You, Jiaxuan and Ying, Rex and Ren, Xiang and Hamilton, William and Leskovec, Jure},
  title={{GraphRNN}: Generating realistic graphs with deep auto-regressive models},
  booktitle={Proc. Int. Conf. Mach. Learn. (ICML)},
  volume={80},
  pages={5708--5717},
  year={2018}
}

@inproceedings{bojchevski2018netgan,
  author={Bojchevski, Aleksandar and Shchur, Oleksandr and Z{\"u}gner, Daniel and G{\"u}nnemann, Stephan},
  title={{NetGAN}: Generating graphs via random walks},
  booktitle={Proc. Int. Conf. Mach. Learn. (ICML)},
  volume={80},
  pages={610--619},
  year={2018}
}

@article{li2018learning,
  title={Learning deep generative models of graphs},
  author={Li, Yujia and Vinyals, Oriol and Dyer, Chris and Pascanu, Razvan and Battaglia, Peter},
  journal={arXiv preprint arXiv:1803.03324},
  year={2018}
}

@inproceedings{grover2018iterative,
  author={Grover, Aditya and Zweig, Aaron and Ermon, Stefano},
  title={Graphite: Iterative generative modeling of graphs},
  booktitle={Proc. Int. Conf. Mach. Learn. (ICML)},
  volume={97},
  pages={2434--2444},
  year={2019}
}

@inproceedings{jin2018junction,
  author={Jin, Wengong and Barzilay, Regina and Jaakkola, Tommi},
  title={Junction tree variational autoencoder for molecular graph generation},
  booktitle={Proc. Int. Conf. Mach. Learn. (ICML)},
  volume={80},
  pages={2323--2332},
  year={2018}
}

@inproceedings{niu2020edpgnn,
  author={Niu, Chenhao and Song, Yang and Song, Jiaming and Zhao, Shengjia and Grover, Aditya and Ermon, Stefano},
  title={Permutation invariant graph generation via score-based generative modeling},
  booktitle={Proc. Int. Conf. Artif. Intell. Stat. (AISTATS)},
  volume={108},
  pages={4474--4484},
  year={2020}
}

@inproceedings{jo2022gdss,
  title={Score-based generative modeling of graphs via the system of stochastic differential equations},
  author={Jo, Jaehyeong and Lee, Seul and Hwang, Sung Ju},
  booktitle={International conference on machine learning},
  pages={10362--10383},
  year={2022},
  organization={PMLR}
}

@inproceedings{ying2021graphormer,
  author={Ying, Chengxuan and Cai, Tianle and Luo, Shengjie and Zheng, Shuxin and Ke, Guolin and He, Di and Shen, Yanming and Liu, Tie-Yan},
  title={Do transformers really perform badly for graph representation?},
  booktitle={Adv. Neural Inf. Process. Syst. (NeurIPS)},
  volume={34},
  pages={28877--28888},
  year={2021}
}

@inproceedings{chen2023edge,
  author={Chen, Xiaohui and He, Jiaxing and Han, Xu and Liu, Li-Ping},
  title={Efficient and degree-guided graph generation via discrete diffusion modeling},
  booktitle={Proc. Int. Conf. Mach. Learn. (ICML)},
  volume={202},
  pages={4585--4610},
  year={2023}
}

@article{qin2023sparsediff,
  author={Qin, Yiming and Vignac, Cl{\'e}ment and Frossard, Pascal},
  title={{SparseDiff}: Sparse discrete diffusion for scalable graph generation},
  journal={Trans. Mach. Learn. Res.},
  year={2025},
  month=jul
}

@inproceedings{limnios2023sagess,
  author={Limnios, Stratis and Selvaraj, Praveen and Cucuringu, Mihai and Maple, Carsten and Reinert, Gesine and Elliott, Andrew},
  title={{SaGess}: A sampling graph denoising diffusion model for scalable graph generation},
  booktitle={Proc. Eur. Conf. Artif. Intell. (ECAI)},
  series={Front. Artif. Intell. Appl.},
  volume={392},
  pages={2950--2957},
  year={2024},
  doi={10.3233/FAIA240834}
}

@article{cetin2025graphlet,
  author={Cetin, Selinay and Sefer, Emre},
  title={A graphlet-based explanation generator for graph neural networks over biological datasets},
  journal={Curr. Bioinform.},
  volume={20},
  number={9},
  pages={840--851},
  year={2025},
  doi={10.2174/0115748936355418250114104026}
}

@inproceedings{sefer2025anomaly,
  author={Sefer, Emre},
  title={Anomaly detection via graph contrastive learning},
  booktitle={Proc. SIAM Int. Conf. Data Mining (SDM)},
  pages={51--60},
  year={2025},
  doi={10.1137/1.9781611978520.6}
}

@article{hoff2002latent,
  author={Hoff, Peter D. and Raftery, Adrian E. and Handcock, Mark S.},
  title={Latent space approaches to social network analysis},
  journal={J. Amer. Stat. Assoc.},
  volume={97},
  number={460},
  pages={1090--1098},
  year={2002},
  month=dec,
  doi={10.1198/016214502388618906}
}

@book{penrose2003random,
  author={Penrose, Mathew},
  title={Random Geometric Graphs},
  series={Oxford Studies in Probability},
  volume={5},
  publisher={Oxford Univ. Press},
  address={Oxford, U.K.},
  year={2003},
  doi={10.1093/acprof:oso/9780198506263.001.0001}
}

@article{lovasz2006limits,
  author={Lov{\'a}sz, L{\'a}szl{\'o} and Szegedy, Bal{\'a}zs},
  title={Limits of dense graph sequences},
  journal={J. Combin. Theory, Ser. B},
  volume={96},
  number={6},
  pages={933--957},
  year={2006},
  month=nov,
  doi={10.1016/j.jctb.2006.05.002}
}

@article{athreya2018statistical,
  author={Athreya, Avanti and Fishkind, Donniell E. and Tang, Minh and Priebe, Carey E. and Park, Youngser and Vogelstein, Joshua T. and Levin, Keith and Lyzinski, Vince and Qin, Yichen and Sussman, Daniel L.},
  title={Statistical inference on random dot product graphs: A survey},
  journal={J. Mach. Learn. Res.},
  volume={18},
  number={226},
  pages={1--92},
  year={2018}
}

@inproceedings{grover2016node2vec,
  author={Grover, Aditya and Leskovec, Jure},
  title={{node2vec}: Scalable feature learning for networks},
  booktitle={Proc. ACM SIGKDD Int. Conf. Knowl. Discov. Data Mining (KDD)},
  pages={855--864},
  year={2016},
  doi={10.1145/2939672.2939754}
}

@article{balister2005connectivity,
  author={Balister, Paul and Bollob{\'a}s, B{\'e}la and Sarkar, Amites and Walters, Mark},
  title={Connectivity of random $k$-nearest-neighbour graphs},
  journal={Adv. Appl. Probab.},
  volume={37},
  number={1},
  pages={1--24},
  year={2005},
  month=mar,
  doi={10.1239/aap/1113402397}
}

@inproceedings{liu2023generative,
  author={Liu, Chengyi and Fan, Wenqi and Liu, Yunqing and Li, Jiatong and Li, Hang and Liu, Hui and Tang, Jiliang and Li, Qing},
  title={Generative diffusion models on graphs: Methods and applications},
  booktitle={Proc. Int. Joint Conf. Artif. Intell. (IJCAI)},
  pages={6702--6711},
  year={2023},
  doi={10.24963/ijcai.2023/751}
}

@inproceedings{liao2020efficientgraphgenerationgraph,
  author={Liao, Renjie and Li, Yujia and Song, Yang and Wang, Shenlong and Hamilton, William L. and Duvenaud, David K. and Urtasun, Raquel and Zemel, Richard S.},
  title={Efficient graph generation with graph recurrent attention networks},
  booktitle={Adv. Neural Inf. Process. Syst. (NeurIPS)},
  volume={32},
  pages={4257--4267},
  year={2019}
}

@inproceedings{simonovsky2018graphvaegenerationsmallgraphs,
  author={Simonovsky, Martin and Komodakis, Nikos},
  title={{GraphVAE}: Towards generation of small graphs using variational autoencoders},
  booktitle={Proc. Int. Conf. Artif. Neural Netw. (ICANN)},
  series={Lecture Notes in Comput. Sci.},
  volume={11139},
  pages={412--422},
  year={2018},
  doi={10.1007/978-3-030-01418-6_41}
}

@inproceedings{vignac2022digress,
  author={Vignac, Cl{\'e}ment and Krawczuk, Igor and Siraudin, Antoine and Wang, Bohan and Cevher, Volkan and Frossard, Pascal},
  title={{DiGress}: Discrete denoising diffusion for graph generation},
  booktitle={Proc. Int. Conf. Learn. Represent. (ICLR)},
  year={2023}
}

@inproceedings{dai2020scalabledeepgenerativemodeling,
  author={Dai, Hanjun and Nazi, Azade and Li, Yujia and Dai, Bo and Schuurmans, Dale},
  title={Scalable deep generative modeling for sparse graphs},
  booktitle={Proc. Int. Conf. Mach. Learn. (ICML)},
  volume={119},
  pages={2302--2312},
  year={2020}
}

@inproceedings{zhao2024pard,
  author={Zhao, Lingxiao and Ding, Xueying and Akoglu, Leman},
  title={{PARD}: Permutation-invariant autoregressive diffusion for graph generation},
  booktitle={Adv. Neural Inf. Process. Syst. (NeurIPS)},
  volume={37},
  pages={7156--7184},
  year={2024},
  doi={10.52202/079017-0229}
}

@article{10173714,
  author={Zhou, Momiao and Liu, Lei and Sun, Yanshi and Wang, Kan and Dong, Mianxiong and Atiquzzaman, Mohammed and Dustdar, Schahram},
  title={On vehicular ad-hoc networks with full-duplex radios: An end-to-end delay perspective},
  journal={IEEE Trans. Intell. Transp. Syst.},
  volume={24},
  number={10},
  pages={10912--10922},
  year={2023},
  month=oct,
  doi={10.1109/TITS.2023.3279322}
}

@article{knight2011internet,
  author={Knight, Simon and Nguyen, Hung X. and Falkner, Nickolas and Bowden, Rhys and Roughan, Matthew},
  title={The {Internet Topology Zoo}},
  journal={IEEE J. Sel. Areas Commun.},
  volume={29},
  number={9},
  pages={1765--1775},
  year={2011},
  month=oct,
  doi={10.1109/JSAC.2011.111002}
}

@article{shavitt2005dimes,
  author={Shavitt, Yuval and Shir, Eran},
  title={{DIMES}: Let the {Internet} measure itself},
  journal={ACM SIGCOMM Comput. Commun. Rev.},
  volume={35},
  number={5},
  pages={71--74},
  year={2005},
  month=oct,
  doi={10.1145/1096536.1096546}
}

@misc{gymprathap2025manet,
  author={{gymprathap}},
  title={{MANET} routing dataset},
  howpublished={Kaggle},
  year={2025},
  note={Accessed: Nov. 29, 2025},
  url={https://www.kaggle.com/datasets/gymprathap/manet-routing-dataset}
}

@inproceedings{Morris2020TUDatasets,
  author={Morris, Christopher and Kriege, Nils M. and Bause, Franka and Kersting, Kristian and Mutzel, Petra and Neumann, Marion},
  title={{TUDataset}: A collection of benchmark datasets for learning with graphs},
  booktitle={ICML Workshop Graph Represent. Learn. Beyond (GRL+)},
  year={2020}
}

@inproceedings{Yang2016Planetoid,
  author={Yang, Zhilin and Cohen, William W. and Salakhutdinov, Ruslan},
  title={Revisiting semi-supervised learning with graph embeddings},
  booktitle={Proc. Int. Conf. Mach. Learn. (ICML)},
  volume={48},
  pages={40--48},
  year={2016}
}

@article{shi2025comprehensive,
  author={Shi, Ruxue and Wang, Yili and Du, Mengnan and Shen, Xu and Chang, Yi and Wang, Xin},
  title={A comprehensive survey of synthetic tabular data generation},
  journal={arXiv preprint arXiv:2504.16506},
  year={2025}
}

@article{bauer2024comprehensive,
  title={Comprehensive exploration of synthetic data generation: A survey},
  author={Bauer, Andr{\'e} and Trapp, Simon and Stenger, Michael and Leppich, Robert and Kounev, Samuel and Leznik, Mark and Chard, Kyle and Foster, Ian},
  journal={arXiv preprint arXiv:2401.02524},
  year={2024}
}

@inproceedings{viana2024synthetic,
  author={Viana, Diogo and Teixeira, Rita and Baptista, Jos{\'e} and Pinto, Tiago},
  title={Synthetic data generation models for time series: A literature review},
  booktitle={Proc. Int. Conf. Electr. Comput. Energy Technol. (ICECET)},
  pages={1--6},
  year={2024},
  doi={10.1109/ICECET61485.2024.10698494}
}

@article{erdos1959random,
  author={Erd{\H{o}}s, Paul and R{\'e}nyi, Alfr{\'e}d},
  title={On random graphs. {I}},
  journal={Publ. Math. Debrecen},
  volume={6},
  number={3--4},
  pages={290--297},
  year={1959},
  doi={10.5486/PMD.1959.6.3-4.12}
}

@article{holland1983stochastic,
  author={Holland, Paul W. and Laskey, Kathryn Blackmond and Leinhardt, Samuel},
  title={Stochastic blockmodels: First steps},
  journal={Social Netw.},
  volume={5},
  number={2},
  pages={109--137},
  year={1983},
  month=jun,
  doi={10.1016/0378-8733(83)90021-7}
}

@article{barabasi1999emergence,
  author={Barab{\'a}si, Albert-L{\'a}szl{\'o} and Albert, R{\'e}ka},
  title={Emergence of scaling in random networks},
  journal={Science},
  volume={286},
  number={5439},
  pages={509--512},
  year={1999},
  month=oct,
  doi={10.1126/science.286.5439.509}
}

@article{shen2022graph,
  author={Shen, Yifei and Zhang, Jun and Song, S. H. and Letaief, Khaled B.},
  title={Graph neural networks for wireless communications: From theory to practice},
  journal={IEEE Trans. Wireless Commun.},
  volume={22},
  number={5},
  pages={3554--3569},
  year={2023},
  month=may,
  doi={10.1109/TWC.2022.3219840}
}

@inproceedings{bharathi2025graph,
  author={Bharathi, P. Shyamala and Raj, M. Mohan},
  title={Graph neural networks for intrusion detection in next-generation {6G} networks: A cybersecurity perspective},
  booktitle={Proc. Int. Conf. Intell. Commun. Technol. Virtual Mobile Netw. (ICICV)},
  pages={1306--1312},
  year={2025},
  doi={10.1109/ICICV64824.2025.11085785}
}

@article{li2014dynamic,
  author={Li, Yong and Song, Chaoming and Jin, Depeng and Chen, Sheng},
  title={A dynamic graph optimization framework for multihop device-to-device communication underlaying cellular networks},
  journal={IEEE Wireless Commun.},
  volume={21},
  number={5},
  pages={52--61},
  year={2014},
  month=oct,
  doi={10.1109/MWC.2014.6940433}
}

@inproceedings{aykurt2023autonomous,
  author={Aykurt, Kaan and Kellerer, Wolfgang},
  title={Autonomous network management in multi-domain {6G} networks based on graph neural networks},
  booktitle={Proc. IEEE Int. Conf. Netw. Softwarization (NetSoft)},
  pages={338--341},
  year={2023},
  doi={10.1109/NetSoft57336.2023.10175480}
}

@inproceedings{barbosa2025graph,
  author={Barbosa, Raul and Ara{\'u}jo, Marco and Georgieva, Petia and Sargento, Susana and Rito, Pedro},
  title={A graph convolutional network-based approach for dynamic connectivity prediction in {5G} networks},
  booktitle={Proc. IEEE Conf. Comput. Commun. Workshops (INFOCOM WKSHPS)},
  pages={1--6},
  year={2025},
  doi={10.1109/INFOCOMWKSHPS65812.2025.11152721}
}

@article{ta2022adaptive,
  author={Ta, Xuxiang and Liu, Zihan and Hu, Xiao and Yu, Le and Sun, Leilei and Du, Bowen},
  title={Adaptive spatio-temporal graph neural network for traffic forecasting},
  journal={Knowl.-Based Syst.},
  volume={242},
  year={2022},
  month=apr,
  note={Art. no. 108199},
  doi={10.1016/j.knosys.2022.108199}
}

@article{zhang2022topology,
  author={Zhang, Shuai and Yin, Bo and Zhang, Weiyi and Cheng, Yu},
  title={Topology aware deep learning for wireless network optimization},
  journal={IEEE Trans. Wireless Commun.},
  volume={21},
  number={11},
  pages={9791--9805},
  year={2022},
  month=nov,
  doi={10.1109/TWC.2022.3179352}
}

@inproceedings{patidar2025spatio,
  author={Patidar, Praveen Kumar and Pal, Nitin and Patidar, Mukesh and Gediya, Nikunj Chandrakant and Dubey, Ashish and Rajput, Shivshankar},
  title={Spatio-temporal graph neural network for real-time network traffic prediction and adaptive resource allocation in {6G} networks},
  booktitle={Proc. IEEE Int. Conf. Adv. Comput. Res. Sci. Eng. Technol. (ACROSET)},
  pages={1--5},
  year={2025},
  doi={10.1109/ACROSET66531.2025.11280846}
}

@inproceedings{wang2025topology,
  author={Wang, Yuxi and Liu, Heyao and Yao, Guanzi and Long, Nyutian and Kang, Yue},
  title={Topology-aware graph reinforcement learning for dynamic routing in cloud networks},
  booktitle={Proc. Int. Conf. Inf. Econ. Data Model. Cloud Comput. (ICIDC)},
  pages={585--592},
  year={2025},
  doi={10.1145/3772900.3772993}
}

@ARTICLE{dietz2023want,
  author={Dietz, Katharina and Seufert, Michael and Hoßfeld, Tobias},
  journal={IEEE Transactions on Network and Service Management}, 
  title={Want More WANs? Comparison of Traditional and GAN-Based Generation of Wide Area Network Topologies via Graph and Performance Metrics}, 
  year={2024},
  volume={21},
  number={1},
  pages={4-19},
  doi={10.1109/TNSM.2023.3298205}
}

@article{xu2018graph2seq,
  author={Xu, Kun and Wu, Lingfei and Wang, Zhiguo and Feng, Yansong and Witbrock, Michael and Sheinin, Vadim},
  title={{Graph2Seq}: Graph to sequence learning with attention-based neural networks},
  journal={arXiv preprint arXiv:1804.00823},
  year={2018}
}

@article{11164372,
  author={Zhuang, Shuying and Wang, Jessie Hui and Wang, Jilong and An, Changqing and Xu, Yuedong and Wu, Tianhao},
  title={Link prediction-based measurement strategy for efficient topology completeness improvements},
  journal={IEEE Trans. Netw.},
  volume={34},
  pages={1--16},
  year={2026},
  doi={10.1109/TON.2025.3580091}
}

@inproceedings{11044520,
  author={Jin, Zitong and Shi, Xingang and Tian, Ying and Wang, Zhiliang and Yin, Xia and Wu, Jianping},
  title={{Affinity-Model}: Improving {AS} routing models via {AS} affinity behavior inference},
  booktitle={Proc. IEEE Conf. Comput. Commun. (INFOCOM)},
  pages={1--10},
  year={2025},
  doi={10.1109/INFOCOM55648.2025.11044520}
}

@article{8856277,
  author={Motamedi, Reza and Yeganeh, Bahador and Chandrasekaran, Balakrishnan and Rejaie, Reza and Maggs, Bruce M. and Willinger, Walter},
  title={On mapping the interconnections in today's {Internet}},
  journal={IEEE/ACM Trans. Netw.},
  volume={27},
  number={5},
  pages={2056--2070},
  year={2019},
  month=oct,
  doi={10.1109/TNET.2019.2940369}
}

@inproceedings{5206358,
  author={Shavitt, Yuval and Shir, Eran and Weinsberg, Udi},
  title={Near-deterministic inference of {AS} relationships},
  booktitle={Proc. Int. Conf. Telecommun. (ConTEL)},
  pages={191--198},
  year={2009}
}

@article{4569867,
  author={He, Yihua and Siganos, Georgos and Faloutsos, Michalis and Krishnamurthy, Srikanth},
  title={Lord of the links: A framework for discovering missing links in the {Internet} topology},
  journal={IEEE/ACM Trans. Netw.},
  volume={17},
  number={2},
  pages={391--404},
  year={2009},
  month=apr,
  doi={10.1109/TNET.2008.926512}
}

@article{10.1109/TNET.2023.3269983,
  author={Ferriol-Galm{\'e}s, Miquel and Paillisse, Jordi and Su{\'a}rez-Varela, Jos{\'e} and Rusek, Krzysztof and Xiao, Shihan and Shi, Xiang and Cheng, Xiangle and Barlet-Ros, Pere and Cabellos-Aparicio, Albert},
  title={{RouteNet-Fermi}: Network modeling with graph neural networks},
  journal={IEEE/ACM Trans. Netw.},
  volume={31},
  number={6},
  pages={3080--3095},
  year={2023},
  month=dec,
  doi={10.1109/TNET.2023.3269983}
}

@article{10418175,
  author={Zhang, Xiaochen and Zhao, Haitao and Xiong, Jun and Liu, Xiaoran and Yin, Hang and Zhou, Xuanhan and Wei, Jibo},
  title={Decentralized routing and radio resource allocation in wireless ad hoc networks via graph reinforcement learning},
  journal={IEEE Trans. Cogn. Commun. Netw.},
  volume={10},
  number={3},
  pages={1146--1159},
  year={2024},
  month=jun,
  doi={10.1109/TCCN.2024.3360517}
}

@article{10472321,
  author={Li, Jiaxin and Yi, Peng and Duan, Tong and Wang, Yawen and Zhang, Zhen and Yu, Jing and Hu, Tao},
  title={Centroid-guided target-driven topology control method for {UAV} ad-hoc networks based on tiny deep reinforcement learning algorithm},
  journal={IEEE Internet Things J.},
  volume={11},
  number={12},
  pages={21083--21091},
  year={2024},
  month=jun,
  doi={10.1109/JIOT.2024.3376647}
}

@inproceedings{10208058,
  author={Krishnan, Sivaram and Park, Jihong and Sagar, Subhash and Sherman, Gregory and Campbell, Benjamin and Choi, Jinho},
  title={Federated graph learning for low probability of detection in wireless ad-hoc networks},
  booktitle={Proc. IEEE Stat. Signal Process. Workshop (SSP)},
  pages={66--70},
  year={2023},
  doi={10.1109/SSP53291.2023.10208058}
}

@ARTICLE{11134361,
  author={Alanazi, Faisal and Zareei, Mahdi},
  journal={IEEE Access}, 
  title={Multi-Agent Deep Reinforcement Learning for Dynamic Routing in MANETs Using Graph Neural Networks}, 
  year={2025},
  volume={13},
  number={},
  pages={152469-152478},
  doi={10.1109/ACCESS.2025.3601994}}

@ARTICLE{10902045,
  author={Perdomo, José and Gutierrez-Estevez, M. A. and Zhou, Chan and Monserrat, Jose F.},
  journal={IEEE Access}, 
  title={WirelessNet: An Efficient Radio Access Network Model Based on Heterogeneous Graph Neural Networks}, 
  year={2025},
  volume={13},
  number={},
  pages={36006-36023},
  doi={10.1109/ACCESS.2025.3545120}}

@article{10154469,
  author={Yang, Yifei and Zou, Dongmian and He, Xiaofan},
  title={Graph neural network-based node deployment for throughput enhancement},
  journal={IEEE Trans. Neural Netw. Learn. Syst.},
  volume={35},
  number={10},
  pages={14810--14824},
  year={2024},
  month=oct,
  doi={10.1109/TNNLS.2023.3281643}
}

@article{9697395,
  author={Ye, Zhenhui and Wang, Ke and Chen, Yining and Jiang, Xiaohong and Song, Guanghua},
  title={Multi-{UAV} navigation for partially observable communication coverage by graph reinforcement learning},
  journal={IEEE Trans. Mobile Comput.},
  volume={22},
  number={7},
  pages={4056--4069},
  year={2023},
  month=jul,
  doi={10.1109/TMC.2022.3146881}
}

@article{9417216,
  author={Jamshidiha, Saeed and Pourahmadi, Vahid and Mohammadi, Abbas and Bennis, Mehdi},
  title={Link activation using variational graph autoencoders},
  journal={IEEE Commun. Lett.},
  volume={25},
  number={7},
  pages={2358--2361},
  year={2021},
  month=jul,
  doi={10.1109/LCOMM.2021.3076190}
}

@article{9490295,
  author={Yuan, Quan and Fu, Xiaoyuan and Li, Ziyan and Luo, Guiyang and Li, Jinglin and Yang, Fangchun},
  title={{GraphComm}: Efficient graph convolutional communication for multiagent cooperation},
  journal={IEEE Internet Things J.},
  volume={8},
  number={22},
  pages={16359--16369},
  year={2021},
  month=nov,
  doi={10.1109/JIOT.2021.3097947}
}

@inproceedings{10592526,
  author={Ak, Elif and Canberk, Berk and Sharma, Vishal and Dobre, Octavia A. and Duong, Trung Q.},
  title={What-if analysis framework for digital twins in {6G} wireless network management},
  booktitle={Proc. Int. Wireless Commun. Mobile Comput. (IWCMC)},
  pages={232--237},
  year={2024},
  doi={10.1109/IWCMC61514.2024.10592526}
}

@inproceedings{zang2020moflow,
  author={Zang, Chengxi and Wang, Fei},
  title={{MoFlow}: An invertible flow model for generating molecular graphs},
  booktitle={Proc. ACM SIGKDD Int. Conf. Knowl. Discov. Data Mining (KDD)},
  pages={617--626},
  year={2020},
  doi={10.1145/3394486.3403104}
}

@inproceedings{de2018molgan,
  author={De Cao, Nicola and Kipf, Thomas},
  title={{MolGAN}: An implicit generative model for small molecular graphs},
  booktitle={ICML Workshop Theor. Found. Appl. Deep Generative Models},
  year={2018}
}

\begin{IEEEbiography}
[{\includegraphics[width=1in,height=1.25in,clip,keepaspectratio]{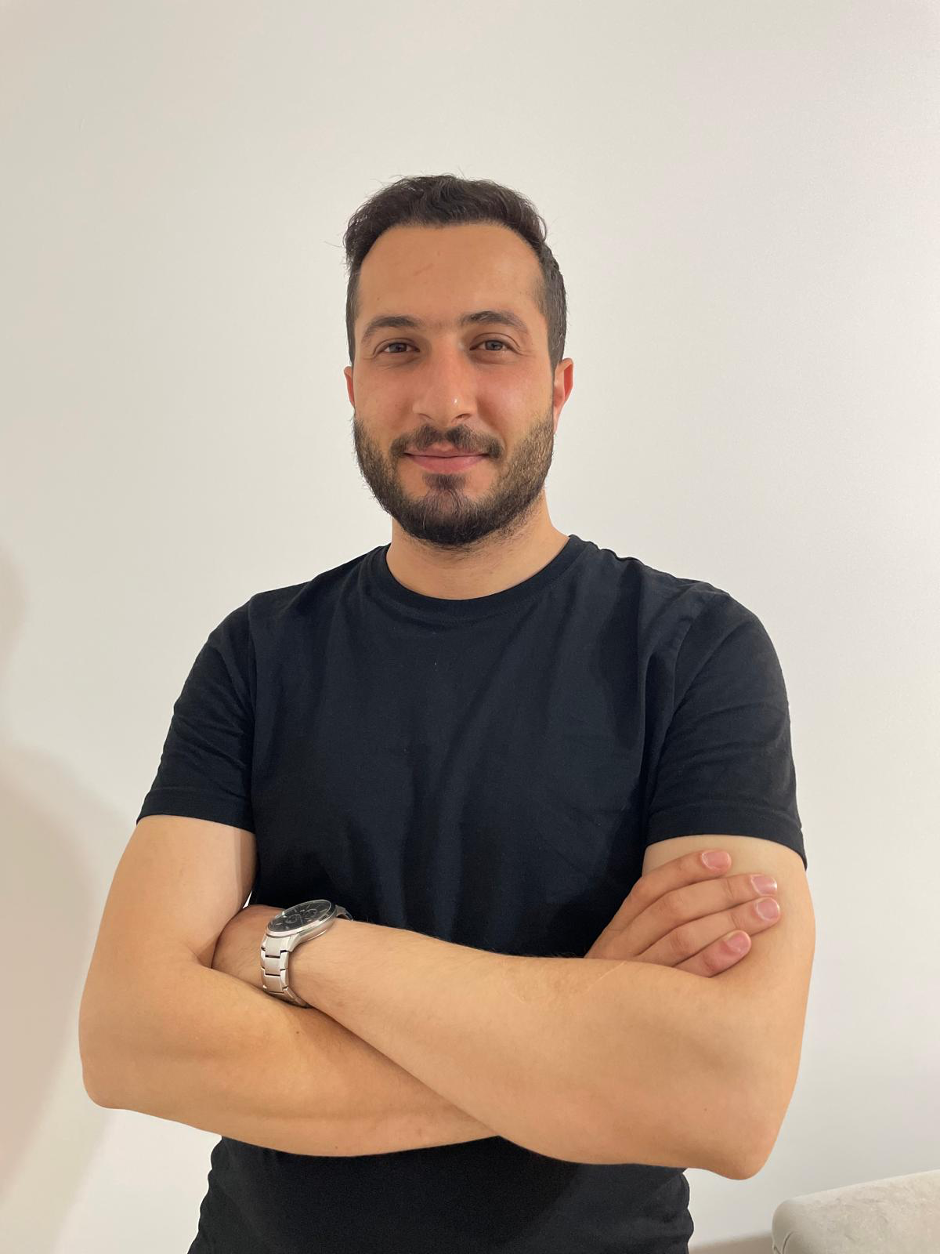}}]{Resul Tugay} received his B.Sc. degree in Computer Engineering from Karadeniz Technical University in 2015, and the M.Sc. degree in computer science from Istanbul Technical University, Istanbul, Türkiye in 2018. He earned his Ph.D. degree in Computer Science from the University of Edinburgh in 2023.
He is currently an Assistant Professor in the Department of Artificial Intelligence and Data Engineering, Atatürk University, Erzurum, Türkiye. Previously, he worked as a Lecturer in Computer Engineering department at Gazi University. He worked as a Research Assistant on collaborative projects involving the University of Edinburgh and the NatWest Group. He also held Research and Teaching Assistant positions at Istanbul Technical University, where he received the Outstanding Research and Teaching (R\&T) Award consecutively in 2018 and 2019. 
\end{IEEEbiography}

\begin{IEEEbiography}
[{\includegraphics[width=1in,height=1.25in,clip,keepaspectratio]{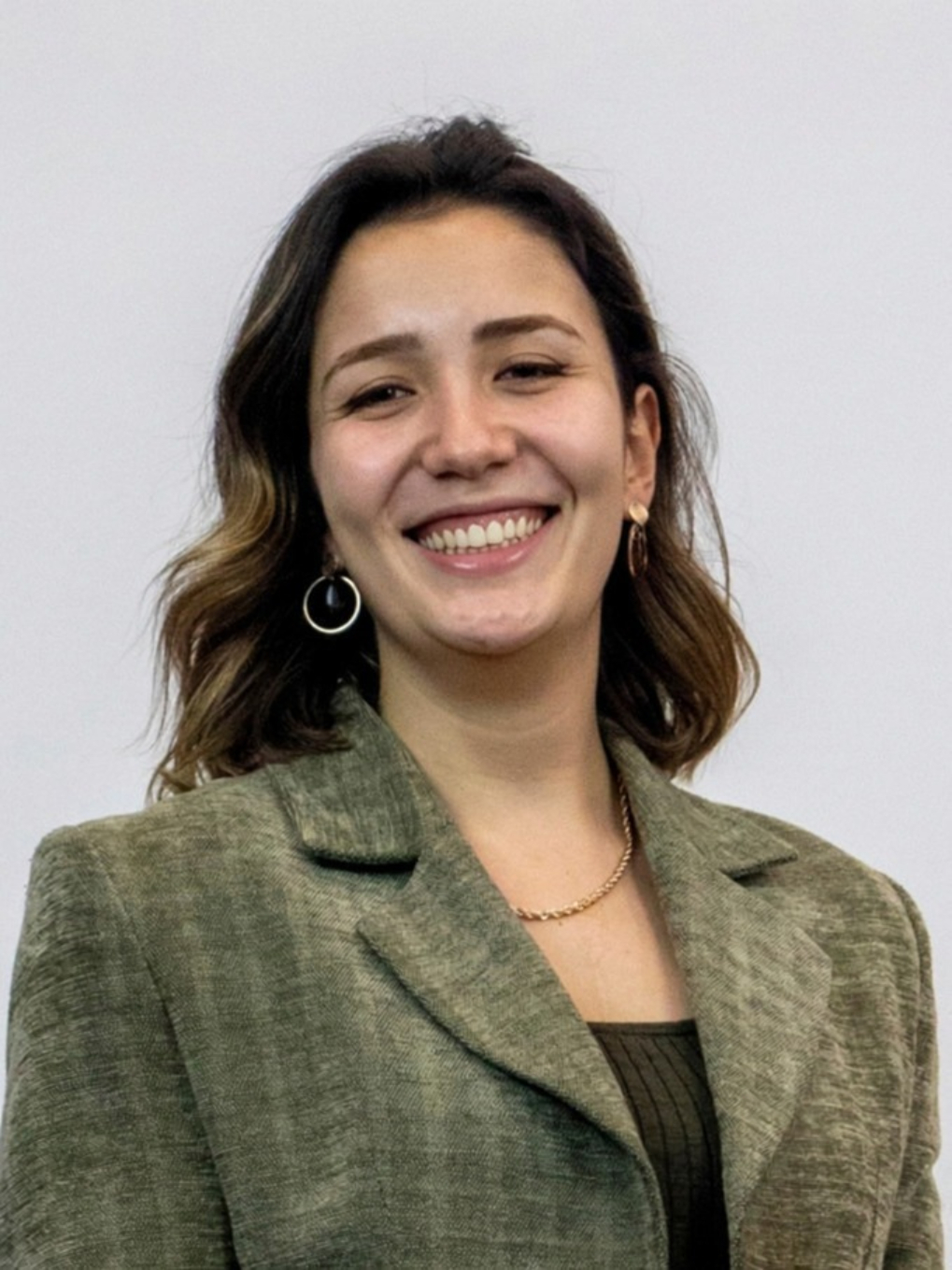}}]{Elif Ak}
(Member, IEEE) is an Assistant Professor with the Department of Electrical and Computer Engineering, Memorial University, Canada, where she leads a research program on network digital twins and foundation models for AI-enabled network management. She received the B.Sc. and Ph.D. degrees in computer engineering from Istanbul Technical University (ITU), Istanbul, T\"{u}rkiye, in 2018 and 2024, respectively. She was a Visiting Researcher with Queen's University Belfast, Belfast, U.K., from 2023 to 2024, and a Postdoctoral Fellow with Memorial University from 2024 to 2025. Her research interests include graph learning and generative models for networked systems, agentic AI for network control, quantum computing for network optimization, and energy-efficient and carbon-aware 6G and IoT networks. Dr. Ak was named an N2Women Rising Star in Computer Networking and Communications in 2025. She received Best Paper Awards at IEEE ICC 2024 and IEEE IWCMC 2024, the IEEE ComSoc Technical Committee on Communications Software Student Achievement Award in 2024, and the ITU Best Ph.D. Thesis Award in 2025. She serves as an Associate Editor for \textsc{IEEE Communications Letters} and \textit{Software Impacts}, and is an active volunteer in IEEE and the IEEE Communications Society, contributing to conferences, technical committees, and affinity groups.
\end{IEEEbiography}

\end{document}